%% file: main.tex
\documentclass[aps,prl,twocolumn,superscriptaddress,showpacs,floatfix]{revtex4-2}

\usepackage{graphicx}
\usepackage{amsmath}
\usepackage{amssymb}
\usepackage{hyperref}
\usepackage{bm}
\usepackage{tikz}
\usetikzlibrary{decorations.pathmorphing,decorations.pathreplacing,arrows.meta,positioning,calc,backgrounds,fit}

\newcommand{\Tr}{\mathrm{Tr}}

\newcommand{\ket}[1]{|#1\rangle}
\newcommand{\bra}[1]{\langle#1|}

\begin{document}

\title{Equilibrium From the Inside Out:\texorpdfstring{\\}{ }The Exact Hamiltonian of Mean Force and the Relativistic Structure of Quantum Thermodynamics}
\author{Trisha Roy}
\affiliation{MSP Group, QTF Centre of Excellence, Department of Applied Physics,
Aalto University, FI-00076 Aalto, Espoo, Finland}
\author{Tapio Ala-Nissila}
\affiliation{MSP Group, QTF Centre of Excellence, Department of Applied Physics,
Aalto University, FI-00076 Aalto, Espoo, Finland}
\affiliation{Interdisciplinary Centre for Mathematical Modelling and Department of Mathematical Sciences,
Loughborough University, Loughborough, Leicestershire LE11 3TU, United Kingdom}
\author{Gerard McCaul}
\affiliation{EigenEngine}

\date{December 29, 2026}

\begin{abstract}
Seen from the inside, a quantum subsystem in equilibrium with strongly coupled surroundings is not in the Gibbs state of its own Hamiltonian, but in that of its Hamiltonian of mean force. This state reproduces every observable of the system, including its effective temperature, its coherence and the work it can deliver. Finding it requires the logarithm of a partial trace, and beyond weak coupling and a few solvable cases it has been accessible only to approximation or numerics. We obtain the Hamiltonian of mean force exactly for any finite-dimensional system coupled linearly to a harmonic bath. Tracing out the bath before expanding the system propagator fixes its operatorial form, and a diagrammatic expansion of the time-ordering corrections in the bath kernel gives its coefficients. The approach gives exact correspondences to quantities such as the entanglement Hamiltonian, and a complete geometric account of the mean-force state. We demonstrate this in the spin-boson model, across all parameter regimes. The bath's influence reduces to two scalar responses, which a sign-problem-free sum over spin histories determines at any coupling and temperature, down to the ground state. These responses agree with exact diagonalisation, quantum Monte Carlo and the numerical renormalisation group wherever those methods are reliable. The geometry of the reduced state is shown to be relativistic, with the bath acting on the spin as a Lorentz boost. Temperature sets a speed limit that manifests as a bound on the purity of the reduced state, while the coherence that the bath builds corresponds to a space-like metric component which stores extractable work. Time-ordering corrections supply the inertia that converges the spin to known limits at ultrastrong coupling. These results provide a framework through which open quantum systems in the strong-coupling regime may be understood.
\end{abstract}

\maketitle
\setcounter{secnumdepth}{2}

\input{sections/00_hero_figure}              %
\input{sections/01_introduction}

\input{sections/02_quenched_representation}

\input{sections/03_quenched_density_and_hmf}
\input{sections/04_generating_function}
\input{sections/05_hamiltonian_of_mean_force}

\input{sections/06_spin_boson_model}

\input{sections/07_regimes}

\input{sections/08_discussion}

\input{sections/09_acknowledgments}

\appendix
\setcounter{secnumdepth}{2}
\input{appendices/A_gaussian_averaging}
\input{appendices/B_finite_level_influence_exponent}

\input{appendices/C_qubit_influence_exponent}

\input{appendices/D_spin_histories}
\input{appendices/E_hot_bath_limit}

\input{appendices/F_numerical_methods}

\bibliography{references}

\end{document}

%% file: sections/00_hero_figure.tex
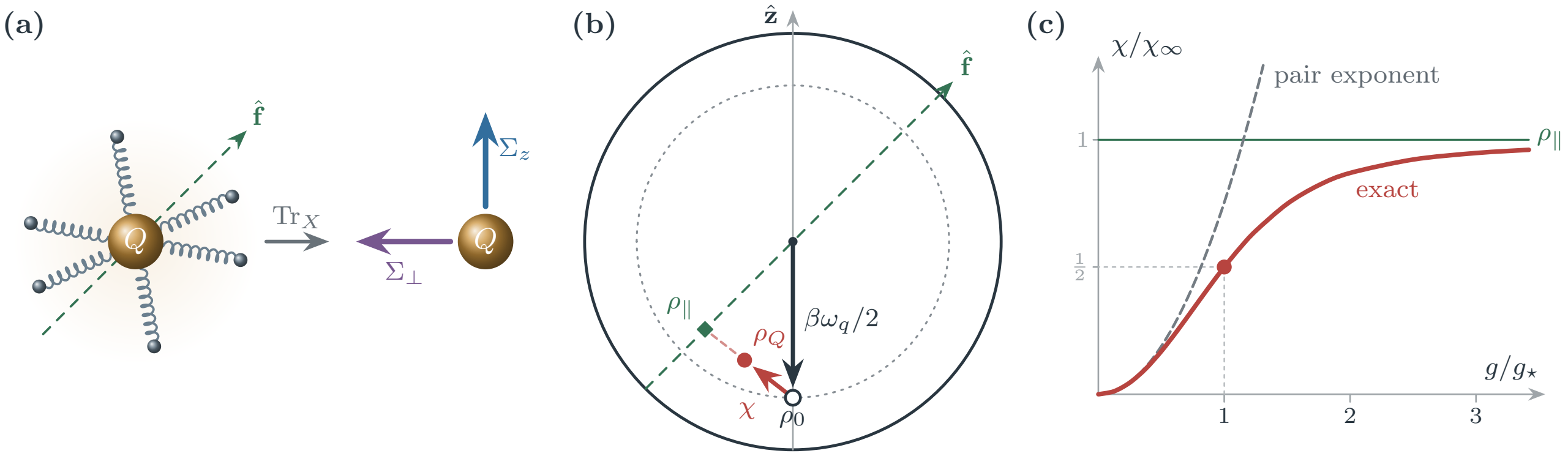
\begin{figure*}[t]
\centering
\definecolor{bathgrey}{HTML}{6B7F8E}
\definecolor{bathblue}{HTML}{326E9D}
\definecolor{bathplum}{HTML}{77578F}
\definecolor{spinred}{HTML}{B7443F}
\definecolor{spinink}{HTML}{293640}
\definecolor{spingold}{HTML}{CC943E}
\definecolor{fgreen}{HTML}{347354}
\begin{tikzpicture}[>=Stealth,font=\footnotesize,text=spinink,line cap=round,line join=round,
  panel/.style={anchor=north west,font=\bfseries\small,inner sep=0pt},
  lab/.style={font=\footnotesize,inner sep=1.5pt},
  tick/.style={font=\scriptsize,inner sep=1pt},
  axis/.style={spinink!45,line width=.5pt},
  dot/.style={circle,fill=#1,inner sep=0pt,minimum size=4.6pt},
  odot/.style={circle,draw=#1,fill=white,line width=.85pt,inner sep=0pt,minimum size=4.6pt}]
\node[panel] at (0,4.85) {(a)};
\begin{scope}[shift={(1.45,2.35)},xscale=-1]
  \shade[inner color=spingold!14,outer color=white] (0,0) circle (1.32);
  \foreach \ang in {10,80,155,190,260,335}{
    \draw[bathgrey,line width=.7pt,decorate,decoration={coil,segment length=2.8pt,amplitude=1.8pt}]
      ({.3*cos(\ang)},{.3*sin(\ang)})--({1.15*cos(\ang)},{1.15*sin(\ang)});
    \shade[ball color=bathgrey] ({1.15*cos(\ang)},{1.15*sin(\ang)}) circle (.075);}
  \draw[->,fgreen,dashed,line width=.7pt] (1,-1)--(-1.2,1.2);
  \node[lab,fgreen,anchor=south west] at (-1.2,1.2) {$\hat{\mathbf f}$};
  \shade[ball color=spingold] (0,0) circle (.3);
  \node[font=\bfseries\small,white] at (0,0) {$Q$};
\end{scope}
\draw[->,spinink!70,line width=1.1pt] (2.86,2.35)--(3.54,2.35) node[midway,above=2pt,lab] {$\Tr_X$};
\begin{scope}[shift={(5.23,2.35)},xscale=-1]
  \shade[ball color=spingold] (0,0) circle (.3);
  \node[font=\bfseries\small,white] at (0,0) {$Q$};
  \draw[->,bathblue,line width=1.7pt] (0,.38)--(0,1.4);
  \node[lab,bathblue,anchor=west] at (-.08,1) {$\Sigma_z$};
  \draw[->,bathplum,line width=1.7pt] (.38,0)--(1.4,0);
  \node[lab,bathplum,anchor=north] at (.87,-.16) {$\Sigma_\perp$};
\end{scope}
\node[panel] at (6.15,4.85) {(b)};
\begin{scope}[shift={(8.55,2.35)},xscale=-1]
  \draw[spinink,line width=.9pt] (0,0) circle (2.25);
  \draw[spinink!55,line width=.6pt,dotted] (0,0) circle (1.6875);
  \draw[axis,->] (0,-2.25)--(0,2.5);
  \node[lab,anchor=east] at (.10,2.46) {$\hat{\mathbf z}$};
  \draw[->,fgreen,dashed,line width=.7pt] (1.59,-1.59)--(-1.73,1.73);
  \node[lab,fgreen,anchor=south west] at (-1.75,1.74) {$\hat{\mathbf f}$};
  \draw[spinred!60,line width=.75pt,dash pattern=on 2pt off 1.6pt] (.5221,-1.2814)--(.9492,-.9492);
  \draw[->,spinink,line width=1.3pt] (0,0)--(0,-1.58);
  \node[lab,anchor=west] at (-.06,-.85) {$\beta\omega_q/2$};
  \draw[->,spinred,line width=1.3pt] (0,-1.6875)--(.4366,-1.3479);
  \node[lab,spinred,anchor=north east] at (.34,-1.68) {$\chi$};
  \fill[spinink] (0,0) circle (.05);
  \node[odot=spinink] at (0,-1.6875) {};
  \node[lab,anchor=north] at (0,-1.77) {$\rho_0$};
  \node[dot=spinred] at (.5221,-1.2814) {};
  \node[lab,spinred,anchor=south west] at (.49,-1.215) {$\rho_Q$};
  \fill[fgreen,draw=white,line width=.3pt] (.9492,-.8492)--(1.0492,-.9492)--(.9492,-1.0492)--(.8492,-.9492)--cycle;
  \node[lab,fgreen,anchor=south east] at (1,-.9) {$\rho_\parallel$};
\end{scope}
\node[panel] at (11.05,4.85) {(c)};
\begin{scope}[shift={(11.85,.7)},xscale=1.36,yscale=2.75]
  \draw[axis,->] (0,0)--(3.55,0);
  \draw[axis,->] (0,0)--(0,1.33);
  \foreach \tk in {1,2,3}{\draw[axis] (\tk,0)--(\tk,-.03);
    \node[tick,anchor=north] at (\tk,-.04) {$\tk$};}
  \draw[axis] (0,.5)--(-.04,.5) node[tick,anchor=east] {$\tfrac12$};
  \draw[axis] (0,1)--(-.04,1) node[tick,anchor=east] {$1$};
  \draw[fgreen,line width=.6pt] (0,1)--(3.42,1);
  \node[lab,fgreen,anchor=west] at (3.44,1) {$\rho_\parallel$};
  \draw[spinink!35,line width=.45pt,dash pattern=on 1pt off 1.5pt] (1,0)--(1,.5)--(0,.5);
  \draw[spinink!65,line width=.85pt,dash pattern=on 3pt off 1.6pt,domain=0:1.31,samples=40] plot (\x,{0.7533*\x*\x});
  \draw[spinred,line width=1.4pt] plot[smooth,tension=.55] coordinates {(0,0) (.125,.0117) (.25,.0458) (.375,.0995) (.5,.1687) (.625,.2483) (.75,.3331) (.875,.4183) (1,.5) (1.125,.5751) (1.25,.6418) (1.5,.7482) (1.75,.8214) (2,.8696) (2.5,.9223) (3,.9479) (3.42,.9605)};
  \node[dot=spinred] at (1,.5) {};
  \node[lab,anchor=south west] at (.06,1.3) {$\chi/\chi_\infty$};
  \node[lab,anchor=south east] at (3.55,.03) {$g/g_\star$};
  \node[lab,spinred,anchor=north] at (2.3,.86) {exact};
  \node[lab,spinink!75,anchor=west] at (1.35,1.25) {pair exponent};
\end{scope}
\end{tikzpicture}
\caption{The exact mean-force spin. (a) A qubit $Q$ couples to a bath of oscillators along $\hat{\mathbf f}$. Tracing out the bath leaves an influence on the spin with just two components, a longitudinal response $\Sigma_z$ and a transverse response $\Sigma_\perp$ (Sec.~\ref{subsec:qubit_exact_geometry}). (b) The Bloch disc through the energy axis $\hat{\mathbf z}$ and the coupling axis $\hat{\mathbf f}$ (Sec.~\ref{sec:physical_regimes}). The Gibbs weight, whose exponent has magnitude $\beta\omega_q/2$, carries the maximally mixed state at the centre to the bare Gibbs state $\rho_0$. The influence of the bath, of magnitude $\chi$, carries it further to the mean-force state $\rho_Q$. As the coupling grows, $\rho_Q$ moves on, close to the dashed chord, to the projected state $\rho_\parallel$ on the coupling axis, its ultrastrong limit. It never crosses the dotted circle through $\rho_0$, the purity bound of Eq.~\eqref{eq:purity_bound}: no coupling makes the spin purer than $\rho_0$. (c) The influence magnitude $\chi$ in a hot bath, as a fraction of its ultrastrong value $\chi_\infty$, against the coupling in units of the crossover coupling $g_\star$ (dot), where the fraction is one half [Eqs.~\eqref{eq:gstar} and~\eqref{eq:hot_chi_profile}]. The pair exponent omits the time-ordering corrections and grows without bound.}
\label{fig:minkowski_hero}
\end{figure*}

%% file: sections/01_introduction.tex
\section{Introduction}
\label{sec:intro}
What does equilibrium look like from the inside? All statistical theories trade on the discarding of irrelevant detail, coarse-graining away local dynamics and retaining only the global constraints demanded by the symmetries of the system. Of these symmetries, the most fundamental is energetic. So fundamental in fact that it is effectively definitional to the description of the system, through its Hamiltonian $H$.  When we combine a constraint on the mean energy with the principle of maximum entropy (the purest example of discarding irrelevance by maximising ignorance), we obtain the canonical description of equilibrium - the thermal \emph{Gibbs state} $\rho\propto e^{-\beta H}$. But what happens when we wish to restore some resolution to the picture? That is, instead of a single monolithic Hamiltonian, we wish to understand equilibrium from the perspective of some particular subsystem it is composed from. 

There is scarcely a topic in modern physics this question does not touch. From the characterisation of exotic phases of matter \cite{Kliesch20144cac7f} to the exploitation of quantum effects in settings that stretch from engines \cite{seifertFirstSecondLaw2016,jarzynskiNonequilibriumWorkTheorem2004,PhysRevE.95.062123,campbellRoadmapQuantumThermodynamics2026,binderThermodynamicsQuantumRegime2018} to circuits \cite{Leamer202411a38e,mccaul2025snacks,BenavidesRiveros202615f056,Kliczkowski2026dca49d,McMahon20264d56f7}, our concerns stretch beyond a system's global equilibrium and into its internal composition. In a measurement the choice is quite literal: counting the photons emitted by a qubit resolves its quantum jumps, whereas measuring a quadrature of the same field gives a diffusive trajectory~\cite{Jacobs20069c7895,Lewalle2020b50c43,Naghiloo2017c39391}. In the quantum setting even the accounting of work depends on what is measured and what it costs to acquire that record \cite{Jacobs201239d848,Deffner20164ea7f2,Maeda2023477929}. It is precisely in this regime that the detail discarded by the global Gibbs state comes back to bite us \cite{DAlessio20168527d1,Nandkishore2015e97084}. 

At first blush the issue appears deceptively trivial, as the difficulty is easily resolved by identification of the subsystem we are seeking to characterise. If we label the degrees of freedom we wish to resolve as $Q$ and the remainder as $X$ the complete Hamiltonian splits into:
\begin{equation}
 H_{\mathrm{tot}}=H_Q+H_X+H_{\mathrm{int}},
 \label{eq:Htot_split_sec3}
\end{equation}
where $H_{\mathrm{int}}$ contains the interactions across the chosen boundary. From a formal perspective, the interior equilibrium of $H_Q$ is obtained simply by tracing out the $X$ system:
\begin{equation}
 \bar\rho_Q(\beta)\equiv\Tr_X e^{-\beta H_{\mathrm{tot}}},\qquad
 \rho_Q(\beta)=\frac{\bar\rho_Q(\beta)}{\Tr_Q\bar\rho_Q(\beta)}.
 \label{eq:intro_rho_bar}
\end{equation}
The Hamiltonian of mean force (HMF), the quantum counterpart of the classical potential of mean force~\cite{Kirkwood1935202cf9}, is the operator on $Q$ whose Gibbs state gives the correct expectation value for \emph{every} observable on $Q$. With the free bath partition function fixing its additive constant, it is defined by~\cite{campisiFluctuationTheoremArbitrary2009,talknerColloquiumStatisticalMechanics2020,trushechkinOpenQuantumSystem2022}
\begin{equation}
 e^{-\beta H_{\mathrm{MF}}(\beta)}
 =\frac{\bar\rho_Q(\beta)}{Z_X(\beta)},\qquad
 Z_X(\beta)=\Tr_X e^{-\beta H_X}.
 \label{eq:intro_hmf_def}
\end{equation}

Equivalently, the entanglement (or modular) Hamiltonian $-\log\rho_Q$ of this thermal subsystem is $\beta H_{\mathrm{MF}}$ up to an additive scalar~\cite{Kuwahara2025960912,Dalmonte2022e7abce}.

From this perspective, the necessary calculation needed to understand equilibrium from the inside out is simple. In principle we need only calculate $H_{\mathrm{MF}}(\beta)$ to probe equilibrium around whatever partition we choose. In \emph{principle}. In practice the problem is a truly gruesome one, combining two decidedly nonlinear operations in the logarithm of a partial trace. This makes the usual perturbative approaches to physics of limited use. Broadly speaking, existing approaches fall
into three categories, none of which resolves the question in general. The first is to restrict the problem to its solvable limits. These include quantum non-demolition (QND) couplings~\cite{campisiTalknerHanggi2009Solvable}, quadratic models of a damped oscillator~\cite{grabertQuantumBrownianMotion1988,hiltHamiltonianMeanForce2011,subasiEquilibriumStates2012} and the projection onto coupling eigenspaces in the ultrastrong limit~\cite{cresserWeakUltrastrongCoupling2021a}. Quadratic models also allow the reduced partition function to be studied at finite damping~\cite{hanggiFiniteQuantumDissipation2008,ingoldSpecificHeatAnomalies2009} and with a finite bath~\cite{duGeneralizedHamiltonianMeanforce2025a}.

The second approach is to identify a parameter in which to expand. One can expand in the bare coupling~\cite{breuerTheoryOpenQuantum2002,cresserWeakUltrastrongCoupling2021a,correaPotentialRenormalisationLamb2025} or, at high temperature, in the inverse temperature~\cite{burkeStructureHamiltonianMean2024}. Reaction-coordinate mappings bring a collective bath coordinate into the system~\cite{nazirReactionCoordinateMapping2018,IlesSmithDijkstraLambertNazir2016,ShubrookIlesSmithNazir2025}, and a subsequent polaron transformation can then dress that coordinate before truncation~\cite{AntoSztrikacsNazirSegal2023}. Here the transformations themselves are exact, but it is the expansion in the residual interaction or the truncation of the enlarged system that limits the resulting approximation.

Finally we have the option of non-perturbative methods. The equilibrium weight can be obtained from an imaginary-time path integral~\cite{feynmanTheoryGeneralQuantum1963a,caldeiraQuantumTunnellingDissipative1983a,hubbardCalculationPartitionFunctions1959a,stratonovich1957QDistro,stockburgerExactNumberRepresentation2002,moixEquilibriumreducedDensityMatrix2012,chenRigorousStochasticMatrix2014}, with solutions obtained by propagating a hierarchy of auxiliary density operators~\cite{tanimuraReducedHierarchicalEquations2014,songCalculationCorrelatedInitial2015}, or by averaging of stochastic Liouville dynamics   \cite{stockburgerSimulatingSpinbosonDynamics2004, PhysRevB.95.125124}
. These methods can capture system-bath correlations beyond weak coupling~\cite{w3nw-hbjc}, but the trade-off is that calculating $\rho_Q(\beta)$ numerically sheds little light on the precise operatorial form of $H_{\mathrm{MF}}(\beta)$.

Based on this brief survey, it appears that however one seeks to calculate the HMF, there is some fundamental obstruction that prevents analytic calculation. Either we employ expansions with severely limited domains of applicability, or we rely on brute numerics. Here, we show it is possible to have the best of both worlds and present an \emph{exact} calculation of the HMF for a general harmonic environment\footnote{Surprisingly the extension to anharmonic environments (including spin-baths) is relatively straightforward. A full treatment will follow in future work}. Our starting point is the quenched-density construction of Ref.~\cite{mccaulMeanForceHamiltoniansInfluence2026}, recapitulated in Sec.~\ref{sec:quenched}. From this we establish in Sec.~\ref{sec:hmf} its correspondence with the mean-force state and through it the HMF. As shown in Ref.~\cite{mccaulMeanForceHamiltoniansInfluence2026}, for a QND-type interaction (i.e. \([H_Q,H_{\mathrm{int}}]=0\)), it is possible to analytically average the quenched-density to recover the HMF. In this case the result is identical to both the corresponding classical calculation, and the quantum weak-coupling limit. 

Our essential contribution is therefore to generalise this result and obtain the intrinsically quantum contribution to the mean force. To do so in Sec.~\ref{sec:generating_function} we generalise the averaging procedure, obtaining the exact influence expressed through ordered Green's functions of the coupling. The imaginary time-ordering corrections generated by this process are analysed in App.~\ref{app:gaussian_averaging}, while App.~\ref{app:ordered_gap_exponent} shows they can be systematically characterised diagrammatically, and evaluated through their complex residues. Section~\ref{sec:qubit_closure} then demonstrates that with an exact expression for the environment influence, the Hamiltonian of mean force closes on the algebra generated by the system Hamiltonian and the coupling, so that its logarithm can be taken exactly.

The consequences of this are remarkably far-reaching, and uniquely quantum mechanical. Section~\ref{subsec:qubit_exact_geometry} applies the result to the simplest non-trivial instance of the \emph{spin-boson model}. The exact solution reveals a geometric organisation of the Bloch sphere that has no
analogue in the commuting limit. Every time-ordering correction enters through just two responses of the spin to the environment, one longitudinal and one transverse (Appendix~\ref{app:algebraic_closure_qubit}). A convergent sum over the histories of the spin through imaginary-time evaluates both at any coupling and temperature [Fig.~\ref{fig:minkowski_hero}(a)]. In the Bloch ball, read as a space of velocities, the bath influence then acts on the spin as Lorentz boosts [Fig.~\ref{fig:minkowski_hero}(b)], enabling a geometric interpretation of the reduced state (Sec. \ref{subsec:relativity}). In particular, this identification turns a purity bound on the mean-force state set by the temperature into a speed limit, and we can thus identify the Bloch radius with speed in a relativistic picture. This gives temperature a role analogous to the speed of light, while the coherence generated relative to the bare spin's energy basis can be identified with a space-like interval.  Section~\ref{sec:physical_regimes} then follows the exact spin across coupling and temperature regimes. It derives a single function parametrised by temperature and coupling which marks the crossover from weak to strong coupling (Sec.~\ref{subsec:crossover}), and recovers the known ultrastrong coupling limit \cite{cresserWeakUltrastrongCoupling2021a,leggettDynamicsDissipativeTwostate1987} [Fig.~\ref{fig:minkowski_hero}(c)]. It further demonstrates that this limit is only reached when all orders of time-ordering corrections are accounted for, without which the state becomes pure at sufficiently strong coupling (Sec.~\ref{subsec:limits}). This - in conjunction with the purity bound - furnishes the time-ordering corrections with an inertial interpretation. The complete effect of the bath influence is instead to both shift the \emph{effective} temperature that the populations of the spin report while simultaneously building coherence relative to the bare-spin's energy basis (Sec.~\ref{subsec:purity}). This coherence then stores work that a unitary stroke can extract, which we examine in Sec.~\ref{subsec:heat_engine_work}.  At zero temperature the same histories give the reduced ground state, and in Sec.~\ref{subsec:ground_state} we give numerical confirmation of its agreement with exact diagonalisation, quantum Monte Carlo and the numerical renormalisation group in the regimes these numerical methods are reliable. Supporting calculations, bounds and outline of numerical methods employed are set out in Appendices~\ref{app:qubit_ordering_bounds}-\ref{app:numerics}, and we close with a discussion of the results in Sec.~\ref{sec:discussion}.

%% file: sections/02_quenched_representation.tex
\section{Quenched representation and influence functional\label{sec:quenched}\label{sec:model}}
Our starting point is to specialise the total Hamiltonian in Eq. \eqref{eq:Htot_split_sec3} with an interaction of the form
\begin{equation}
    H_{\mathrm{int}} = f \otimes B,
    \label{eq:Hint_general_f_B}
\end{equation}
where $f$ acts on $Q$ and $B$ on $X$. The quenched representation of Ref.~\cite{mccaulMeanForceHamiltoniansInfluence2026} expresses the reduced equilibrium weight of Eq.~\eqref{eq:intro_rho_bar}, divided by the free bath partition function of Eq.~\eqref{eq:intro_hmf_def}, as an average over stochastic propagators:
\begin{align}
    \frac{\bar{\rho}_Q(\beta)}{Z_X(\beta)} &= \mathbb E_\xi\big[U_\xi(\beta)\big],
    \label{eq:quenched_identity_main}\\
    U_\xi(\beta) &\equiv \mathcal T_\tau \exp\!\left[-\int_0^\beta d\tau\,\big(H_Q+\xi(\tau)f\big)\right],
    \label{eq:quenched_propagator_sec3}
\end{align}
where $\xi(\tau)$ is a stochastic process whose statistics encode the bath correlations, and $ \mathcal T_\tau$ denotes time-ordering in imaginary time. Regardless of the precise form of bath and coupling, the reduced density will always be describable in this form. 

This result can be understood intuitively by first observing that since the environment influence can only enter through the system coupling $f$, its influence can be captured by attaching a $\tau$-dependent driving field to $f$~\cite{huQuantumBrownianMotion1992,mccaulHowWinFriends2021b}. If this were a single deterministic field however, it would correspond to the bath exerting the \emph{same} back-action history for every microscopic bath configuration. The partial $\Tr_X$ is an averaging over many bath microstates in the thermal ensemble, and is therefore necessarily an average over histories in imaginary time. The quenched representation simply makes this averaging explicit. For each realisation $\xi(\tau)$ the system evolves under an imaginary-time Hamiltonian $H_Q+\xi(\tau)f$, and the physical state  is then recovered by averaging over $\xi(\tau)$, whose statistics map to the bath-induced response kernel. Crucially $\xi(\tau)$ is not a physically observable trajectory, and as such the quenched state can only be identified with the physical mean-force state after averaging. 

We may understand what formal properties are demanded of $\xi$ by considering the influence functional it is required to match. This is most easily formulated working in the bath interaction picture: 
\begin{equation}
    B(\tau) \equiv e^{\tau H_X} B e^{-\tau H_X},\qquad \tau\in[0,\beta],\label{eq:bath_interaction_operator}
\end{equation}
and defining the bath thermal state $\rho_X \equiv e^{-\beta H_X}/Z_X$.
For an arbitrary c-number source $j(\tau)$ coupled linearly to $B(\tau)$, the bath generates a
(time-ordered) functional
\begin{equation}
    \mathcal Z_X[j]
    \equiv \Tr_X\!\left[\mathcal T_\tau \exp\!\left(-\int_0^\beta d\tau\, j(\tau)\,B(\tau)\right)\rho_X\right].
    \label{eq:bath_generating_functional}
\end{equation}
Here $j(\tau)$ is introduced as an external c-number source used to generate ordered bath correlators by functional differentiation.  More generally, $j(\tau)$ may be any object commuting with the bath algebra (e.g. a system operator tensored with $\mathbb I_X$). In the influence-functional derivation it is ultimately supplied by $f$, the part of $H_{\mathrm{int}}$ coupling to the system part. As ever, it becomes a c-number function in the path-integral representation. From this, the bath contribution to the effective Euclidean action can be written as \cite{feynmanTheoryGeneralQuantum1963a,grabertQuantumBrownianMotion1988,caldeiraQuantumTunnellingDissipative1983a}
\begin{equation}
    \mathcal F[f] \equiv \mathcal Z_X[f],
    \qquad
    \Phi[f] \equiv \log \mathcal F[f].
    \label{eq:influence_functional_definition}
\end{equation}
A key structural fact is that $\Phi[f]=\log\mathcal F[f]$ is the \emph{cumulant generating functional} of the bath operator $B(\tau)$ with respect to the thermal state. Concretely, the generalised
(time-ordered) cumulant theorem implies the connected expansion
\cite{Kubo1962,breuerTheoryOpenQuantum2002}
\begin{align}
\Phi[f]
&=
\sum_{n\ge 1}\frac{(-1)^n}{n!}\!\!\int_0^\beta\!\! d\tau_1\cdots d\tau_n\, \notag\\
&\quad\times K^{(n)}(\tau_1,\ldots,\tau_n)\,
f(\tau_1)\cdots f(\tau_n),
\label{eq:influence_cumulant_expansion}
\end{align}
where the kernels $K^{(n)}$ are the \emph{connected} (cumulant) bath correlators, defined via \cite{DasThermalFieldTheory}
\begin{equation}
    K^{(n)}(\tau_1,\ldots,\tau_n)
    \equiv
    \big\langle \mathcal T_\tau B(\tau_1)\cdots B(\tau_n)\big\rangle_c.
    \label{eq:Kn_as_connected_bath_correlators}
\end{equation}
The explicit connection back to Eq.~\eqref{eq:bath_generating_functional} is given via its functional differentiation:
\begin{align}
    &\big\langle \mathcal T_\tau B(\tau_1)\cdots B(\tau_n)\big\rangle_c\notag\\
    &\qquad= (-1)^n \left. \frac{\delta^n \log \mathcal Z_X[j]}{\delta j(\tau_1)\cdots\delta j(\tau_n)} \right|_{j=0}.
    \label{eq:connected_correlator_oneliner}
\end{align}
The bath influence is then completely characterised by the hierarchy $\{K^{(n)}\}_{n\ge1}$. 

To connect the influence functional back to the quenched density, we use the fact that the bath
influence depends on the system history only through the linear functional $\int_0^\beta d\tau\, f(\tau)B(\tau)$. One may therefore represent $\mathcal F[f]$ as the (generalised) characteristic functional of an
auxiliary field $\xi(\tau)$ \cite{hubbardCalculationPartitionFunctions1959a,stratonovich1957QDistro,stockburgerExactNumberRepresentation2002}:
\begin{equation}
\mathcal F[f]
=
\mathbb E_\xi\!\left[\exp\!\left(-\int_0^\beta d\tau\,\xi(\tau)\,f(\tau)\right)\right],
\label{eq:noise_characteristic_functional}
\end{equation}
where $\mathbb E_\xi[\cdot]$ denotes averaging with respect to a (possibly complex) measure on
$\xi$-histories chosen such that Eq.~\eqref{eq:noise_characteristic_functional} holds. Since $\xi(\tau)$ is a commuting $c$-number field, its $n$-point moments are symmetric under
permutations of the time arguments. The influence kernels $K^{(n)}$ fix the \emph{cumulants} of
$\xi$ via
\begin{equation}
\big\langle \xi(\tau_1)\cdots \xi(\tau_n)\big\rangle_c
=
K^{(n)}(\tau_1,\ldots,\tau_n).
\label{eq:xi_cumulants_equal_K}
\end{equation}
Consequently, the ordinary correlation functions of the noise are obtained from
$\{K^{(m)}\}$ by the standard moment-cumulant relations:
\begin{equation}
\big\langle \xi(\tau_1)\cdots \xi(\tau_n)\big\rangle
=
\sum_{\pi\in\mathcal P_n}\;
\prod_{C\in\pi}
K^{(|C|)}\!\big(\{\tau_i\}_{i\in C}\big),
\label{eq:moment_cumulant_partition}
\end{equation}
where $\mathcal P_n$ denotes the set of all partitions of the index set $\{1,\ldots,n\}$, and $C$ are the disjoint blocks of a given partition $\pi \in \mathcal P_n$. After shifting the mean so that $K^{(1)}(\tau)=\langle\xi(\tau)\rangle=0$, one has (for example)
\begin{align}
\big\langle \xi(\tau_1)\xi(\tau_2)\big\rangle
&= K^{(2)}(\tau_1,\tau_2),\label{eq:noise_second_moment}\\
\big\langle \xi(\tau_1)\xi(\tau_2)\xi(\tau_3)\big\rangle
&= K^{(3)}(\tau_1,\tau_2,\tau_3),\label{eq:noise_third_moment}\\
\big\langle \xi(\tau_1)\xi(\tau_2)&\xi(\tau_3)\xi(\tau_4)\big\rangle \notag\\
&= K^{(4)}(\tau_1,\tau_2,\tau_3,\tau_4) \notag\\
& \quad + K^{(2)}(\tau_1,\tau_2)K^{(2)}(\tau_3,\tau_4) \notag\\
& \quad + K^{(2)}(\tau_1,\tau_3)K^{(2)}(\tau_2,\tau_4) \notag\\
& \quad + K^{(2)}(\tau_1,\tau_4)K^{(2)}(\tau_2,\tau_3).\label{eq:noise_fourth_moment}
\end{align}

%% file: sections/03_quenched_density_and_hmf.tex
\section{Quenched density and the Hamiltonian of mean force \label{sec:hmf}}
The Hamiltonian of mean force is, by definition, the operator whose Gibbs form reproduces the
system's reduced equilibrium state. With its additive constant fixed as in Eq.~\eqref{eq:intro_hmf_def}, we have~\cite{trushechkinOpenQuantumSystem2022,campbellRoadmapQuantumThermodynamics2026}
\begin{align}
\bar{\rho}_Q(\beta)&\equiv \Tr_X e^{-\beta H_{\mathrm{tot}}},\notag\\
H_{\mathrm{MF}}(\beta)&\equiv-\frac{1}{\beta}\log\frac{\bar{\rho}_Q(\beta)}{Z_X(\beta)}.
\label{eq:rhobar_and_HMF_tilde}
\end{align}
The quenched representation in Eq.~\eqref{eq:quenched_identity_main} supplies an exact stochastic
parametrisation of the unnormalised mean-force Gibbs operator $\bar{\rho}_Q(\beta)/Z_X(\beta)$ by making the
bath trace an explicit average over imaginary-time back-action histories. Combining
Eq.~\eqref{eq:quenched_identity_main} with Eq.~\eqref{eq:rhobar_and_HMF_tilde} yields
\begin{equation}
H_{\mathrm{MF}}(\beta)
=
-\frac{1}{\beta}\log \mathbb E_\xi\!\left[U_\xi(\beta)\right].\label{eq:hmf_quenched_log}
\end{equation}
Thus, constructing the mean-force Hamiltonian reduces to evaluating a stochastic average and then
compressing the result via an operator logarithm. The conditions for being able to perform this average exactly are the focus of the present work. 

 To make the handling of this problem more concrete, we shall specialise the environment to the Caldeira-Leggett model, where the bath is a collection of harmonic oscillators ($H_X=\sum_k \omega_k b_k^\dagger b_k$) and the coupling is linear in bath coordinates ($B=\sum_k c_k x_k$). None of the results that follow are essentially dependent on this choice, and a generalisation to anharmonic environments is (relatively) straightforward.  Life is hard enough as it is however, and in the present treatment we restrict our scope to the harmonic case. In this setting, the auxiliary field $\xi(\tau)$ becomes a stationary zero-mean Gaussian process completely characterized by its covariance
\begin{equation}
    \mathbb E_\xi[\xi(\tau)\xi(\tau')] = K(\tau-\tau').\label{eq:gaussian_covariance}
\end{equation}
The kernel $K(\tau)$ is determined by the bath spectral density $J(\omega)=\frac{\pi}{2}\sum_k \frac{c_k^2}{m_k\omega_k}\delta(\omega-\omega_k)$ via the relation~\cite{weissQuantumDissipativeSystems2012}
\begin{equation}
    K(\tau)=\frac{1}{\pi}\int_0^\infty d\omega\,J(\omega)\,
    \frac{\cosh\!\big(\omega(\beta/2-|\tau|)\big)}{\sinh(\beta\omega/2)}.
    \label{eq:K_explicit_cosh}
\end{equation}
A key property of this kernel is its integrated strength. Integrating Eq.~\eqref{eq:K_explicit_cosh} yields
\begin{align}
    \int_0^\beta d\tau\,K(\tau) 
    &= \frac{1}{\pi}\int_0^\infty \!\!d\omega\,J(\omega) \int_0^\beta d\tau\, \frac{\cosh\!\big(\omega(\beta/2-|\tau|)\big)}{\sinh(\beta\omega/2)} \nonumber\\
    &= \frac{1}{\pi}\int_0^\infty \!\!d\omega\,J(\omega)\,\frac{2}{\omega} \nonumber\\
    &= 2\lambda,
    \label{eq:int_K_2lambda}
\end{align}
where $\lambda$ is the explicit reorganisation energy. Consequently, the total variance of the integrated noise field $\Xi = \int_0^\beta d\tau\,\xi(\tau)$ grows linearly with inverse temperature:
\begin{equation}
    \mathbb E_\xi[\Xi^2] = \int_0^\beta \!\!d\tau\!\int_0^\beta \!\!d\tau'\,K(\tau-\tau') = 2\beta\lambda.
    \label{eq:integrated_variance_linear}
\end{equation}

In the case that the system and its coupling commute, $[H_Q,f]= 0$ and $f$ is $\tau$-independent in imaginary time. In this instance time ordering drops out, and the average is given by \cite{mccaulMeanForceHamiltoniansInfluence2026}:
\begin{equation}
    \bar{\rho}_Q(\beta)=Z_X(\beta)\,
    \exp\!\left[-\beta\left(H_Q-\lambda f^2\right)\right],
    \label{eq:rho_commuting_closed_sec3}
\end{equation}
which in turn yields
\begin{equation}
    H_{\mathrm{MF}}(\beta)=
    H_Q-\lambda f^2.
    \label{eq:Heff_commuting_limit}
\end{equation}

Notably this correction to  $H_{\mathrm{MF}}(\beta)$ is entirely \emph{classical} \cite{mccaulMeanForceHamiltoniansInfluence2026}. This is hardly surprising, but emphasises that quantum effects \emph{must} stem from non-commutativity. A truly quantum theory of thermodynamics therefore only makes meaningfully distinct predictions when $[H_Q,f]\neq 0$. In this case, the noise enters through a noncommuting operator inside $\mathcal T_\tau$, and our calculational difficulties begin in earnest. We now attack this problem directly, deriving conditions under which $H_{\mathrm{MF}}(\beta)$ possesses a closed form. 

We note that the constant shift is physically equivalent to assuming weak coupling between the system and the bath with a renormalized Hamiltonian but no change in temperature \cite{huang2020strongcouplingquantumthermodynamics}. In this case, the free energy of the system in the energy eigenbasis is simply given by
\begin{equation}
 F_Q = -\beta^{-1}\ln\sum_n e^{-\beta(E_n - \lambda f_n^2)},
\end{equation}
and the standard thermodynamic definitions are valid. Further, for external work $W$ done on the system, the total free energy change $\Delta F_{\rm tot} = \Delta F_Q$ and the Jarzynski equation \cite{jarzynskiNonequilibriumWorkTheorem2004} $\langle e^{-\beta W}\rangle = e^{-\beta\Delta F_Q}$ holds.

%% file: sections/04_generating_function.tex
\section{Generating-function structure of the influence operator\label{sec:generating_function}}

\subsection{Quenched propagator and Gaussian resummation\label{subsec:gaussian_resum}}

The starting point is the quenched propagator [Eq.~\eqref{eq:quenched_propagator_sec3}] introduced in Sec.~\ref{sec:quenched}. In the imaginary-time
interaction picture with respect to $H_Q$, the unnormalised reduced equilibrium operator takes the form
\begin{align}
        \frac{\bar\rho_Q(\beta)}{Z_X(\beta)}
        & = e^{-\beta H_Q}\,\langle W_\xi(\beta)\rangle_\xi, \label{eq:Wxi_rhobar_def}\\
        W_\xi(\beta)
        & \equiv \mathcal{T}_\tau\exp\!\left[-\int_0^\beta\!d\tau\,\xi(\tau)\,\tilde f(\tau)\right],
\label{eq:interaction_picture_ordered_noise}
\end{align}
where $\tilde f(\tau)=e^{\tau H_Q}fe^{-\tau H_Q}$ and the noise covariance is
$\langle\xi(\tau)\xi(\tau')\rangle_\xi=K(\tau-\tau')$. Appendix~\ref{app:gaussian_averaging} gives the Gaussian average in Eq.~\eqref{eq:interaction_picture_ordered_noise}. Writing $W$ for this average, we define the \emph{influence exponent} by
\begin{equation}
 W(\beta)\equiv\langle W_\xi(\beta)\rangle_\xi,\qquad \Delta(\beta)\equiv\log W(\beta),
 \label{eq:Wbar_cumulant}
\end{equation}
and denote its leading term, the contribution of a single ordered pair [Eq.~\eqref{eq:folded_pair_integral}], by
\begin{equation}
    \Delta_2(\beta)
    \equiv\int_0^\beta\!d\tau\int_0^\tau\!d\tau'\,
    K(\tau-\tau')\,\tilde f(\tau)\tilde f(\tau').
    \label{eq:Delta_def}
\end{equation}
We first follow this pair through the system to see how the bath dresses a level or mixes two levels. Retaining $\Delta_2$ alone, the \emph{pair exponent}, is the \emph{pair-ordering approximation}. In terms of the full $\Delta$, Eq.~\eqref{eq:Wxi_rhobar_def} reads exactly
\begin{equation}
    \frac{\bar\rho_Q(\beta)}{Z_X(\beta)}=e^{-\beta H_Q}\,e^{\Delta(\beta)}.
    \label{eq:rhobar_product}
\end{equation}
When the coupling operators commute at all times, $\Delta=\Delta_2$. Otherwise the first \emph{time-ordering correction} is Eq.~\eqref{eq:two_pair_ordering_correction}, while Appendix~\ref{app:ordered_gap_exponent} gives the corrections at all orders. To build intuition for how $\Delta$ is to be handled, we now show how $\Delta_2$ can be characterised in terms of a set of ordered Green's functions, which naturally describe the general case in diagrammatic form.

\subsection{The ordered Green's function and frequency compression\label{subsec:green_function}}
To build the Green's function picture,  we work in the energy basis of $H_Q$.
Let $H_Q\ket{i}=E_i\ket{i}$, so that the matrix elements of the interaction-picture operator are
\begin{equation}
    \tilde f_{ij}(\tau)
    = \bra{i}\tilde f(\tau)\ket{j}
    = f_{ij}\,e^{\omega_{ij}\tau},
    \qquad
    \omega_{ij}\equiv E_i-E_j.
    \label{eq:ftilde_matrix_elements}
\end{equation}
Substituting into Eq.~\eqref{eq:Delta_def} and expanding in the eigenbasis, the pair contribution
takes the spectral form
\begin{equation}
    \Delta_2(\beta) = \sum_{i,j}(\Delta_2)_{ij}\,\ket{i}\!\bra{j},
    \label{eq:Delta_spectral}
\end{equation}
where inserting the intermediate levels $\ket{k}$ between the two coupling operators gives
\begin{equation}
    (\Delta_2)_{ij}
    = \sum_k f_{ik}\,f_{kj}\,G^{>}(\omega_{ik},\omega_{kj}),
    \label{eq:Delta_matrix_elements}
\end{equation}
where all bath and temperature dependence has been absorbed into the \emph{ordered Green's function}
\begin{equation}
    G^{>}(\omega_1,\omega_2)
    \equiv\int_0^\beta\!d\tau\int_0^\tau\!d\tau'\,
    K(\tau-\tau')\,e^{\omega_1\tau+\omega_2\tau'}.
    \label{eq:Ggt_def}
\end{equation}
In standard finite-temperature perturbation theory, analogous time-ordered integrals are evaluated using discrete Matsubara frequencies, but here the integration instead projects the bath response directly onto the Laplace frequencies set by the system's own energy differences, with the superscript $>$ recording that $\tau>\tau'$ throughout the integration domain. The double integral in Eq.~\eqref{eq:Ggt_def} collapses to a one-dimensional Laplace transform
upon changing variables to $u=\tau-\tau'$ and $v=\tau'$:
\begin{equation}
    G^{>}(\omega_1,\omega_2)
    = \frac{e^{\beta\omega_1}\mathcal{K}(\omega_2)-\mathcal{K}(\omega_1)}{\omega_1+\omega_2},
    \label{eq:Ggt_closed_form}
\end{equation}
where
\begin{equation}
    \mathcal{K}(\omega)\equiv\int_0^\beta du\,K(u)\,e^{\omega u}
    \label{eq:K_laplace}
\end{equation}
is the bare Laplace transform of the bath kernel. Eq.~\eqref{eq:Ggt_closed_form} is an exact closed form for the nonresonant pair Green function, $\omega_1+\omega_2\neq 0$. The bath enters this term through its Laplace transform at the frequencies selected by the system transitions. At resonance the two transition gaps sum to zero, and the triangular integral then gives
\begin{equation}
    R(\omega)\equiv G^{>}(\omega,-\omega)
    = \int_0^\beta\!(\beta-u)\,K(u)\,e^{\omega u}\,du,
    \label{eq:R_resonant}
\end{equation}
where the factor $(\beta-u)$ is the available imaginary time after a bath correlation at
separation $u$. The resonant kernel thus accumulates bath memory over the full thermal interval,
regulated by the finiteness of $\beta$.

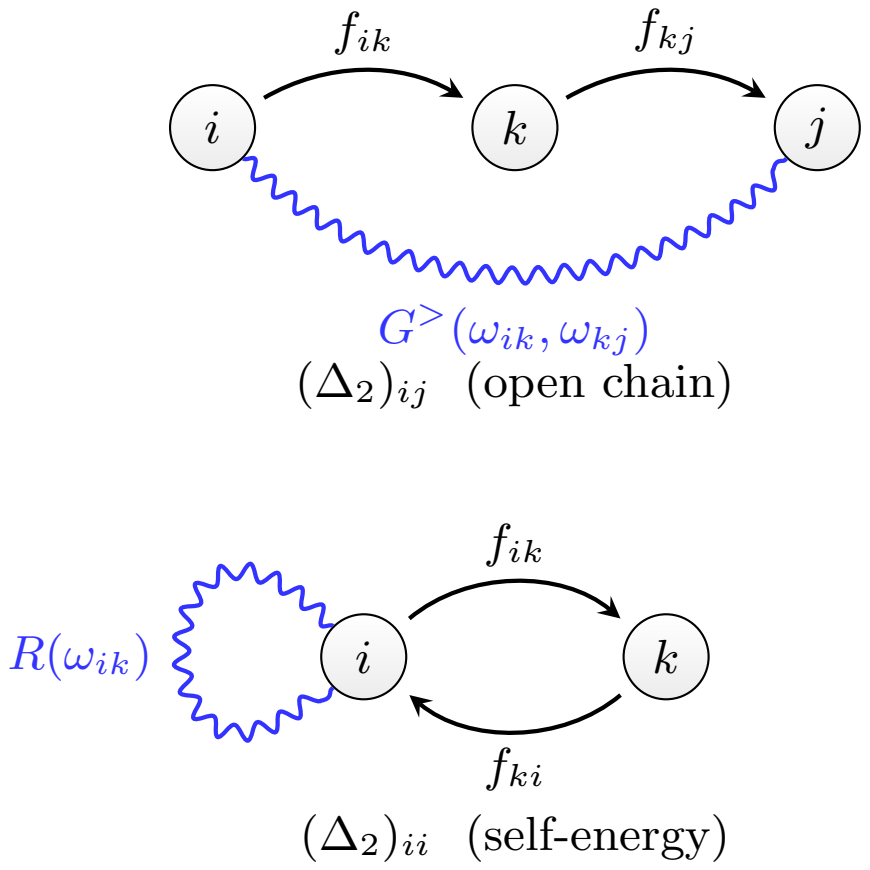
\begin{figure}[t]
  \centering
  \begin{tikzpicture}[>=stealth, node distance=1.8cm,
      site/.style={circle, draw, top color=white, bottom color=gray!15, inner sep=2pt, minimum size=16pt},
      prop/.style={->, thick, shorten >=3pt, shorten <=3pt}]

    \path (-.52,3.5) (4.65,3.5);
    \node[site] (i1) at (0,3.5)   {$i$};
    \node[site] (j1) at (2,3.5)   {$k$};
    \node[site] (l1) at (4,3.5)   {$j$};
    \draw[prop] (i1) to[bend left=30] node[above,font=\small]{$f_{ik}$} (j1);
    \draw[prop] (j1) to[bend left=30] node[above,font=\small]{$f_{kj}$} (l1);
    \draw[decorate, decoration={snake,amplitude=1.5pt,segment length=5pt},
          thick, blue!80] (i1) to[bend right=45] node[below=0.1cm,font=\small]{$G^{>}(\omega_{ik},\omega_{kj})$} (l1);
    \node[font=\small] at (2, 1.8) {$(\Delta_2)_{ij}$ \ (open chain)};

    \node[site] (i2) at (1,0)   {$i$};
    \node[site] (j2) at (3,0)   {$k$};
    \draw[prop] (i2) to[bend left=40] node[above,font=\small]{$f_{ik}$} (j2);
    \draw[prop] (j2) to[bend left=40] node[below,font=\small]{$f_{ki}$} (i2);
    \draw[decorate, decoration={snake,amplitude=1.5pt,segment length=5pt},
          thick, blue!80] (i2) .. controls (-0.5, 1.5) and (-0.5, -1.5) .. node[left=0.1cm,font=\small]{$R(\omega_{ik})$} (i2);
    \node[font=\small] at (2, -1.2) {$(\Delta_2)_{ii}$ \ (self-energy)};

  \end{tikzpicture}
  \caption{Diagrams for the pair contribution $\Delta_2(\beta)$ in the $H_Q$ eigenbasis.
    \textit{Top}: The off-diagonal element $(\Delta_2)_{ij}$ (open chain) sums over intermediate levels $k$,
    weighted by the bath propagator $G^{>}(\omega_{ik},\omega_{kj})$ (wavy line) and two coupling
    matrix elements of $f$ (arrows). The path $i\to k\to j$ is drawn in matrix-product order: the rightmost factor acts first on $\ket j$.
    \textit{Bottom}: The diagonal element $(\Delta_2)_{ii}$ (self-energy) is a closed loop $i\!\to\!k\!\to\!i$;
    the resonant condition $\omega_1+\omega_2=0$ is satisfied, and the bath propagator collapses to
    $R(\omega_{ik})$.}
  \label{fig:delta_diagrams}
\end{figure}

The structure of Eq.~\eqref{eq:Delta_matrix_elements} admits a pleasingly simple diagrammatic reading, illustrated in Fig.~\ref{fig:delta_diagrams}. To isolate the physically distinct effects of the bath, we partition the pair contribution into its secular (diagonal) and mixing (off-diagonal) components, $\Delta_2 = \Delta_{2,\parallel} + \Delta_{2,\perp}$. The secular sector $\Delta_{2,\parallel} \equiv \sum_i (\Delta_2)_{ii}\ket{i}\!\bra{i}$ singles out the \emph{closed loops} $i\to k\to i$, for which $\omega_{ik}+\omega_{ki}=0$ identically. The resonance condition then forces
the bath propagator onto $R(\omega_{ik})$, the object that accumulates bath memory over the whole
thermal interval. The diagonal elements therefore give the pair contribution to the \emph{self-energy} dressing of the $i$-th energy level by all levels $k$ it is coupled to:
\begin{equation}
    (\Delta_2)_{ii} = \sum_k\lvert f_{ik}\rvert^2\,R(\omega_{ik}).
    \label{eq:Delta_selfenergy}
\end{equation}

Conversely, the mixing sector $\Delta_{2,\perp} \equiv \sum_{i\neq j} (\Delta_2)_{ij}\ket{i}\!\bra{j}$ describes \emph{open chains} $i\to k\to j$, which join distinct endpoints. Using the closed form in Eq.~\eqref{eq:Ggt_closed_form}, the components with $\omega_{ij}\ne0$ can be expressed directly in terms of the Laplace-transformed bath kernel $\mathcal{K}(\omega)$:
\begin{equation}
    (\Delta_2)_{ij}
    =\sum_k\frac{f_{ik}f_{kj}}{\omega_{ij}}\big[
       e^{\beta\omega_{ik}}\mathcal{K}(\omega_{kj})
       -\mathcal{K}(\omega_{ik})\big],
    \label{eq:Delta_mixing_Laplace}
\end{equation}
\par

\begin{figure}[t]
  \centering
  \begin{tikzpicture}[vertex/.style={circle,draw,fill=gray!15,inner sep=0pt,minimum size=4pt},
      bath/.style={blue!80,thick,decorate,decoration={snake,amplitude=.65pt,segment length=3pt}},
      font=\small]
    \node[anchor=east] at (-.25,0) {$L_4={}$};
    \begin{scope}[shift={(0,0)}]
      \draw[thick] (-.17,0)--(2.06,0);
      \draw[bath] (0,0) .. controls (0,0.65) and (0.63,0.65) .. (0.63,0);
      \draw[bath] (1.26,0) .. controls (1.26,0.65) and (1.89,0.65) .. (1.89,0);
      \foreach \x/\lab in {0/1,0.63/2,1.26/3,1.89/4}
        \node[vertex,label={[font=\scriptsize,label distance=1pt]below:$\lab$}] at (\x,0) {};
    \end{scope}
    \node at (2.65,0) {$+$};
    \begin{scope}[shift={(3.55,0)}]
      \draw[thick] (-.17,0)--(2.06,0);
      \draw[bath] (0,0) .. controls (0,0.8) and (1.26,0.8) .. (1.26,0);
      \draw[bath] (0.63,0) .. controls (0.63,0.8) and (1.89,0.8) .. (1.89,0);
      \foreach \x/\lab in {0/1,0.63/2,1.26/3,1.89/4}
        \node[vertex,label={[font=\scriptsize,label distance=1pt]below:$\lab$}] at (\x,0) {};
    \end{scope}
    \node[anchor=east] at (-.25,-1.40) {$+$};
    \begin{scope}[shift={(0,-1.4)}]
      \draw[thick] (-.17,0)--(2.06,0);
      \draw[bath] (0,0) .. controls (0,1.04) and (1.89,1.04) .. (1.89,0);
      \draw[bath] (0.63,0) .. controls (0.63,0.46) and (1.26,0.46) .. (1.26,0);
      \foreach \x/\lab in {0/1,0.63/2,1.26/3,1.89/4}
        \node[vertex,label={[font=\scriptsize,label distance=1pt]below:$\lab$}] at (\x,0) {};
    \end{scope}
    \node[font=\normalsize] at (2.72,-1.40) {$-\frac{1}{2}$};
    \begin{scope}[shift={(3.55,-1.4)}]
      \draw[thick] (-.17,0)--(.69,0) (1.20,0)--(2.06,0);
      \node at (.945,0) {$\cdot$};
      \draw[bath] (0,0) .. controls (0,0.65) and (0.54,0.65) .. (0.54,0);
      \draw[bath] (1.35,0) .. controls (1.35,0.65) and (1.89,0.65) .. (1.89,0);
      \foreach \x/\lab in {0/1,0.54/2,1.35/3,1.89/4}
        \node[vertex,label={[font=\scriptsize,label distance=1pt]below:$\lab$}] at (\x,0) {};
    \end{scope}
  \end{tikzpicture}
  \caption{The quartet correction $L_4$ for a fixed four-transition path in $\Delta$. Each vertex denotes one coupling operator $f$, numbered in matrix-product order. A wavy line joining $a$ and $b$ contributes $K(\tau_a-\tau_b)$. On each unbroken line all four times are integrated with $\tau_1>\tau_2>\tau_3>\tau_4$. In the product subtracted with weight $\tfrac12$ at lower right [Eq.~\eqref{eq:four_gap_log_weight}], only $\tau_1>\tau_2$ and $\tau_3>\tau_4$ are imposed. Thus the product does not simply cancel the upper-left diagram, despite the identical pairing.}
  \label{fig:four_transition_log_weight}
\end{figure}
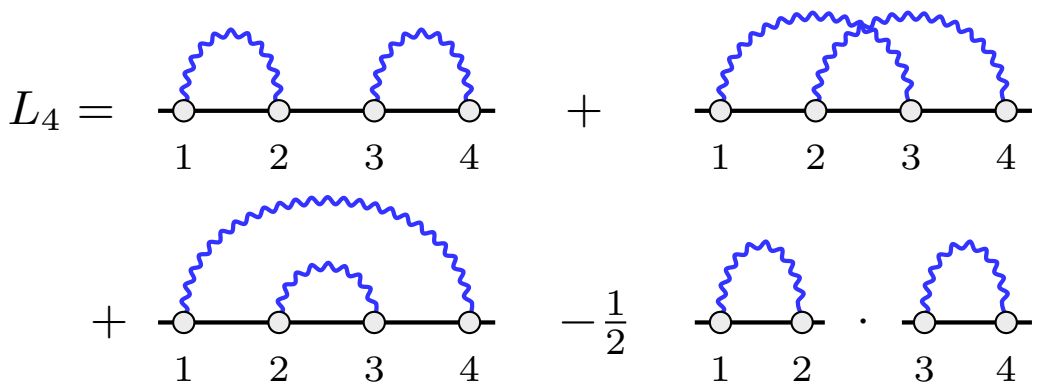

With this Green's function picture established, the full influence exponent can be given explicitly. We have already seen the amplitude contributed to $(\Delta_2)_{ij}$ by a path $i\to k\to j$ under the pair-ordering approximation. Generalising this to account for higher-order time-ordering  proceeds in the same way, where the end-states $i$ and $j$ are fixed and the virtual transitions between them are summed over. To do so, we write the path in matrix-product order as $p=(k_0,k_1,\ldots,k_{2n})$, with $k_0=i$ and $k_{2n}=j$. Each transition supplies a factor $f_{k_{a-1}k_a}$ and a gap $\omega_a=\omega_{k_{a-1}k_a}$. The amplitude of the path is then $F_p=\prod_{a=1}^{2n}f_{k_{a-1}k_a}$, with the bath contributing a weight through the $2n$-point ordered Green function $G^>_{2n}(\boldsymbol\omega_p)$ evaluated at those gaps [Eq.~\eqref{eq:gap_word_weight}]. Summing these amplitudes gives the propagator itself:
\begin{align}
 W_{ij}&=\delta_{ij}+\sum_{n\ge1}(W_{2n})_{ij},\qquad \notag\\
 (W_{2n})_{ij}&=\sum_{p:\,k_0=i,\,k_{2n}=j} F_p\,G^>_{2n}(\boldsymbol\omega_p).
 \label{eq:propagator_from_ordered_green_functions}
\end{align}
The same path contributes to the influence exponent with weight $L_{2n}$. Starting with $L_2=G_2^>=G^>$, the successive orders are given by [Appendix~\ref{app:ordered_gap_exponent}]
\begin{align}
 (\Delta_{2n})_{ij}&=\sum_{p:\,k_0=i,\,k_{2n}=j}
                      F_p\,L_{2n}(\boldsymbol\omega_p),\label{eq:full_path_weight_main}\\
 L_{2n}(\boldsymbol\omega)
 &=G^>_{2n}(\boldsymbol\omega)\notag\\
 &\quad-\sum_{r=2}^{n}\frac{1}{r!}
   \sum_{\boldsymbol\omega=B_1|\cdots|B_r}
   \prod_{h=1}^{r}L_{|B_h|}(B_h).\label{eq:all_order_block_partition}
\end{align}
The bars partition the ordered list of gaps into consecutive blocks of even length. A block $B_h$ contains $|B_h|$ transition vertices and carries its own weight $L_{|B_h|}$. Times in different blocks may then be integrated independently, although the system operators on either side of a cut still respect their original order. For example, one cut of a six-vertex path reads
\begin{equation}
 \underbrace{\omega_1\,\omega_2}_{L_2}\ \big|\ 
 \underbrace{\omega_3\,\omega_4\,\omega_5\,\omega_6}_{L_4}
 \quad\longmapsto\quad -\tfrac{1}{2!}\,L_2L_4 .
\label{eq:six_vertex_block_cut}
\end{equation}
The factor $1/r!$ comes from the $r$th power in the exponential. Figure~\ref{fig:four_transition_log_weight} shows the first correction, the \emph{quartet}. Here three pairings of the uncut path give $G^>_4$, and its only cut subtracts $\tfrac12G^>_2G^>_2$ [Eq.~\eqref{eq:four_gap_log_weight}]. Further details of this construction, along with explicit resolvent-based methods of calculation are included in the appendices. 

\subsection{Symmetrised influence and the entanglement Hamiltonian\label{subsec:kms_symmetry}}

We are now almost in a position to give the full form of the Hamiltonian of mean force. Before doing so however it is most advantageous to exploit one of the fundamental symmetries of imaginary time. The bath kernel $K(\tau)$ [Eq.~\eqref{eq:K_explicit_cosh}] satisfies the Kubo--Martin--Schwinger (KMS) periodicity condition $K(\tau)=K(\beta-\tau)$,
which in Laplace space reads
\begin{equation}
    \mathcal{K}(-\omega) = e^{-\beta\omega}\,\mathcal{K}(\omega).
    \label{eq:KMS_Klaplace}
\end{equation}
Substituting into the closed form Eq.~\eqref{eq:Ggt_closed_form} and simplifying gives a
corresponding symmetry of the ordered Green's function:
\begin{equation}
    G^{>}(-\omega_2,-\omega_1) = e^{-\beta(\omega_1+\omega_2)}\,G^{>}(\omega_1,\omega_2).
    \label{eq:Ggt_KMS}
\end{equation}
Because transition frequencies telescope, $\omega_{ik}+\omega_{kj}=\omega_{ij}$, applying
Eq.~\eqref{eq:Ggt_KMS} to the matrix-element formula Eq.~\eqref{eq:Delta_matrix_elements}
immediately yields the \emph{detailed-balance} constraint
\begin{equation}
    (\Delta_2)_{ji}=e^{-\beta\omega_{ij}}(\Delta_2)_{ij}^{\ast},
    \label{eq:Delta_detailed_balance}
\end{equation}
or $\Delta_2^\dagger=\Pi\Delta_2\Pi^{-1}$, where $\Pi=e^{-\beta H_Q}$. This symmetry generalises to the full 2$n$-point Green's function, and the full influence exponent therefore obeys the same relation. Splitting the bare Gibbs state in Eq.~\eqref{eq:rhobar_product} now gives
\begin{equation}
    \frac{\bar\rho_Q}{Z_X}
    = \Pi^{1/2} \big( \Pi^{1/2}\,e^{\Delta}\,\Pi^{-1/2} \big) \Pi^{1/2}.
    \label{eq:rhobar_split}
\end{equation}
Applying the operator identity $A\,e^{B}A^{-1} = \exp(A B A^{-1})$ to the inner bracket yields 
\begin{equation}
    \frac{\bar\rho_Q}{Z_X}
    = \Pi^{1/2}\,e^{S}\,\Pi^{1/2},
    \quad
    S=\log\!\Big(\Pi^{-1/2}\frac{\bar\rho_Q}{Z_X}\Pi^{-1/2}\Big),
    \label{eq:rhobar_symmetric}
\end{equation}
where $S=\Pi^{1/2}\Delta\Pi^{-1/2}$ is the \emph{symmetrised} influence exponent and is manifestly Hermitian. Its matrix elements are $S_{ij}=e^{-\beta\omega_{ij}/2}\Delta_{ij}$, whether evaluated from the full exponent or term by term.
The partition function of the reduced system follows by cyclicity of the trace:
\begin{equation}
    Z_Q
    \;\equiv\;
    \frac{\Tr_Q\bar\rho_Q}{Z_X}
    = \operatorname{Tr}[\Pi\,e^{S}]
    = \sum_i e^{-\beta E_i}\,(e^{S})_{ii}.
    \label{eq:ZQ_sym}
\end{equation}

Notably, this symmetrisation gives $S$ an information-theoretic interpretation. If we compare the coupled state $\rho_Q=\bar\rho_Q/(Z_X Z_Q)$ with the bare state $\rho_0=\Pi/Z_0$, $Z_0=\Tr\Pi$, then in the relative entropy formulation \cite{BelavkinStaszewski1982} the operator that compares these states is $R=\rho_0^{-1/2}\rho_Q\rho_0^{-1/2}$. Equation~\eqref{eq:rhobar_symmetric} gives $R=(Z_0/Z_Q)e^S$, so
\begin{equation}
 \widehat D(\rho_Q\Vert\rho_0)
 =\Tr(\rho_0 R\log R)
 =\frac{\Tr(\Pi e^S S)}{Z_Q}+\log\frac{Z_0}{Z_Q}.
\label{eq:bs_divergence_influence}
\end{equation}
If $S=S_0\mathbb I$, the bath multiplies every bare Gibbs weight by the same factor $e^{S_0}$. That factor cancels when we normalise: $\rho_Q=\rho_0$, and the relative entropy vanishes.

What, then, is the spectrum of $S$? Remove the bare Gibbs factors on either side of $\bar\rho_Q/Z_X$ in Eq.~\eqref{eq:rhobar_symmetric} and normalise what remains. This gives the \emph{influence state} $\rho_S=e^S/\Tr e^S$. To see the corresponding partition explicitly, represent the global Gibbs state as the marginal of a pure state on the system, bath and an auxiliary copy~\cite{Feiguin2005f71e41}. After applying $\Pi^{-1/2}$ to the system, tracing out the bath and the copy now leaves $\rho_S$ on the system. Taking the logarithm then yields the system's \emph{entanglement Hamiltonian}~\cite{Li20084d075c,Peschel2011c9ae08}
\begin{equation}
 -\log\rho_S=-S+\log\!\Tr(e^S)\,\mathbb I .
\label{eq:influence_entanglement_hamiltonian}
\end{equation}
At zero coupling all its levels coincide,  with the interaction inducing a splitting by precisely the eigenvalue differences of $-S$. We have thus obtained a direct correspondence between the symmetrised influence exponent and the entanglement spectrum of the system even before calculating the Hamiltonian of mean force itself. For the latter, the bare Gibbs factors must go back in \emph{before} we take the logarithm.
Since $S$ is self-adjoint, $(e^{S})_{ii}\geq e^{S_{ii}}=e^{\Delta_{ii}}$ by Jensen's inequality
applied to the spectral weights $|\langle i|n\rangle|^2$, giving the bound
\begin{equation}
    Z_Q \;\geq\; \sum_i e^{-\beta E_i+\Delta_{ii}},
    \label{eq:ZQ_bound}
\end{equation}
where the right-hand side is a Boltzmann sum with bath-shifted energies, with the bound saturated
when $S$ is diagonal (i.e. when $H_Q$ and $\Delta$ share an eigenbasis). The full result
$Z_Q=\operatorname{Tr}[\Pi e^{S}]$ captures all level-mixing corrections through the
off-diagonal elements of $S$.

%% file: sections/05_hamiltonian_of_mean_force.tex
\section{The Hamiltonian of Mean Force\label{sec:qubit_closure}}
The end is now in sight. Taking the logarithm of Eq.~\eqref{eq:rhobar_symmetric} gives the Hamiltonian of mean force [Eq.~\eqref{eq:hmf_quenched_log}] directly:
\begin{align}
 -\beta H_{\mathrm{MF}}
 &=\log\!\big(\Pi^{1/2}e^S\Pi^{1/2}\big)\notag\\
 &=(\log\Tr e^S)\,\mathbb I
   +\log\!\big(\Pi^{1/2}\rho_S\Pi^{1/2}\big).
 \label{eq:HMF_log_def}
\end{align}

The ordered bath integrals determine $S$ through $\Delta$; normalising $e^S$ changes only the scalar term displayed above. What remains is to take the logarithm after restoring the bare Gibbs factors. If $H_Q$ and $\Delta$ commute, $-\beta H_{\mathrm{MF}}=-\beta H_Q+\Delta$. Otherwise the equivalent product $\Pi e^\Delta$ shows, through the Baker-Campbell-Hausdorff (BCH) expansion, which operators the logarithm can generate. Its term linear in $\Delta$ follows from
\begin{align}
    \log(e^A e^B) &= A + \Phi(\mathrm{ad}_A)\,B + O(B^2),\notag\\
    \Phi(x)&\equiv\frac{x}{1-e^{-x}},
    \label{eq:BCH_linear}
\end{align}
which sums the adjoint chain of $H_Q$ acting on one copy of $\Delta$. The higher BCH terms involve several copies: $[\Delta,[H_Q,\Delta]]$, for example, is a commutator of $\Delta$ with the next member of that chain. By the Jacobi identity, repeated commutation with $H_Q$ acts on each member in turn. Thus every term beyond the bare Hamiltonian can be built from the operators $\mathrm{ad}_{H_Q}^{r}\Delta$ and their mutual commutators. What operators does this generate? Equation~\eqref{eq:ordered_gap_exponent} writes $\Delta$ as a sum of ordered products of an even number of coupling operators, with both the system spectrum and bath response function entering through the ordered Green's functions via $L_{2n}$ [Eq. \eqref{eq:gap_word_log_weight}]. In the interaction picture we have $[H_Q,f_\omega]=\omega f_\omega$,  and the product rule for commutators gives
\begin{align}
\mathrm{ad}_{H_Q}^{r}
 \bigl(f_{\omega_1}\cdots f_{\omega_{2n}}\bigr)
 &=\Bigl(\sum_{a=1}^{2n}\omega_a\Bigr)^{r}
 f_{\omega_1}\cdots f_{\omega_{2n}}.
\label{eq:adjoint_ordered_gap_product}
\end{align}
Along a path contributing to $\Delta_{ij}$ the gaps sum to $E_i-E_j$. The adjoint action therefore changes the weight of the path but not its endpoints. Commuting two such products joins paths in the two possible orders, but introduces no operator outside the algebra generated by $H_Q$ and $f$. The first reduction follows from the \emph{Cayley--Hamilton} theorem~\cite{Peterson20093e778e}. For an $N$-level system this states
\begin{align}
 \prod_{a=1}^{N}\bigl(f-\lambda_a(f)\mathbb I\bigr)&=0,
\label{eq:cayley_hamilton_coupling}
\end{align}
where the eigenvalues of $f$ are counted with multiplicity. This reduces powers of $f$ to degree at most $N-1$. The mixed products need not be powers of $f$, but they belong to the same algebra $\mathcal A$ generated by $H_Q$, $f$ and the identity, with at most $N^2$ independent operators. Once these are calculated through the adjoint chain, all that remains then is to fix the coefficients in the algebra. For the logarithm in Eq.~\eqref{eq:HMF_log_def} we need the characteristic polynomial $p(x)$ of $\Pi^{1/2}\rho_S\Pi^{1/2}$. Its coefficients are fixed by the first $N$ traces of powers. Cyclicity joins the two half Gibbs factors at each intermediate level, so the $k$th trace is
\begin{align}
 \Tr\!\left[(\Pi^{1/2}\rho_S\Pi^{1/2})^k\right]
 &=\Tr\!\left[(\Pi\rho_S)^k\right]\notag\\
 &=\sum_{i_1,\ldots,i_k}\prod_{a=1}^k
 e^{-\beta E_{i_a}}(\rho_S)_{i_a i_{a+1}} .
 \label{eq:hmf_closed_influence_paths}
\end{align}
Matrix multiplication joins the end of one path to the start of the next. It is the trace that closes the path, as its last transition must return to $i_1$. For example, the second trace weights each trip $i\to j\to i$ by $e^{-\beta(E_i+E_j)}|(\rho_S)_{ij}|^2$. All these weights are known from the ordered influence, before the physical spin state is calculated.

To solve the characteristic polynomial, write $p(x)=\sum_{j=0}^N p_j x^{N-j}$ with $p_0=1$. Newton's identities give the coefficients successively:
\begin{equation}
 j p_j=-\sum_{k=1}^{j}p_{j-k}\Tr[(\Pi\rho_S)^k],
 \qquad 1\leq j\leq N .
 \label{eq:hmf_newton_traces}
\end{equation}
Cayley--Hamilton then reduces the logarithm to a polynomial. For $t\geq0$,
\begin{equation}
 q_t(x)=\frac{1-p(x)/p(-t)}{t+x}
 \label{eq:hmf_ch_resolvent_polynomial}
\end{equation}
has degree at most $N-1$: the numerator vanishes at $x=-t$, and the positive Gibbs weight gives $p(-t)\ne0$. Multiplying by $t+x$ and applying Cayley--Hamilton shows that $q_t$ evaluated on $\Pi^{1/2}\rho_S\Pi^{1/2}$ is its shifted inverse $(t\mathbb I+\Pi^{1/2}\rho_S\Pi^{1/2})^{-1}$. The integral representation of the logarithm~\cite{riechersCrutchfieldMeromorphic2018} therefore gives
\begin{align}
 -\beta H_{\mathrm{MF}}&=(\log\Tr e^S)\,\mathbb I
 +\sum_{k=0}^{N-1}a_k(\Pi^{1/2}\rho_S\Pi^{1/2})^k ,
 \label{eq:hmf_spectral_polynomial}\\
 \sum_{k=0}^{N-1}a_k x^k
 &=\int_0^\infty\!\left[\frac{1}{1+t}-q_t(x)\right]dt .
 \label{eq:hmf_ch_scalar_coefficients}
\end{align}
The closed paths fix $p$, and hence the scalar coefficients $a_k$ in Eq.~\eqref{eq:hmf_ch_scalar_coefficients}. To obtain $(H_{\mathrm{MF}})_{ij}$ one takes the $ij$ element of the polynomial instead of tracing it, keeping the end-points fixed. 

To see how the bare Hamiltonian first modifies the influence, retain the term linear in $\Delta$ in Eq.~\eqref{eq:BCH_linear}. Splitting the influence into its commuting secular part $\Delta_\parallel$ (acting within each eigenspace of $H_Q$) and its mixing part $\Delta_\perp=\Delta-\Delta_\parallel$ gives the first-order mean-force Hamiltonian $H_{\mathrm{MF}}^{[1]}$:
\begin{align}
    -\beta H_{\mathrm{MF}}^{[1]}&=-\beta H_Q+\Delta_\parallel+\Phi(\mathrm{ad}_{-\beta H_Q})\,\Delta_\perp .
    \label{eq:BCH_split_linear}
\end{align}
The secular contribution is precisely that obtained in the commuting case $[H_Q,f]=0$,  where time ordering is inert~and the classical result $\Delta=\beta\lambda f^2$ [Eq. \eqref{eq:int_K_2lambda}] is obtained.~Away from that limit, open paths contribute to $\Delta_\perp$, and the higher BCH terms combine two or more copies of $\Delta$.  We may now use the symmetry of the previous section to make the non-commuting corrections pleasingly transparent. The off-diagonal basis operators $\ket{i}\!\bra{j}$ are exact eigenoperators of the adjoint map: $\mathrm{ad}_{-\beta H_Q}\ket{i}\!\bra{j} = -\beta [H_Q, \ket{i}\!\bra{j}] = -\beta\omega_{ij}\ket{i}\!\bra{j}$. Consequently, the entire infinite tower of nested commutators generated by $\Phi(\mathrm{ad}_{-\beta H_Q})$ trivially evaluates to a simple scalar multiplication for each matrix element of the perpendicular fragment:
\begin{align}
    \Phi(\mathrm{ad}_{-\beta H_Q})\Delta_{\perp} &= \sum_{E_i\ne E_j} \Phi(-\beta\omega_{ij})\,\Delta_{ij}\ket{i}\!\bra{j},\label{eq:bch_gap_action}
\end{align}
where $\Phi(x)=x/(1-e^{-x})$ [Eq.~\eqref{eq:BCH_linear}].  This scalar function exhibits a manifestly physical symmetry itself. If we reconstruct the effective matrix element using the \emph{symmetrised} influence exponent [Eq.~\eqref{eq:rhobar_symmetric}] 
\begin{align}
S_{ij} &= e^{-\beta\omega_{ij}/2}\Delta_{ij},\label{eq:symmetrised_gap_element}
\end{align}
then the factor  $\Phi$ precisely supplies the detailed-balance twist arising in the symmetrised influence. For $i\ne j$ the term linear in $\Delta$ is
\begin{align}
(H_{\mathrm{MF}}^{[1]})_{ij} &= -\frac{1}{\beta}\Phi(-\beta\omega_{ij})e^{\beta\omega_{ij}/2}S_{ij}\notag\\
    &= -\frac{\omega_{ij}/2}{\sinh(\beta\omega_{ij}/2)}\,S_{ij}.
    \label{eq:HMF_linear_off_diag}
\end{align}
The multiplier of $S_{ij}$ is real and even in the gap, with value $-1/\beta$ at $\omega_{ij}=0$. Thus Eq.~\eqref{eq:HMF_linear_off_diag} is Hermitian and suppresses large gaps relative to their amplitude in $S$. Sanity checking this result in its  weak coupling limit $\Delta=O(g^2)$ makes it equivalent to the canonical coherence that the modified Redfield construction recovers through second order~\cite{Thingna2012912ea2}.

It is worth highlighting a deep structural connection between quantum thermodynamics and Lie algebra exposed by this result. The fundamental detailed balance condition of the bath imposes a thermal asymmetry $e^{-\beta\omega}$ on the bare transition amplitudes. Conversely, the BCH expansion - a purely abstract property of non-commuting operator logarithms - generates the parametric weighting $\Phi(-\beta\omega) \propto (1-e^{\beta\omega})^{-1}$. The fact that the Lie-algebraic geometry of the thermal exponential perfectly mirrors - and thereby absorbs - the thermodynamic detailed-balance twist of the environment is striking, but on reflection perhaps unsurprising. After all, the condition of detailed balance is imposed from thermality, and any condition relating the additive (energetic) and multiplicative (entropic) compositions of structures must ultimately run through the logarithm.  

For two levels, Eq.~\eqref{eq:hmf_spectral_polynomial} needs only the identity and $\Pi^{1/2}\rho_S\Pi^{1/2}$. With the bare Hamiltonian given, the length and direction of the Bloch vector of the influence state therefore determine the traceless mean-force Hamiltonian. We now calculate both for the spin-boson model.

%% file: sections/06_spin_boson_model.tex
\section{Spin-Boson Model}
\label{subsec:qubit_exact_geometry}

The spin-boson model~\cite{leggettDynamicsDissipativeTwostate1987,weissQuantumDissipativeSystems2012} - a two-level system coupled linearly to a
bosonic bath - occupies a unique position in the theory of open quantum systems. It is the simplest
model that captures the full competition between quantum coherence and environmental dissipation, and
it arises as a controlled description across condensed matter, quantum optics, and quantum chemistry,
from Josephson junctions and impurity problems to electron transfer through a dissipative nuclear reaction coordinate~\cite{Garg1985bd33a6} and qubit
decoherence~\cite{cerisolaQuantumClassicalCorrespondence2024,leggettDynamicsDissipativeTwostate1987}. Despite more than four decades of investigation using path integrals, renormalisation
group methods, numerical renormalisation group, and tensor-network approaches, a general closed-form
for the reduced equilibrium state at arbitrary coupling and temperature has resisted solution~\cite{leggettDynamicsDissipativeTwostate1987,weissQuantumDissipativeSystems2012,Bulla2008,Vojta2006}. At weak coupling, Bloch--Redfield and related Born--Markov equations give a perturbative description of the spin dynamics~\cite{McCauley2020ac7400,Lindner20180c9f82}, whose accuracy can be tested against numerically exact qubit evolution~\cite{vadimovValidityBornMarkovMaster2021}. In the Ohmic scaling limit the Toulouse point admits an exact mapping to a noninteracting resonant level~\cite{Costi19991b7374}, while at zero temperature the Kondo mapping also gives the spin-bath entanglement in the delocalised scaling regime~\cite{koppUniversalMeasurableEntanglement2007}.

Beyond weak damping, path-integral simulations resolve coherent spin relaxation even at strong sub-Ohmic dissipation~\cite{Kast2013a7b961,Kast2013752e05}, while hierarchical equations of motion give access to the long-time spin correlations at zero temperature and provide a benchmark for perturbative master equations~\cite{Xu2022dd82d7,Xu202336dea8}. The equilibrium correlations themselves matter experimentally: they enter the heat exchanged on equilibration~\cite{Ankerhold201468c277} and can limit the fidelity of qubit initialisation~\cite{Tuorila2019fee02a}. For all these reasons and more, an exact account of the finite-temperature mean-force state of the spin-boson model represents a great theoretical prize. Let us claim it. 

To do so, it is best to first choose our coordinates carefully. Take the qubit energy axis along $\hat{\mathbf z}$ and let $\theta$ be the angle from $\hat{\mathbf z}$ to the coupling axis, with $\phi$ its azimuth. Then
\begin{equation}
 \hat{\mathbf f}=(\sin\theta\cos\phi,\sin\theta\sin\phi,\cos\theta).
 \label{eq:spin_axis_angles}
\end{equation}
The two operators that compete to select the equilibrium basis are
\begin{equation}
    H_Q = \frac{\omega_q}{2}\,\sigma_z, \qquad
    f = \hat{\mathbf f}\!\cdot\!\boldsymbol{\sigma},\label{eq:spin_boson_operators}
\end{equation}
Here $g$ multiplies $f\otimes B$ in the interaction Hamiltonian. We absorb $g^2$ in the bath covariance except when displaying the coupling dependence explicitly.

\begin{figure}[t]
\centering
\includegraphics[width=\columnwidth]{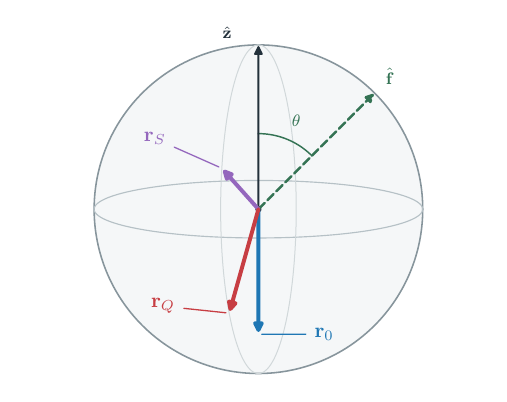}
\caption{The coupling plane of the Bloch sphere at $\theta=\pi/4$, $\beta\omega_q=2$, $g=1$, for the bath in Eq.~\eqref{eq:J_ohmic}. Blue is the bare Gibbs spin $\mathbf r_0$, purple the normalised influence state $\mathbf r_S$, and red the physical spin $\mathbf r_Q$ after recombination. The last two vectors are calculated with time ordering. The dashed green arrow is the coupling axis.}
\label{fig:bloch_overview}
\end{figure}

In the interaction-picture the coupling operator [Eq.~\eqref{eq:ftilde_matrix_elements}] is
\begin{align}
    \tilde f(\tau)&=e^{\tau H_Q}fe^{-\tau H_Q}\notag\\
    &= \cos\theta\sigma_z + f_-e^{\omega_q\tau}\sigma_+ + f_+e^{-\omega_q\tau}\sigma_-,\label{eq:spin_ladder_coupling}
\end{align}
with $f_\pm=\sin\theta e^{\pm i\phi}$. From this we may write the influence exponent in terms of  longitudinal  $\Sigma_z$ and transverse  $\Sigma_\perp$ response components. These enter the full influence exponent as
\begin{align}
 \Delta(\beta)
 &= \tfrac12\Tr(\Delta)\,\mathbb I+\sin^2\theta\Sigma_z\,\sigma_z \notag\\
 &\quad -\cos\theta\,\Sigma_\perp
 \bigl(f_-e^{\beta\omega_q/2}\sigma_+
       +f_+e^{-\beta\omega_q/2}\sigma_-\bigr).
 \label{eq:delta_spin_response_decomposition}
\end{align}
Thus $2\sin^2\theta\Sigma_z$ is the difference of the diagonal entries of $\Delta$. The two transition amplitudes contain the same $\Sigma_\perp$, with symmetrisation removing their opposite Gibbs factors [Eq. \eqref{eq:symmetrised_gap_element}].  Retaining only the pair exponent of Eq.~\eqref{eq:Delta_def}, we have the \emph{pair-ordered responses} (Appendix~\ref{app:qubit_ladder_derivation}, Eqs.~\eqref{eq:qubit_ladder_pair_product} and~\eqref{eq:ladder_symmetrised_response}):
\begin{align}
    \Sigma_z^{(2)} &\equiv \frac{1}{2}\!\left[R(\omega_q)-R(-\omega_q)\right], \label{eq:pair_longitudinal_kernel}\\
    \Sigma_\perp^{(2)} &\equiv \frac{2}{\omega_q}\!\left[
        \cosh\!\left(\frac{\beta\omega_q}{2}\right)\mathcal K(0)
        -e^{-\beta\omega_q/2}\mathcal K(\omega_q)\right].
\label{eq:pair_transverse_kernel}
\end{align}

The same projection gives the full responses once the additional time-ordering corrections are included. Their contribution to the $ij$ element of the exponent is
\begin{equation}
 (\Delta-\Delta_2)_{ij}=\sum_{n\ge2}(\Delta_{2n})_{ij},
 \label{eq:ordered_remainder_elements}
\end{equation}
where each order follows from Eq.~\eqref{eq:full_path_weight_main}. Appendix~\ref{app:spin_residues} uses reflection about the coupling axis to evaluate these corrections at arbitrary coupling angle. Symmetrisation [Eq.~\eqref{eq:symmetrised_gap_element}] leaves the diagonal entries unchanged and multiplies the $+-$ entry by $e^{-\beta\omega_q/2}$. After taking the diagonal difference and the coherence along $\sigma_\phi=\cos\phi\,\sigma_x+\sin\phi\,\sigma_y$, we have 
\begin{align}
 \Sigma_z &= \Sigma_z^{(2)}
       + \sum_{n\ge2}\frac{(\Delta_{2n})_{++}-(\Delta_{2n})_{--}}{2\sin^2\theta},\label{eq:full_longitudinal_channel}\\
 \Sigma_\perp &= \Sigma_\perp^{(2)}\notag\\
       &\quad -\frac{e^{-\beta\omega_q/2}}{\sin\theta\cos\theta}\sum_{n\ge2}
        \operatorname{Re}\!\left[e^{i\phi}(\Delta_{2n})_{+-}\right].\label{eq:full_transverse_channel}
\end{align}

The energy basis thus fixes the two components of the influence and gives their weak-coupling corrections order by order (Appendices~\ref{app:spin_residues} and~\ref{app:response_orders}). In Sec.~\ref{subsec:crossover} we pass to the dual basis, the eigenbasis of $f$, to sum the same influence over spin-flip histories at arbitrary coupling and read off $\Sigma_z$ and $\Sigma_\perp$ from the resulting spin by Eq.~\eqref{eq:common_channel_factor}.

In the spin basis rotated to $\phi=0$, the Hamiltonian is real and the symmetrised influence exponent is real symmetric.  With $S_0=\Tr(S)/2$ (which drops out on normalisation), it is
\begin{equation}
    S=S_0\mathbb I
    +\sin^2\theta\Sigma_z\,\sigma_z
    -\sin\theta\cos\theta\,\Sigma_\perp\,\sigma_\phi.
    \label{eq:S_symmetrised_v3}
\end{equation}
Resolving the traceless part $M=S-S_0\mathbb I=\mathbf m_S\cdot\boldsymbol\sigma$ along  $\hat{\mathbf f}_\perp=(-\cos\theta\cos\phi,-\cos\theta\sin\phi,\sin\theta)$ and the energy axis gives
\begin{equation}
    \mathbf m_S=
    \sin\theta\Sigma_\perp\hat{\mathbf f}_\perp + \sin^2\theta(\Sigma_z-\Sigma_\perp)\hat{\mathbf z},
    \label{eq:mS_decomposition}
\end{equation}
 The \emph{influence magnitude} is then
\begin{equation}
    \chi=\|\mathbf m_S\|
    =|\sin\theta|\sqrt{\cos^2\theta\Sigma_\perp^2+\sin^2\theta\Sigma_z^2},\label{eq:chi_factored}
\end{equation}
where we take $0<\theta<\pi$ unless otherwise stated. At the symmetry angles the spin fixes the weighted components of Eq.~\eqref{eq:S_symmetrised_v3}, with any vanishing angular factor understood by continuity.

The \emph{influence state} is now naturally given by $\rho_S = \rm{e}^S/\Tr(\rm{e}^S)$. Evaluating this using Eq.~\eqref{eq:expDelta_closed_appalg} yields
\begin{equation}
    \rho_S=\frac{1}{2}\!\left[\mathbb I+\tanh\chi\,\hat{\mathbf m}_S\!\cdot\!\boldsymbol{\sigma}\right],
    \qquad
    \hat{\mathbf m}_S=\mathbf m_S/\chi.
    \label{eq:expS_closed}
\end{equation}
In this form, the geometry of the influence state on the Bloch sphere is clear. Its radius $r_S$ is given by 
\begin{equation}
    r_S = \tanh\chi\label{eq:influence_radius}
\end{equation} 
The state will be confined to the plane defined by the magnetisation vector, and as such the influence state can be characterised by a single \emph{tilt angle} relative to the energy axis $\hat{\mathbf z}$,  given by:
\begin{equation}
    \tan\varphi_S=\frac{\cos\theta}{\sin\theta}\,\frac{\Sigma_\perp}{\Sigma_z}.
    \label{eq:phiS_def}
\end{equation}

\subsection{Reduced State in Bloch form}
\label{subsec:qubit_v3_reduced_state}\label{subsec:purity}
With the influence state in hand, recombination with the bare Gibbs factor [Eq.~\eqref{eq:rhobar_symmetric}] gives $\rho_Q=\Pi^{1/2}\rho_S\Pi^{1/2}/\Tr(\Pi\rho_S)$. It takes the Bloch form
\begin{equation}
    \rho_Q = \frac{1}{2}\big[\mathbb I + r_Q \hat{\mathbf m}_Q \cdot \boldsymbol{\sigma}\big],\label{eq:reduced_spin_bloch}
\end{equation}
where $r_Q=\sqrt{m_z^2+m_\perp^2}$ and $m_\perp$ is the signed component along the transverse meridian just defined ($m_\perp=-m_x$ at $\phi=0$). Thus the bare Gibbs spin has polar angle $\varphi_Q=\pi$, and the physical tilt is read from both components:
\begin{equation}
    m_z = r_Q\cos\varphi_Q, \qquad m_\perp = r_Q\sin\varphi_Q.
    \label{eq:tilt_angle_def}
\end{equation}
To give a physical interpretation to the reduced state, it is helpful to define the \emph{renormalised inverse temperature} $\bar\beta$ by the populations $p_\pm=(1\pm m_z)/2$ of the two bare energy levels. A thermometer calibrated on the bare splitting $\omega_q$ would read
\begin{equation}
    \bar\beta\equiv-\frac{1}{\omega_q}\log\frac{p_+}{p_-}.
    \label{eq:bar_beta_def}
\end{equation}
How does this reading differ from the bath temperature? The longitudinal component of the influence state follows from Eqs.~\eqref{eq:S_symmetrised_v3} and~\eqref{eq:expS_closed},
\begin{equation}
 r_S\cos\varphi_S=\frac{\tanh\chi}{\chi}\,\sin^2\theta\,\Sigma_z ,
 \label{eq:gamma_chi}
\end{equation}
with $\tanh\chi/\chi\to1$ at the origin. The Gibbs factors multiply the population ratio by $e^{-\beta\omega_q}$. Thus the thermometer reading and the ratio that determines it are
\begin{align}
 \bar\beta&=\beta-\frac{2}{\omega_q}\operatorname{arctanh}(r_S\cos\varphi_S),
 \label{eq:bar_beta_explicit}\\
 e^{-\bar\beta\omega_q}&=e^{-\beta\omega_q}\frac{1+r_S\cos\varphi_S}{1-r_S\cos\varphi_S}.
 \label{eq:theta_param}
\end{align}
The two components of the physical spin are then
\begin{align}
    m_z &= -\tanh\frac{\bar\beta\omega_q}{2}, \label{eq:m_z_solution}\\
    m_\perp &= \tan\varphi_S\!\left(
        m_z\cosh\frac{\beta\omega_q}{2}
        +\sinh\frac{\beta\omega_q}{2}\right),
    \label{eq:bloch_locking_linear}
\end{align}
where \(\varphi_S\) is the tilt angle of the influence state, Eq.~\eqref{eq:phiS_def}.
Defining the bare spin radius as $r_0=\tanh(\beta\omega_q/2)$, the reduced state's tilt angle is
\begin{equation}
    \tan\varphi_Q = \tan\varphi_S\,\frac{m_z + r_0}{\sqrt{1-r_0^2}\;m_z},
    \label{eq:phiQ_def}
\end{equation}
and the radius satisfies
\begin{equation}
    1 - r_Q^2 = \frac{(1-r_0^2)(1-r_S^2)}{(1-r_0 r_S\cos\varphi_S)^2}.
    \label{eq:rQ_geometric_composition}
\end{equation}

For a qubit, $1-r_Q^2=2(1-\Tr\rho_Q^2)$, so Eq.~\eqref{eq:rQ_geometric_composition} also gives the purity of the mean-force state, and at fixed $r_S$ the bath acts on it through the angle $\varphi_S$ alone. Since $|\cos\varphi_S|\le1$ and $r_S=\tanh\chi$,
\begin{equation}
 \tanh\Big|\frac{\beta\omega_q}{2}-\chi\Big|\le r_Q\le\tanh\Big(\frac{\beta\omega_q}{2}+\chi\Big),
 \label{eq:rQ_angle_bounds}
\end{equation}
with the lower bound reached when the influence points away from the bare spin, $\varphi_S=0$, and the upper when it points along it, $\varphi_S=\pi$. Which orientations can the bath actually supply? Appendix~\ref{subsec:history_bounds} proves that for every physical harmonic bath the longitudinal response opposes the bare spin or vanishes, and that the transverse response can never make up more than the radius lost along the energy axis. Thus, unconditionally,
\begin{equation}
 r_Q(\beta,g)\le r_0(\beta)=\tanh\frac{\beta\omega_q}{2},
 \label{eq:purity_bound}
\end{equation}
so the purity cannot exceed its bare value $\tfrac12(1+r_0^2)$.  Only by reversing the relative orientation artificially, holding the bath influence fixed as we reverse the bare spin, do we reverse this bound (Sec.~\ref{subsec:reflections}).

The effect of strong coupling is thus twofold. It renormalises the inverse temperature inferred from the bare spin populations from $\beta$ to $\bar\beta$, and for a generic coupling angle it also produces coherence in the bare energy basis. The physical tilt $\varphi_Q$ measures this second effect: $2|(\rho_Q)_{+-}|=|m_\perp|=r_Q|\sin\varphi_Q|$. A change of temperature alone leaves the spin on the bare energy axis. The coherence induced by the coupling angle is untouched by the bare Gibbs factors, as before normalisation they multiply $\rho_{++}$ and $\rho_{--}$ by $e^{\mp\beta\omega_q/2}$ [Eq.~\eqref{eq:rhobar_symmetric}] and leave $\rho_{+-}$ alone. The natural measure of the coherence generated is the ratio
\begin{equation}
 \kappa\equiv\frac{|\rho_{+-}|}{\sqrt{\rho_{++}\rho_{--}}},
 \label{eq:coherence_ratio}
\end{equation}
which is the coherence as a fraction of the largest that the populations allow, a figure of merit commonly employed in polarisation optics~\cite{hanStokesParametersMinkowskian1997}. It takes the same value for the physical spin and the influence state, normalisation included. With $m_z$ given by Eq.~\eqref{eq:m_z_solution}, Eq.~\eqref{eq:coherence_ratio} gives $\kappa=|m_\perp|\cosh(\bar\beta\omega_q/2)$, and the polar angle of Eq.~\eqref{eq:tilt_angle_def} then gives
\begin{equation}
 \kappa=|\sinh\frac{\bar\beta\omega_q}{2}\,\tan\varphi_Q| .
 \label{eq:kappa_tilt}
\end{equation}
As such $\kappa$ captures both the renormalised temperature and the bare-basis relative coherence. Written in terms of the influence variables, we have the relationship
\begin{align}
 \frac{\kappa}{\sqrt{1-\kappa^2}}&=\frac{\sinh\chi}{\chi}\,|\sin\theta\cos\theta\,\Sigma_\perp| .
 \label{eq:legs_responses}
\end{align}
The longitudinal response sets the temperature and the transverse response the coherence. Measuring the populations and coherence of the spin alone, with $\beta$ and $\omega_q$ known, therefore determines both. The coupling angle decides the division. A transverse coupling, $\cos\theta=0$, leaves $\kappa=0$ and only renormalises the temperature. Near $\theta=0$ the coherence is first order in $\theta$ and the temperature shift second order. Temperature and coherence  fix the reduced state purity together via
\begin{equation}
 1-r_Q^2=\frac{1-\kappa^2}{\cosh^2(\bar\beta\omega_q/2)} .
 \label{eq:purity_legs}
\end{equation}
Notably, in this exact case the purity and coherence of the reduced state are \emph{not independent of each other}. More than this, they are constrained to covary in such a way that the reduced state carries a \emph{thermal geometry}, to which we now turn.

%% file: sections/07_regimes.tex
\section{Regimes of the mean-force state}
\label{section:regimes-of-the-mean-force-state}\label{sec:physical_regimes}

Section~\ref{subsec:qubit_v3_reduced_state} demonstrated the reduced state is described by a renormalised temperature and a coherence with respect to the bare system energy basis. In the present section we shall use this to develop an exact correspondence with special relativity, and then follow the spin through its regimes, from the crossover out of weak coupling to the reduced ground state. We begin with a symmetry of this description that the bath breaks, and with an exact reflection that fixes the state of the spin at ultrastrong coupling. For numerical demonstrations we default to the band-limited Ohmic spectral density
\begin{equation}
 J(\omega)=\omega\,e^{-\omega/\omega_c},\qquad 0<\omega<\omega_{\max},
 \label{eq:J_ohmic}
\end{equation}
with the strength carried by the coupling $g$, so that $K=g^2K_0$ and the reorganisation energy of Eq.~\eqref{eq:int_K_2lambda} is $\lambda=g^2\lambda_0$. Parameters and numerical methods are given in Appendix~\ref{app:numerics}. 

\subsection{Reflections and the ultrastrong limit}
\label{subsec:reflections}\label{subsec:qubit_v3_theta_duality}

\begin{figure*}[t]
\centering
\includegraphics[width=\textwidth]{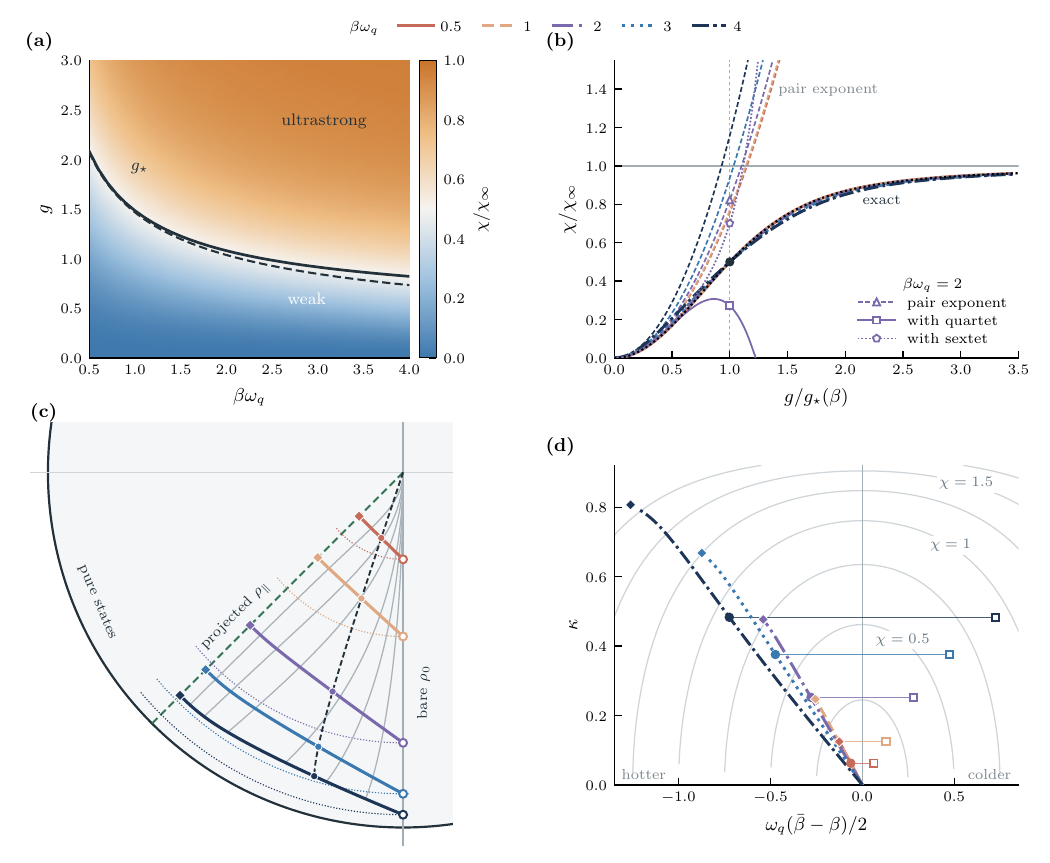}
\caption{Coupling regimes and the geometry of the mean-force spin for the bath of Eq.~\eqref{eq:J_ohmic} at $\theta=\pi/4$ (Appendix~\ref{app:finite_numerics}). Colours, and line styles in panels (b) and (d), give $\beta\omega_q$. (a) The influence magnitude $\chi$ as a fraction of its ultrastrong value $\chi_\infty$ [Eq.~\eqref{eq:chi_inf}]. The solid line is the crossover coupling $g_\star$ of Eq.~\eqref{eq:gstar} and the dashed line its hot-bath form $y_\star/\sqrt{\beta\lambda_0}$, with $\bar w(y_\star)=\tfrac12$ in Eq.~\eqref{eq:hot_chi_profile}. (b) The same ratio against $g/g_\star$ (solid), with the hot-bath profile of Eq.~\eqref{eq:hot_chi_profile} (dotted) and the pair exponent $\chi_2=g^2\chi_0$ (dashed). Thin purple curves add the quartet and sextet corrections at $\beta\omega_q=2$ [Eqs.~\eqref{eq:dual_quartet_correction} and~\eqref{eq:dual_sextet_correction}], with the influence magnitude signed along the direction of the pair exponent, and markers give the three truncations at $g_\star$. (c) The exact solution on the coupling plane of the Bloch ball, with the pure states on the unit circle. Coloured curves of constant temperature run from the bare Gibbs spin at $g=0$ (open circles, on the energy axis) to the projected spin of Eq.~\eqref{eq:ca_dual_map} as $g\to\infty$ (diamonds, on the dashed coupling axis). Grey curves of constant coupling, $g=0.5$, $0.75$, $1$, $1.5$, $2$ and $3$ in order from the energy axis, leave the maximally mixed state as the bath cools. The dashed black line joins the crossover couplings $g_\star$ (filled circles), and dotted arcs of radius $r_0$ mark the purity bound of Eq.~\eqref{eq:purity_bound} at each temperature. (d) The temperature shift and coherence ratio of the influence, $\omega_q(\bar\beta-\beta)/2$ and $\kappa$ [Eq.~\eqref{eq:legs_responses}]. Grey curves are contours of constant $\chi$. Filled circles mark $g=g_\star$, open squares their frozen-bath mirrors [Eq.~\eqref{eq:beta_eff_duality}], which lie beyond the purity bound, and diamonds the projected spins.}
\label{fig:thermal_geometry}
\end{figure*}

There are two quite different ways to reflect the spin. First freeze the influence of the bath and reverse the bare Hamiltonian. Up to a relabelling of the levels this amounts to holding $\Pi$ fixed and reversing just the longitudinal component of $S$ in Eq.~\eqref{eq:S_symmetrised_v3}, $\sin^2\theta\Sigma_z\to-\sin^2\theta\Sigma_z$. Let us call the result the \emph{frozen-bath mirror} $\rho_Q^\vee$. By Eq.~\eqref{eq:bar_beta_explicit} the two thermometer readings are complementary about the bare temperature,
\begin{equation}
 \bar\beta+\bar\beta^{\vee}=2\beta.
 \label{eq:beta_eff_duality}
\end{equation}
Simultaneously the tilts of the influence state and its mirror are complementary about the equator,
\begin{equation}
 \varphi_S+\varphi_S^{\vee}=\pi .
 \label{eq:tilt_duality}
\end{equation}
The bath itself never does this, since its response changes with the spin. The mirror retains the same $\chi$ but reverses $\cos\varphi_S$. In Eq.~\eqref{eq:rQ_geometric_composition} the denominator becomes $(1+r_0r_S\cos\varphi_S)^2$, so $r_Q^\vee\ge r_0$, with strict inequality whenever the influence polarises the spin [open squares in Fig.~\ref{fig:thermal_geometry}(d)]. For transverse coupling the physical spin and its mirror attain the lower and upper bounds of Eq.~\eqref{eq:rQ_angle_bounds}, respectively.

Now let the bath respond. Conjugation by $f$ reflects the bare Hamiltonian about the coupling axis, $\widetilde H_Q\equiv fH_Qf$, leaving $f\otimes B$ unchanged. Only for transverse coupling, $\cos\theta=0$, is $\widetilde H_Q=-H_Q$. Even then the whole equilibrium state transforms with the Hamiltonian, so the reduced spin is $f\rho_Q f$ and has precisely the same radius $r_Q\le r_0$. Averaging the two Hamiltonians gives the \emph{projected} Hamiltonian
\begin{equation}
 H_\parallel=\tfrac12\big(H_Q+\widetilde H_Q\big)=\frac{\omega_q\cos\theta}{2}\,f .
 \label{eq:dual_sector_hamiltonian}
\end{equation}
In the eigenbasis of $f$ it holds the sector energies $\pm\omega_q\cos\theta/2$. The rest of $H_Q$ flips the spin between aligned and anti-aligned sectors, $H_Q=H_\parallel-v\,\sigma_{\rm flip}$ with $v=\omega_q\sin\theta/2$ and, at $\phi=0$, $\sigma_{\rm flip}=\cos\theta\sigma_x-\sin\theta\sigma_z$. The coupling reflection reverses just the flip amplitude, $\widetilde H_Q=H_\parallel+v\,\sigma_{\rm flip}$. The Gibbs state of the projected Hamiltonian is
\begin{equation}
 \rho_\parallel=\frac{e^{-\beta H_\parallel}}{\Tr e^{-\beta H_\parallel}}
 =\tfrac12\Big[\mathbb I-\tanh\frac{\beta\omega_q\cos\theta}{2}\,f\Big].
 \label{eq:ca_dual_map}
\end{equation}

The projected state is independent of $g$ and invariant under $f$. Hence both $\rho_Q$ and $f\rho_Q f$ approach it as $g\to\infty$ (Appendix~\ref{subsec:history_bounds}),
\begin{equation}
 \lim_{g\to\infty}\rho_Q(\beta,g;H_Q)=\rho_Q(\beta,0;H_\parallel)=\rho_\parallel .
 \label{eq:ca_limit_qubit}
\end{equation}
This is the known ultrastrong mean-force state, the Gibbs state of the bare Hamiltonian projected onto the eigenspaces of the coupling~\cite{cresserWeakUltrastrongCoupling2021a,trushechkinQuantumMasterEquations2022,cerisolaQuantumClassicalCorrespondence2024}. Here it emerges as the endpoint of the exact solution, approached as $g^{-2}$ at fixed temperature. Waveguide experiments have reached nonperturbative coupling of a single superconducting artificial atom to a continuum~\cite{FornDaz20163c6461}, and Eq.~\eqref{eq:ca_limit_qubit} predicts the equilibrium populations to be tested there.

Using the exact solution, we can plot the mean-force state's trajectory through the coupling plane between the bare and projected state as $g$ is varied, as shown in Fig.~\ref{fig:thermal_geometry}(c). Each curve of constant temperature runs from the bare state at $g=0$ to the projected state as $g\to\infty$, while plotting the temperature varied curve of constant coupling leaves the maximally mixed state along the energy axis and turns towards the coupling axis as the bath cools, because cooling at fixed coupling raises $\beta\lambda$ just as strengthening the coupling does.

\subsection{Thermal Geometry}
\label{subsec:relativity}
The group structure that determines how the bare spin and the influence combine naturally suggests a geometric interpretation. Geometry has organised equilibrium thermodynamics for half a century. A metric on the space of Gibbs states, the Fisher information of the family, measures the fluctuations along a path, and its geodesics minimise the dissipation of slow protocols, classically and in open quantum systems~\cite{weinholdMetricGeometryEquilibrium1975,ruppeinerRiemannianGeometryThermodynamic1995,salamonThermodynamicLengthDissipated1983,crooksMeasuringThermodynamicLength2007,scandiThermodynamicLengthOpen2019}. Thermality and relativity also meet more directly. Accelerated observers find the Minkowski vacuum thermal, the flow of time has been proposed to be the modular flow of a thermal state, and the Einstein equation follows as an equation of state~\cite{crispinoUnruhEffectIts2008,connesNeumannAlgebraAutomorphisms1994,jacobsonThermodynamicsSpacetimeEinstein1995}. In each case the geometry is supplied from outside, as a spacetime or as a metric on a family of states. Here the geometry emerges from recombining the two spin weights.

There are two speeds to distinguish. The first is fixed by kinematics. Write $2\rho_Q=\mathbb I+\mathbf r_Q\cdot\boldsymbol\sigma$. Removing the Gibbs factors as in Appendix~\ref{app:inverse_spin} is an $SL(2,\mathbb C)$ congruence. It preserves $\det X=(x^0)^2-|\mathbf x|^2=1-r_Q^2$, the squared Minkowski norm of the corresponding four-vector~\cite{hanStokesParametersMinkowskian1997}. Dividing its spatial components by its time component gives the Bloch velocity. Recombination is therefore precisely Lorentz velocity addition [Eq.~\eqref{eq:rQ_geometric_composition}], with rapidities $\beta\omega_q/2$ and $\chi$. Positivity bounds the speed by $c=1$, attained by the pure states.

The second speed is fixed by thermodynamics. The microscopic bound of Eq.~\eqref{eq:purity_bound} places a second horizon \emph{inside} the unit ball, at the \emph{thermal speed limit}
\begin{equation}
 c_\beta\equiv r_0=\tanh\frac{\beta\omega_q}{2}.
 \label{eq:thermal_light_speed}
\end{equation}
The bare spin already sits on this horizon. A physical bath boost can only brake it relative to that starting point. As the bath cools the horizon approaches the pure states [dotted arcs in Fig.~\ref{fig:thermal_geometry}(c)]. How much coherence can the spin acquire? Each gain in $|m_\perp|=2|\rho_{+-}|$ must be paid for by a change in the temperature read from its populations,
\begin{equation}
 \tanh^2\frac{\bar\beta\omega_q}{2}+m_\perp^2=r_Q^2\le c_\beta^2 .
 \label{eq:thermal_time_dilation}
\end{equation}
In a hot bath, $\tanh x\simeq x$, so the speed limit of Eq.~\eqref{eq:thermal_time_dilation} takes the form of a Minkowski-type bound,
\begin{equation}
 \Big(\frac{\omega_q\bar\beta}{2}\Big)^2\le\Big(\frac{\omega_q\beta}{2}\Big)^2-m_\perp^2 ,
 \label{eq:hot_interval}
\end{equation}
saturated to this order on the purity horizon $r_Q=c_\beta$. The bare inverse temperature plays the part of coordinate time, the renormalised one proper time and the coherence the distance travelled. The signature itself is exact at any temperature. Rearranging Eq.~\eqref{eq:purity_legs} gives
\begin{equation}
 1-r_Q^2=\frac{1}{\cosh^2(\bar\beta\omega_q/2)}-m_\perp^2 .
 \label{eq:thermal_interval}
\end{equation}
What becomes of the mirror? The reflection leaves $\kappa$ invariant, since it interchanges the influence populations without changing their product [Eq.~\eqref{eq:coherence_ratio}]. But $\bar\beta^\vee\ge\beta$, and hence $r_Q^\vee\ge c_\beta$. The frozen-bath mirrors beyond the thermal horizon [open squares in Fig.~\ref{fig:thermal_geometry}(d)] are the \emph{tachyons} of this correspondence. They still lie inside the unit ball. It is the thermal speed limit they exceed. The exact solution also supplies a sense in which the spin acquires \emph{inertia}, to which we now turn.

\subsection{Influence magnitude and the crossover coupling}
\label{subsec:crossover}\label{subsec:limits}
The question of where to draw the boundary between weak and strong coupling in open systems has historically proven challenging, as it depends strongly on both the temperature and the quantity being compared~\cite{cerisolaQuantumClassicalCorrespondence2024,campbellRoadmapQuantumThermodynamics2026}. Here we show that the crossover between regimes can be characterised solely by the influence magnitude $\chi$ [Eq.~\eqref{eq:chi_factored}]. Figure~\ref{fig:thermal_geometry}(a) maps it over temperature and coupling. At each temperature $\chi$ rises monotonically with $g$ and saturates at a finite value $\chi_\infty(\beta)=\lim_{g\to\infty}\chi$ [Eq.~\eqref{eq:chi_inf}]. Let us define the crossover between weak and strong coupling by the halfway point to saturation [marked by filled circles in Fig.~\ref{fig:minkowski_hero}(c)]:
\begin{equation}
 \chi(\beta,g_\star)=\tfrac12\,\chi_\infty(\beta).
 \label{eq:gstar}
\end{equation}

Saturation is reached at the projected state of Sec.~\ref{subsec:reflections}, and the split made there, $H_Q=H_\parallel-v\,\sigma_{\rm flip}$, provides a useful interpretation. In the eigenbasis of the coupling, $H_\parallel$ holds the spin in one sector of $f$, while $\sigma_{\rm flip}$ flips it to the other. Expanding the Gibbs weight in the flips writes the coupled spin as a sum over imaginary-time histories, each a sequence of stretches in one sector or the other, joined by spin flips. Tracing out the bath weighs each history by $e^{-g^2P}$, where $P\ge0$ sums the kernel over pairs of times spent in opposite sectors [Eqs.~\eqref{eq:compact_penalty} and~\eqref{eq:closed_flip_kernel_trace}]. A history without flips gives the projected spin, while a single visit of duration $u$ to the opposite sector carries an energetic cost of $g^2p(u)$ [Eq.~\eqref{eq:short_visit_cost}], and as the coupling grows the bath suppresses every flip and leaves $\rho_\parallel$ [Eq.~\eqref{eq:dual_spin_distance}]. The influence magnitude therefore records how far flips are suppressed in the spin's imaginary-time history.

Why should a single number organise every temperature? In a hot bath the thermal interval is short compared with the spin period, and each further pair of flips carries a factor $(\beta v)^2$. This will suppress multiple flips through the history, and we may therefore consider the case where the spin makes at most one visit to the opposite sector [Eq.~\eqref{eq:thermal_flip_average}]. The bare spin keeps that visit at full weight and the projected spin loses it. The coupled spin will keep a fraction $\bar w$ of its weight and therefore lie a fraction $1-\bar w$ of the way along the chord from the bare spin to the projected spin, on which the influence magnitude reduces to the distance from the bare spin [Eq.~\eqref{eq:hot_flip_components}]. When the interval is also short compared with every bath period the kernel is flat, and a visit lasting a fraction $t$ of the interval costs $4\beta\lambda\,t(1-t)$. The bath then enters only through $\beta\lambda$ (Appendix~\ref{app:hot_bath}), and
\begin{equation}
 \frac{\chi}{\chi_\infty}\to1-\bar w\big(\sqrt{\beta\lambda}\big),\quad
 \bar w(y)=\int_0^1e^{-4y^2t(1-t)}\,dt .
 \label{eq:hot_chi_profile}
\end{equation}
The crossover is where the bath has removed half the weight of the visit, so $\beta\lambda_0g_\star^2\to y_\star^2$ with $\bar w(y_\star)=\tfrac12$. In a slow bath, $\beta\omega_{\max}\lesssim1$, the crossover therefore occurs where the reorganisation energy reaches a fixed multiple of the temperature. This is the scenario plotted in Fig.~\ref{fig:thermal_geometry}, whose bath (Appendix~\ref{app:numerics}) is slow at the hottest temperature shown and never has modes much faster than the spin. Plotted against $g/g_\star$, the exact ratio follows the hot-bath profile at every temperature [Fig.~\ref{fig:thermal_geometry}(b)]. For this bath the hot profile fixes the shape of the crossover and the temperature sets its scale. In units of $(\beta\lambda_0)^{-1/2}$, $g_\star$ rises slowly from its hot-bath value $y_\star$ as the bath cools [Fig.~\ref{fig:ergotropy}(c)]. 

The only difference in a broadband bath comes from the energetic cost of a visit, and the fraction kept becomes $\bar w=\beta^{-1}\int_0^\beta e^{-g^2p(u)}\,du$ (Appendix~\ref{app:hot_bath}). The cost vanishes for the shortest visits, and by thermal periodicity it is the same for durations $u$ and $\beta-u$. Since the kernel is positive the cost is also concave, so the costliest visit lasts half the thermal interval (Appendix~\ref{subsec:history_bounds}). No visit costs more, and concavity keeps every cost above its chord to the midpoint. This means that at the crossover $\bar w=\tfrac12$, we can calculate the  relative energetic penalty imparted by different bath spectra. With the kernel of Eq.~\eqref{eq:K_explicit_cosh}, Eq.~\eqref{eq:short_visit_cost} gives
\begin{equation}
 p(\beta/2)=\frac4\pi\int_0^{\omega_{\max}}\!d\omega\,\frac{J(\omega)}{\omega^2}\tanh\frac{\beta\omega}{4},
 \label{eq:midpoint_cost}
\end{equation}
with $J$ the spectral density at unit coupling. For $J\propto\omega^se^{-\omega/\omega_c}$ and $\beta\omega_c\gg1$ the midpoint cost grows as $\beta^{1-s}$ in a sub-Ohmic bath, $\ln(\beta\omega_c)$ in an Ohmic bath, and saturates in a super-Ohmic bath, so that $g_\star\propto\beta^{-(1-s)/2}$, $g_\star\propto[\ln(\beta\omega_c)]^{-1/2}$ and $g_\star\to$ const respectively. The $(\beta\lambda_0)^{-1/2}$ law is the slow-bath member of this family. An Ohmic bath with $\omega_c=20\omega_q$ and $\omega_{\max}=200\omega_q$ shows the difference [Fig.~\ref{fig:ergotropy}(c)]. As it cools, $\beta\lambda_0g_\star^2$ nearly triples while the cost at the crossover, $g_\star^2p(\beta/2)$, stays close to one. 

We can further relate the role of a flip in the system spin history to that of the time-ordering corrections. A correlated pair at imaginary times $\tau_1<\tau_2$ sandwiches the bare evolution between them, and since $f^2=\mathbb I$,
\begin{equation}
 f\,e^{-(\tau_2-\tau_1)H_Q}f=e^{-(\tau_2-\tau_1)fH_Qf} .
 \label{eq:pair_sandwich}
\end{equation}
On the stretch enclosed by the pair the spin thus evolves under $\widetilde H_Q$. Each enclosed flip changes sign. In the coupling basis, on a fixed history $q(\tau)=\pm1$, the pair simply multiplies the weight by $q(\tau_2)q(\tau_1)=(-1)^N$, with $N$ the number of intervening flips. These are numbers, so the Gaussian average needs no time ordering and gives $e^{g^2(\beta\lambda_0-P[q])}$ [Eq.~\eqref{eq:aligned_pairs}].

What then has become of the time-ordering corrections? Let $\langle\,\cdot\,\rangle_0$ sum the bare histories between each pair of end sectors, with the bare propagator divided out on the left, so $\langle1\rangle_0=\mathbb I$. Taking the logarithm \emph{after} this sum gives
\begin{equation}
 \Delta=g^2\beta\lambda_0\,\mathbb I+
 \log\big\langle e^{-g^2P}\big\rangle_0 .
 \label{eq:penalty_cumulants}
\end{equation}
In particular,
\begin{equation}
 \begin{aligned}
 \Delta_2&=g^2\big(\beta\lambda_0\,\mathbb I-\langle P\rangle_0\big),\\
 \Delta_4&=\tfrac{g^4}{2}\big(\langle P^2\rangle_0-\langle P\rangle_0^2\big).
 \end{aligned}
 \label{eq:pair_quartet_from_flips}
\end{equation}
Beyond the scalar displacement, $\Delta_{2n}$ is $(-g^2)^n/n!$ times the $n$th ordered cumulant of $P$ (Appendix~\ref{subsec:flips_time_ordering}).

The pair exponent sees only the mean penalty. Its influence magnitude $\chi_2=g^2\chi_0$, with $\chi_0$ independent of $g$, grows without bound and eventually drives the spin through the purity horizon [Fig.~\ref{fig:thermal_geometry}(b)]. What the mean misses is that a history without flips pays \emph{nothing}. The higher cumulants record how the penalty fluctuates from history to history. In the full average of Eq.~\eqref{eq:penalty_cumulants} every fixed history that flips is exponentially suppressed as $g$ grows, while the histories without flips retain their full weight. Here, then, is the \emph{inertia} supplied by time ordering. It halts the spin at $\rho_\parallel$. The last flips to survive leave the spin in the opposite sector for the shortest time. A single flip near either end gives the leading departure from saturation [Eqs.~\eqref{eq:odd_spin_tail} and~\eqref{eq:chi_from_spin}],
\begin{align}
 \chi&=\chi_\infty-\frac{C_1}{g^2}+O(g^{-4}),\notag\\
 C_1&=\frac{\omega_q\sin^2\theta\,\cosh(\beta\omega_q\cos\theta/2)\sinh(\beta\omega_q/2)}{4\lambda_0\sinh\chi_\infty} .
 \label{eq:single_visit_tail}
\end{align}

Summing the positive history weights for $\rho_Q$ and applying Eq.~\eqref{eq:common_channel_factor} thus gives both responses to all orders, without ever expanding $\log W$ in $g^2$.

What remains numerical? For a general continuous $J(\omega)$ the responses $\Sigma_z$ and $\Sigma_\perp$ are transcendental functionals of the kernel. In the crossover we must still evaluate them. We already know the operator form of $H_{\mathrm{MF}}$ and of the entanglement Hamiltonian [Eqs.~\eqref{eq:HMF_final_clean} and~\eqref{eq:influence_entanglement_hamiltonian}], the boost geometry, the purity bound and the limiting laws. Nor need we sample the bath. In a direct average of $\mathbb E_\xi[U_\xi(\beta)]$ [Eq.~\eqref{eq:quenched_identity_main}], even a commuting spin carries a noise factor $e^{\pm\Xi}$ of relative variance $e^{2\beta\lambda}-1$ [Eq.~\eqref{eq:integrated_variance_linear}]. Here we integrate out the oscillators analytically, leaving a sign-problem-free sum over flip numbers and continuous flip times, with $0<e^{-g^2P[q]}\le1$. There is no Trotter slicing and no bosonic cutoff of the kind that compromises numerical renormalisation group (NRG) calculations in the localised sub-Ohmic phase~\cite{Vojta2012Truncation}. At fixed temperature the flip tail is bounded uniformly in $g$. For moderate $\beta v$ low-dimensional quasi-Monte Carlo quadrature suffices, with coupling derivatives taken analytically. Only for the deep cold scaling calculations here, $\beta v\gg1$, do we sample all flip orders by continuous-time clusters~\cite{winterQuantumPhaseTransitionSubohmic2009} (Appendix~\ref{app:numerics}).

\begin{figure*}[t]
\centering
\includegraphics[width=\textwidth]{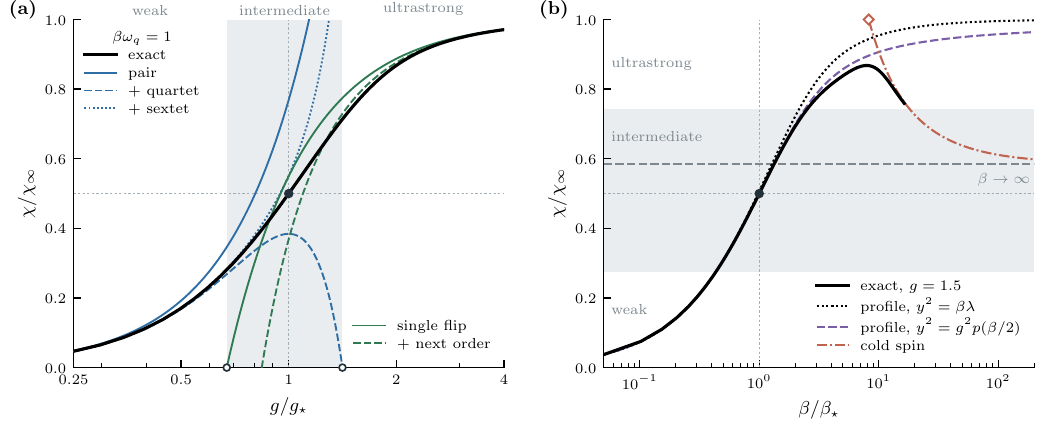}
\caption{The crossover approached from both ends, for the bath of Fig.~\ref{fig:thermal_geometry}. (a) The ratio $\chi/\chi_\infty$ against coupling at $\beta\omega_q=1$. Blue lines expand about the bare spin in correlated pairs: the pair exponent (solid), with the quartet (dashed) and then the sextet (dotted) time-ordering correction added. Green lines expand about the projected spin in flips: the single flip of Eq.~\eqref{eq:single_visit_tail} (solid), and the next order (dashed), whose coefficient is fitted to the exact solution. The shaded band lies between the couplings at which the single flip and the quartet-corrected pair exponent return the spin to $\rho_0$ (open circles), and the crossover (filled circle) lies at its centre. (b) The same ratio as the bath cools at $g=1.5$, against $\beta/\beta_\star$, where $\chi=\chi_\infty/2$ at $\beta_\star$. The hot profile of Eq.~\eqref{eq:hot_chi_profile} is evaluated at $y^2=\beta\lambda$ (dotted) and at the running coupling $y^2=g^2p(\beta/2)$ of Eq.~\eqref{eq:midpoint_cost} (dashed). The cold-spin line is Eq.~\eqref{eq:cold_expansion}, with the offset of the reduced ground state, drawn from where it reaches $\chi_\infty$ (diamond), and the dashed grey line is its limit, Eq.~\eqref{eq:cold_ratio}. The shaded band is the intermediate regime of a hot bath. The thick black curve gives the exact solution up to $\beta\omega_q=16$, where it meets the cold-spin asymptote (Appendix~\ref{app:crossover_numerics}).}
\label{fig:regimes}
\end{figure*}

No finite truncation of the influence exponent can reproduce this halt. A finite sum of corrections is a polynomial in $g^2$, which at large coupling carries the spin past the purity bound, towards a pure state. The corrections alternate in sign [Figs.~\ref{fig:thermal_geometry}(b) and~\ref{fig:regimes}(a)]. The first, $\Delta_4$ [Eq.~\eqref{eq:dual_quartet_correction}], opposes the pair exponent, halts the outward motion and then returns the spin to $\rho_0$, after which the truncated spin crosses the purity bound on the far side. The next, $\Delta_6$ [Eq.~\eqref{eq:dual_sextet_correction}], restores the outward push. Each added order follows the exact solution to stronger coupling and then leaves it more abruptly. Every correction grows as the bath cools, so the colder the bath, the sooner the expansion in $g^2$ fails. The halt at $\rho_\parallel$, inside the purity bound, belongs to the whole ordered sum. Fig.~\ref{fig:regimes}(a) also shows the conjugate effect when considering flip deviations from the projected state, where the missing low-order corrections mean the state converges to the bare Gibbs state at finite $g$.  

Cooling at fixed coupling raises $\beta\lambda$ just as strengthening the coupling does, so a coupling that crosses over in a classical bath follows the same profile in temperature, measured against the crossover temperature $\beta_\star$ at which $\chi=\chi_\infty/2$ [Fig.~\ref{fig:regimes}(b)]. Once the bath modes are quantum, $\beta\lambda$ overstates how fast cooling strengthens the coupling. The bath acts through the cost of the spin's visits, and the costliest, $g^2p(\beta/2)$ of Eq.~\eqref{eq:midpoint_cost}, equals $\beta\lambda$ in a classical bath but grows only logarithmically in an Ohmic one. This is the running coupling of the problem. Put in place of $\beta\lambda$ in the hot profile, which replaces the cost of every visit by the parabola through the costliest, it follows the exact ratio until the spin itself grows cold, and at $g=1$ it places the crossover within a per cent of the exact one, while $\beta\lambda$ falls a tenth short.

A cold spin breaks the correspondence. As $\beta$ grows, the bare and projected spins approach pure states, with radii $\tanh(\beta\omega_q/2)$ and $\tanh(\beta\omega_q|\cos\theta|/2)$, while the coupled spin settles in the reduced ground state, which its entanglement with the bath keeps mixed (Sec.~\ref{subsec:ground_state}). Equation~\eqref{eq:chi_from_spin} then gives an influence magnitude that grows only as $\beta\omega_q/2$ (Appendix~\ref{app:influence_limits}),
\begin{equation}
 \chi=\frac{\beta\omega_q}{2}+\ln\Big[\frac{1+m_z}{\sqrt{1-r_Q^2}}\Big]_{\rm GS}+o(1),
 \label{eq:cold_expansion}
\end{equation}
with an offset fixed by the reduced ground state, while the influence magnitude of the projected state approximates $\chi_\infty\simeq(1+|\cos\theta|)\beta\omega_q/2$ [Eq.~\eqref{eq:chi_inf_cold}]. At every coupling $g>0$ we therefore have
\begin{equation}
 \lim_{\beta\to\infty}\frac{\chi}{\chi_\infty}=\frac1{1+|\cos\theta|} .
 \label{eq:cold_ratio}
\end{equation}
This limit depends on the coupling angle alone, and for $\theta=\pi/4$ it lies in the intermediate regime. Since it exceeds one half,  there is a crossover at every finite coupling $g>0$, at a temperature fixed by the reduced ground state rather than by the running coupling. Notably, in the cold regime it is possible to identify a \emph{turnover} in $\chi$, where for an intermediate temperature regime the coupling passes into the ultrastrong regime and turns back. Its spin follows the projected spin only while the projected spin is the more mixed of the two. Once the bath has cooled the projected spin past the purity of the reduced ground state, the coupled spin falls behind, and the coupling at which Eq.~\eqref{eq:cold_expansion} reaches $\chi_\infty$ locates the turnover [Fig.~\ref{fig:regimes}(b)]. Ultrastrong coupling is thus a \emph{window} in temperature, open only above a threshold coupling. The window widens as the coupling grows and the reduced ground state becomes purer, but only logarithmically, because that purity approaches one as a power of the coupling while the projected spin's approaches it exponentially in $\beta$. In a cold bath every coupling therefore runs to the same value, the weak ones from below and the strong ones from above.

\subsection{Susceptibilities and work}
\label{subsec:heat_engine_work}

Between the bare and projected states the spin loses radius, from $r_0$ to $r_\parallel=\tanh(\beta\omega_q|\cos\theta|/2)$, and its polar angle $\varphi_Q$ [Eq.~\eqref{eq:tilt_angle_def}] falls from $\pi$ to $\pi-\theta$. How fast does each change? Measuring both in units of their total change, and the coupling in units of $g_\star$, removes every free scale. Figure~\ref{fig:ergotropy}(d,e) compares the scaled tilt and radius susceptibilities with the hot-bath profiles of Appendix~\ref{app:hot_bath}, with neither axis fixed by a measured peak. The tilt susceptibilities at all temperatures nearly coincide with the hot profile. The radius susceptibilities do so in a hot bath, but colder spins lose radius faster near the crossover, and the coldest regains a little on its way to the projected state.

The tilt is what makes work available. Thermalisation-assisted charging gives it an operational meaning. Connect the spin to the bath, let it equilibrate, then disconnect it suddenly and discharge it against $H_Q$ in a unitary stroke~\cite{Hovhannisyan202070a9d8,Campaioli202459962a}. The work of that stroke is bounded by the ergotropy $\mathcal W=\Tr(\rho H_Q)-\min_U\Tr(U\rho U^\dagger H_Q)$~\cite{allahverdyanMaximalWorkExtraction2004,kalsiThermodynamicWorkQuantum2026}, and for a qubit the optimal unitary rotates the Bloch vector onto the ground direction $-\hat{\mathbf z}$ at fixed radius:
\begin{align}
 \mathcal W&=\frac{\omega_q}{2}\big(r_Q+m_z\big)\label{eq:ergotropy_qubit}\\
 &=\frac{\omega_q}{2}\,\frac{m_\perp^2}{r_Q+|m_z|} .\label{eq:ergotropy_exact}
\end{align}
The populations stay passive, $m_z\le0$, at every coupling and temperature shown, so all of $\mathcal W$ is enabled by coherence in the energy basis~\cite{francicaQuantumCoherenceErgotropy2020}. The purity is capped by Eq.~\eqref{eq:purity_bound}, but the tilt still stores work. Its ultrastrong value is set by the projected state,
\begin{equation}
 \mathcal W_\infty=\frac{\omega_q}{2}\,(1-|\cos\theta|)\,|\tanh(\beta\omega_q\cos\theta/2)| .
 \label{eq:work_scale_endpoints}
\end{equation}
Whether stronger coupling improves a thermal machine is a central question of strong-coupling thermodynamics, and in Otto and Carnot cycles the answer turns on equilibration times, decoupling costs and which work reaches the load~\cite{campbellRoadmapQuantumThermodynamics2026,latuneCyclicQuantumEngines2023,kaneyasuQuantumOtto2023,liuStrongCouplingCarnot2024}. The equilibrium spin isolates the unitary stroke. How much work does the next increment of coupling buy at a given temperature?

In a hot bath $\mathcal W/\mathcal W_\infty\to P_{\mathcal W}(\sqrt{\beta\lambda})$, a profile rising from zero to one [Eq.~\eqref{eq:hot_ergotropy_profile}]. The work susceptibility $\partial_g\mathcal W$ then peaks at a coupling $g_{\mathcal W}$ with
\begin{equation}
 \beta\lambda_0\,g_{\mathcal W}^2\to y_{\mathcal W}^2 ,
 \label{eq:work_optimal_coupling}
\end{equation}
where $y_{\mathcal W}$ maximises $P_{\mathcal W}'$ and depends only on the coupling angle. The work-optimal and crossover couplings therefore scale alike, as $(\beta\lambda_0)^{-1/2}$, with different coefficients. The coupling that buys the most work per increment has a reorganisation energy proportional to the temperature. As the bath cools both drift upwards from their hot-bath values in these units, $g_{\mathcal W}$ faster [Fig.~\ref{fig:ergotropy}(c)]. Scaled by $g_\star$ and $\mathcal W_\infty$, the work susceptibilities at all temperatures nearly follow the hot profile [Fig.~\ref{fig:ergotropy}(f)], the colder ones peaking slightly later.

\begin{figure*}[t]
\centering
\includegraphics[width=\textwidth]{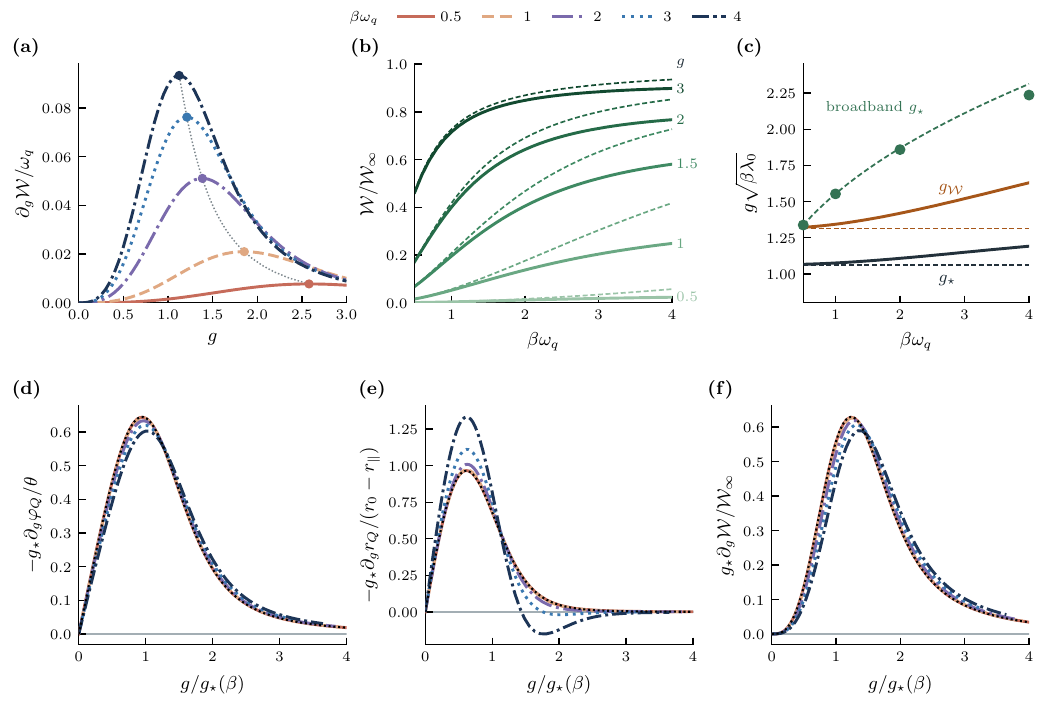}
\caption{Susceptibilities and work for the bath of Fig.~\ref{fig:thermal_geometry}. (a) The work susceptibility, with circles at its maxima $g_{\mathcal W}$ and a dotted line following them across temperature. (b) The work as a fraction of its ultrastrong value $\mathcal W_\infty$ [Eq.~\eqref{eq:work_scale_endpoints}] at the fixed couplings marked on the right, against temperature. Dashed curves give the hot-bath prediction $P_{\mathcal W}(g\sqrt{\beta\lambda_0})$ of Eq.~\eqref{eq:hot_ergotropy_profile}. (c) The crossover coupling $g_\star$ and the work-optimal coupling $g_{\mathcal W}$ in units of $(\beta\lambda_0)^{-1/2}$, with their hot-bath limits $y_\star$ and $y_{\mathcal W}$ (dashed). Green circles give $g_\star$ for the broadband Ohmic bath of Appendix~\ref{app:numerics}, with $\omega_c=20\omega_q$ and $\omega_{\max}=200\omega_q$, in units of its own $(\beta\lambda_0)^{-1/2}$, and the green dashed curve the hot-spin prediction $\bar w=\tfrac12$ with the visit cost of Eq.~\eqref{eq:short_visit_cost}. (d)--(f) Tilt, radius and work susceptibilities scaled by $g_\star$ and by the total change between the bare and projected spins, against $g/g_\star$. Dotted curves are the hot-bath profiles of Appendix~\ref{app:hot_bath}.}
\label{fig:ergotropy}
\end{figure*}

\begin{figure*}[t]
\centering
\includegraphics[width=\textwidth]{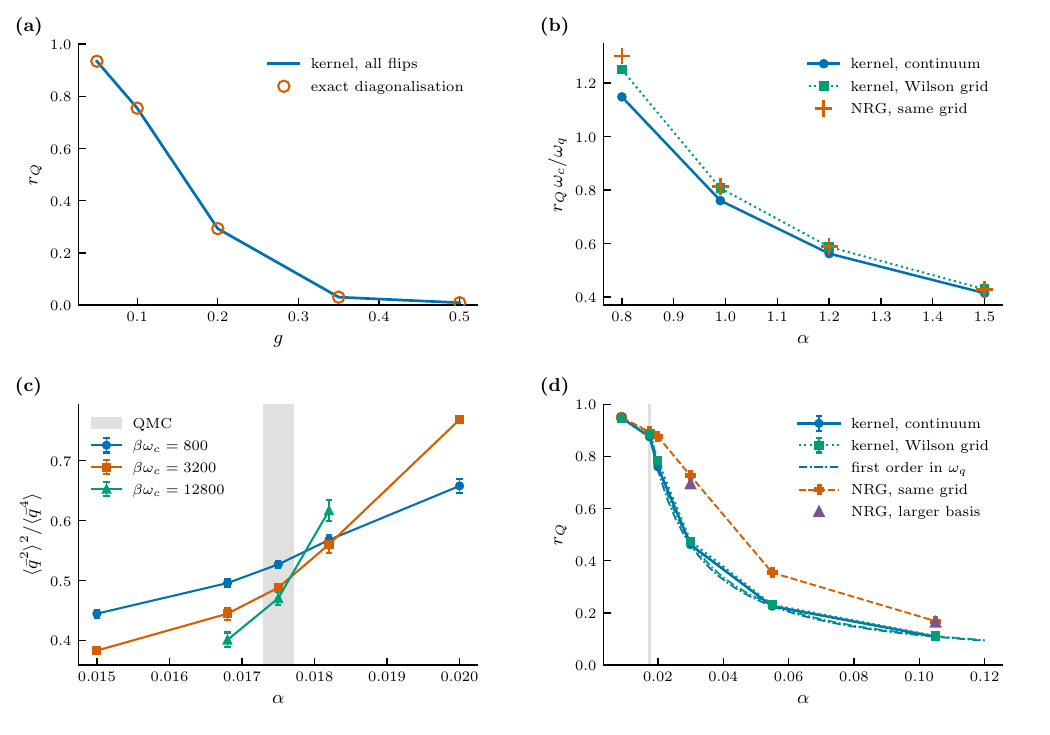}
\caption{The reduced ground state from the closed spin histories [Eq.~\eqref{eq:cold_spin_from_free_energy}] for the unbiased spin-boson model, $\theta=\pi/2$, in the conventions of Refs.~\cite{bullaQuantumPhaseTransitionSubohmic2003,winterQuantumPhaseTransitionSubohmic2009} (Appendix~\ref{app:ground_numerics}). (a) Two oscillator modes at zero temperature: the history sum with all flips (line) and exact diagonalisation (circles). (b) Ohmic bath with $\omega_q=10^{-4}\omega_c$: the Bloch radius from the continuum kernel at $\beta\omega_c=2048$, from the kernel on a Wilson grid with $\Lambda=1.65$ at $\beta\omega_c=1024$, and from the numerical renormalisation group (NRG) on the same grid. (c) Sub-Ohmic bath, $J\propto\omega^{1/5}$ with $\omega_q=0.1\,\omega_c$: the moment ratio of the imaginary-time polarisation at three temperatures. Its crossing locates the localisation transition, and the grey band is the quantum Monte Carlo critical coupling of Ref.~\cite{winterQuantumPhaseTransitionSubohmic2009}. (d) The Bloch radius for the same bath from the continuum and Wilson-grid kernels at $\beta\omega_c=12800$, from NRG on the same grid, and from NRG with a larger bosonic basis. Thin dash-dotted lines are first order in the tunnelling about the localised state, for the continuum and the grid. Error bars are twice the standard error of independent chains.}
\label{fig:ground_state}
\end{figure*}

At fixed coupling, cooling the bath raises both the available work $\mathcal W_\infty$ and the fraction of it that the spin holds [Fig.~\ref{fig:ergotropy}(b)]. In a hot bath $\mathcal W/\mathcal W_\infty$ depends on $g$ and $\beta$ only through $\beta\lambda$, so cooling at fixed coupling is equivalent to strengthening the coupling at fixed temperature. The exact fractions follow this prediction while the bath is hot and fall below it as it cools, consistent with the greater inertia of a colder spin. The work susceptibility itself grows and moves to weaker coupling as the bath cools [Fig.~\ref{fig:ergotropy}(a)].

\subsection{The reduced ground state}
\label{subsec:ground_state}

The same spin histories extend to zero temperature. Summed over all flips, the closed histories give a free energy $\mathcal F_\beta(h,v)$ of the two coupling-basis fields $h=\omega_q\cos\theta/2$ and $v$ (Appendix~\ref{subsection:from-the-bath-kernel-to-the-reduced-ground-state}). Its derivatives are the components of the spin along $f$ and $\sigma_{\rm flip}$, and as the bath is cooled they converge to the reduced ground state [Eq.~\eqref{eq:cold_spin_from_free_energy}], without an expansion in the coupling or a truncation of the bath. Figure~\ref{fig:ground_state} tests this for the unbiased spin-boson model, $\theta=\pi/2$ with $\omega_q$ the tunnelling splitting, in the conventions of Refs.~\cite{bullaQuantumPhaseTransitionSubohmic2003,winterQuantumPhaseTransitionSubohmic2009}. For two oscillator modes the history sum reproduces exact diagonalisation to machine precision. For an Ohmic bath at strong dissipation it agrees closely with the numerical renormalisation group~\cite{Bulla2008} when both use the same logarithmic discretisation of the bath, which itself shifts the result from its continuum value. For a sub-Ohmic bath the moment ratio of the imaginary-time polarisation locates the localisation transition. Its crossings drift towards the quantum Monte Carlo critical coupling~\cite{winterQuantumPhaseTransitionSubohmic2009} as the bath is cooled, and the coldest pair falls within its uncertainty. On the delocalised side the cold spin agrees with NRG. On the localised side NRG gives a radius larger by about half, and neither matching the bath grid nor enlarging the bosonic basis removes the difference. Deep in that phase the spin can be checked independently. Flips are then rare visits to the opposite sector, and to first order in the tunnelling $r_Q=\omega_q\int_0^\infty e^{-g^2p(u)}\,du$, with the visit cost of Eq.~\eqref{eq:short_visit_cost} for this bath. The history sum follows this on both the continuum and the logarithmic grid to within a few parts in a thousand, while NRG on the same grid exceeds it by half [dash-dotted lines in Fig.~\ref{fig:ground_state}(d)]. The error is therefore in NRG: a localised spin displaces the low-frequency oscillators without bound, which a fixed bosonic cutoff cannot accommodate~\cite{winterQuantumPhaseTransitionSubohmic2009,Vojta2012Truncation}. Truncating the time ordering fails here qualitatively: at fixed coupling the pair exponent inverts the populations as the bath is cooled.

%% file: sections/08_discussion.tex
\section{Discussion}
\label{sec:discussion}

With an exact result in hand, new lines of investigation open, and the applications above are only the lowest-hanging fruit. There are several settings in which these results may be tested and applied. For instance, there are quantum circuits that already operate in the regime of nonperturbative coupling~\cite{FornDaz20163c6461}. The HMF naturally arises in Hamiltonian learning~\cite{Anshu2021b87565}, and for a quantum Boltzmann machine with a Gaussian hidden sector the visible probabilities follow from the mean-force Gibbs weight itself, so the trace inequality used to train such machines can be tested against an exact answer~\cite{Amin20188c996e}. On the formal level, the path to arbitrary environments is clear. The exact formula for the Hamiltonian of mean force is not a statement about Gaussian integrals - it is a statement about the algebra of the coupling operators under composition and the adjoint action of the Hamiltonian. Gaussian environments are its quadratic sector, in which the bath enters only through the covariance of the coupling. A non-Gaussian bath adds higher cumulants, which are longer words in the same operators, and the closure extends accordingly. We therefore expect every interacting many-body system in equilibrium to admit a local mean-force description of its subsystems, and richer algebras to generate correspondingly richer changes of representation.

The algebraic view also points in the most ambitious direction. In a response-kernel treatment the influence is a spectral property of the bath, but in the algebraic picture it is controlled by how the coupling commutes with the bare Hamiltonian, which records the quantities that the dynamics conserves locally and so decides how the system thermalises. Eigenstate thermalisation corresponds to no such quantities beyond the energy, the generalised Gibbs ensemble to an extensive set of them, and many-body localisation to an extensive set of quasi-local integrals of motion~\cite{DAlessio20168527d1,Nandkishore2015e97084}. Each scenario should then have a mean-force description fixed by the structure of its conserved quantities relative to the coupling algebra. In this sense the present work may be regarded as a first step towards a unified answer to the question of what rules quantum equilibrium.

One theme of the present work has been how a change of representation can make the physics of a system more transparent. Most explicitly it arose in the thermal geometry, itself derived from a more primitive change of frame - the factorisation of the mean-force state into the Gibbs weight and the influence of the bath. This is pleasingly recursive, but there is perhaps an even deeper change of representation at play. Consider one of our more innocuous observations. The work stored in the spin is carried by its coherence in the energy basis, the part of the state that no temperature can encode [Eq.~\eqref{eq:ergotropy_exact}]. The susceptibility of the ergotropy finds its maximum in the crossover regime [Fig.~\ref{fig:ergotropy}(f)], where neither the bare Gibbs state with its pair correction nor the projected state describes the spin. Near either limit a short description suffices, and the increment buys little. The optimal coupling for a quantum heat engine therefore corresponds to the parameter regime which requires resolving the bath as well as the spin. That is, \emph{where the most information is required to describe it}. If framed in terms of thermal and informational dynamical equivalence, this result becomes retrospectively obvious.

There is perhaps a still deeper lesson to be drawn. The alchemy from inconceivable to undeniable is usually a sign of a principle at work. What could this be? A first attempt to catch its shape might be as follows: \emph{the work physically extractable from a system per increment of control is in inverse proportion to the compressibility - or approximability - of its formal representation}. One might object that exact solutions, such as those developed here, undermine this statement. This is only true if one forgets - as people inevitably do - that the \emph{creation} of a solution is not thermodynamically free. Any work extracted through a model's solution should be amortised against the free energy spent to create it. Exactness does not abolish this cost, but it does time-order it.

%% file: sections/09_acknowledgments.tex
\section*{Acknowledgments}
This work has been supported by the European Union and the European Innovation Council through the Horizon Europe project QRC-4-ESP (Grant No. 101129663), and EU Horizon Europe Quest project (No. 101156088).

\section*{AI disclosure}
Numerical calculations, checks of the results and the consistency of the manuscript draft were assisted by \emph{EigenEngine}, an integrated research environment and model harness, using models from the Claude~5 (Anthropic) and GPT-6 (OpenAI) families. All results were checked by the authors, who remain responsible for the ideas, interpretation and correctness of this work. More information is available at \url{https://gmccaul.co.uk/eigenengine}.

\section*{Data availability}
The numerical data and code used to produce Figs.~\ref{fig:minkowski_hero} and~\ref{fig:bloch_overview}--\ref{fig:ground_state} are available at \url{https://gmccaul.co.uk/equilibrium-from-the-inside-out/}. Appendix~\ref{app:numerics} describes the calculations.

%% file: appendices/A_gaussian_averaging.tex
\section{Averaging of the Time-Ordered Gaussian Propagator}
\label{app:gaussian_averaging}

To average the propagator in Eq.~\eqref{eq:interaction_picture_ordered_noise}, start with its first nonzero contribution. The Gaussian field is centred, so a single coupling operator averages to zero. At two times the field average is just $K(\tau-\tau')$. The corresponding pair term is
\begin{align}
 \Delta_2(\beta)
 &=\tfrac12\int_0^\beta d\tau\int_0^\beta d\tau'\,
 K(\tau-\tau')\,\mathcal T_\tau[\tilde f(\tau)\tilde f(\tau')]
 \label{eq:square_pair_integral}\\
 &=\int_0^\beta d\tau\int_0^\tau d\tau'\,
 K(\tau-\tau')\,\tilde f(\tau)\tilde f(\tau').
 \label{eq:folded_pair_integral}
\end{align}
In the half of the square with $\tau'>\tau$, time ordering puts $\tilde f(\tau')$ on the left. Exchanging $\tau$ and $\tau'$ there gives the other half because $K$ is symmetric. This accounts for the cancellation of the factor $1/2$.

What changes when there is more than one pair? Wick's theorem~\cite{Wick1950,Isserlis1918} gives the field average at $2n$ times:
\begin{align}
 \big\langle\xi(\tau_1)\cdots\xi(\tau_{2n})\big\rangle
 &=\sum_P\prod_{(a,b)\in P}K(\tau_a-\tau_b).
 \label{eq:noise_wick_pairings}
\end{align}
A pairing $P$ simply assigns a partner to each time. In the Dyson expansion the system operators remain in chronological order, so relabelling the integration variables gives the same integral for each of the $(2n)!/(2^n n!)$ pairings. Folding each pair onto its triangle cancels the $2^n$; the Dyson factor $1/(2n)!$ leaves $1/n!$. In $W=\langle W_\xi\rangle_\xi=\mathbb I+W_2+W_4+\cdots$, denote the entire term of order $g^{2n}$ by $W_{2n}$, including its factor $g^{2n}$. Equivalently it is the Green-function path sum in Eq.~\eqref{eq:propagator_from_ordered_green_functions}. In time variables it reads
\begin{align}
 W_{2n}={}&\frac{1}{n!}
 \left[\prod_{a=1}^{n}\int_0^\beta du_a\int_0^{u_a}dv_a\,K(u_a-v_a)\right]\notag\\
 &{}\times\mathcal T_\tau\!
 \left[\tilde f(u_1)\tilde f(v_1)\cdots\tilde f(u_n)\tilde f(v_n)\right].
 \label{eq:app_rhs_series}
\end{align}
Each integral acts on the product on the second line. This is the sense in which the pair generates every order: use the integrand of $\Delta_2$ once for each pair, but order \emph{all} the times before integrating. Multiplying already integrated copies of $\Delta_2$ would keep each pair adjacent.

\subsection*{Generating the time-ordering corrections}
\label{app:triangular_folding}

By definition the averaged propagator is $e^\Delta$. Write $\Delta=\Delta_2+\Delta_4+\Delta_6+\cdots$ order by order, where $\Delta_{2n}$ contains $n$ factors of the bath covariance. Since the constant term of $e^\Delta$ is the identity, $W_2=\Delta_2$. At order $g^4$, exponentiating that pair already supplies $\Delta_2^2/2!$. The quartet correction is what remains:
\begin{align}
 \Delta_4 &= W_4-\frac{1}{2!}\Delta_2^2 .
 \label{eq:two_pair_ordering_correction}
\end{align}
For example, take $u_1>u_2>v_1>v_2$. The product in $\Delta_2^2$ puts $\tilde f(v_1)$ before $\tilde f(u_2)$, whereas $W_4$ puts it after. On this domain their operator orderings differ by $\tilde f(u_1)[\tilde f(u_2),\tilde f(v_1)]\tilde f(v_2)$. It is \emph{only} the order of the coupling operators that matters - there are no higher order cumulants of the bath to be accounted for. This is crucial, as it means that the corrections from time ordering can be handled order by order.

The same subtraction generates the whole hierarchy. At order $g^{2n}$ the new $\Delta_{2n}$ occurs only in the linear term of $e^\Delta$. All other contributions are ordered products of lower orders whose subscripts add to $2n$. Hence, for $n\ge2$,
\begin{align}
 \Delta_{2n}
 &=W_{2n}-\sum_{r=2}^{n}\frac{1}{r!}
 \sum_{\substack{m_1+\cdots+m_r=n\\m_h\ge1}}
 \Delta_{2m_1}\cdots\Delta_{2m_r}.
 \label{eq:recursive_influence_orders}
\end{align}
To go directly from $\Delta_{2n}$ to $\Delta_{2n+2}$, keep the matrix products in the order in which they occur in $\log W$. For example, $\Delta_4$ has two terms, $W_4$ and $-W_2W_2/2$. To advance either term, the new pair can join its last factor, or it can stand on its own to the right. In the first case the number of factors is unchanged. In the second it increases from $r$ to $r+1$, so the logarithm changes the coefficient from $(-1)^{r-1}/r$ to $(-1)^r/(r+1)$.

Explicitly, both sums below run over the same ordered lists of positive integers $m_1,\ldots,m_r$ with sum $n$, allowing all lengths $1\le r\le n$. The first line is just the expansion of $\log W$ at the known order; the second advances each of its terms by one pair:
\begin{align}
 \Delta_{2n}
 &=\sum_{m_1+\cdots+m_r=n}
 \frac{(-1)^{r-1}}{r}\prod_{h=1}^r W_{2m_h},
 \label{eq:adjacent_influence_order}\\
 \Delta_{2n+2}
 &=\sum_{m_1+\cdots+m_r=n}
 \frac{(-1)^{r-1}}{r}\left(\prod_{h=1}^{r-1}W_{2m_h}\right)\notag\\[-2pt]
 &\hspace{12mm}\times\left(W_{2(m_r+1)}-\frac{r}{r+1}W_{2m_r}W_2\right).
 \label{eq:append_one_pair}
\end{align}
The factors preceding the last one are untouched; for $r=1$ their product is the identity. To obtain $W_{2(m_r+1)}$ from $W_{2m_r}$ in Eq.~\eqref{eq:app_rhs_series}, include the new pair in the same time ordering and divide by $m_r+1$. In $W_{2m_r}W_2$ the new pair is integrated separately. Every product at the next order occurs once: remove its final factor if it is $W_2$, otherwise shorten that factor by one pair.

For the step from the quartet to the sextet, the coefficient of $W_4$ is one and that of $W_2W_2$ is $-1/2$. Their respective contributions to the next order are
\begin{align}
 \Delta_6={}&\left(W_6-\tfrac12 W_4\Delta_2\right)
 -\tfrac12\left(\Delta_2 W_4-\tfrac23\Delta_2^3\right).
 \label{eq:advance_quartet_to_sextet}
\end{align}
No new bath kernel enters this step. What must be retained from the quartet is its ordered product expression, not just the value of its integral. When the coupling operators commute at all times, $W_{2n}=\Delta_2^n/n!$ and every correction beyond the pair vanishes.

%% file: appendices/B_finite_level_influence_exponent.tex
\section{The influence exponent for a finite-level system}
\label{app:ordered_gap_exponent}

To calculate $\Delta_{ij}$ we keep the two end levels fixed, just as in Sec.~\ref{subsec:green_function}. Start with the pair term $(\Delta_2)_{ij}$ in Eq.~\eqref{eq:Delta_def}. Inserting $\sum_k\ket{k}\bra{k}=\mathbb I$ between the coupling operators gives one virtual level to sum over. For $\tau_1>\tau_2$ the path $i\to k\to j$, written in matrix-product order, contributes
\begin{equation}
 f_{ik}f_{kj}\,
 e^{\omega_{ik}\tau_1+\omega_{kj}\tau_2}K(\tau_1-\tau_2)
\label{eq:virtual_pair_integrand}
\end{equation}
to the integrand. The factors $f_{ik}f_{kj}$ give the transition amplitude, and integrating the remaining factors over the triangle gives its bath weight $G^>(\omega_{ik},\omega_{kj})$ [Eqs.~\eqref{eq:ftilde_matrix_elements} and~\eqref{eq:Ggt_def}]. For the quartet the path is $i\to k_1\to k_2\to k_3\to j$. There are three ways to pair its four vertices, but each pairing multiplies the same amplitude $f_{ik_1}f_{k_1k_2}f_{k_2k_3}f_{k_3j}$. At order $2n$, write $p=(k_0,\ldots,k_{2n})$ with $k_0=i$ and $k_{2n}=j$. The product of its coupling matrix elements is $F_p$ and its ordered gaps are $\boldsymbol\omega_p=(\omega_{k_{a-1}k_a})_{a=1}^{2n}$. We first calculate the Green's function that weights this path in the averaged propagator, then determine the corresponding weight in its logarithm.

Let $P_E$ project onto the eigenspace of $H_Q$ with energy $E$. Collect the matrix elements of $f$ that cross the same signed gap into one operator,
\begin{equation}
 f_\omega=\sum_{E-E'=\omega}P_E fP_{E'},\qquad
 \tilde f(\tau)=\sum_\omega e^{\omega\tau}f_\omega .\label{eq:gap_operator_decomposition}
\end{equation}
The second identity follows from $[H_Q,f_\omega]=\omega f_\omega$ and includes transitions inside a degenerate eigenspace through $f_0$. At ordered times $\tau_1>\cdots>\tau_{2n}$ the rightmost operator acts first on $\ket j$. For any given path we can take $F_p$ outside the integral. Summing over the ways to pair its vertices then gives the ordered Green function at $\boldsymbol\omega=\boldsymbol\omega_p$:
\begin{align}
 G^>_{2n}(\boldsymbol\omega)
 &=\int_{\beta>\tau_1>\cdots>\tau_{2n}>0}\!\!\!\!
 d^{2n}\tau\,e^{\sum_{a=1}^{2n}\omega_a\tau_a}\notag\\
 &\quad\times\sum_P\prod_{(a,b)\in P} K(\tau_a-\tau_b),
 \label{eq:gap_word_weight}
\end{align}
where $P$ runs over the pairings [Eq.~\eqref{eq:noise_wick_pairings}] of $1,\ldots,2n$. For $n=1$ the simplex is the triangle of Eq.~\eqref{eq:Ggt_def}, so $G^>_2=G^>$. Summing over virtual levels now gives Eq.~\eqref{eq:propagator_from_ordered_green_functions} explicitly:
\begin{equation}
 W_{ij}=\delta_{ij}+\sum_{n\geq1}
 \sum_{p:\,k_0=i,\,k_{2n}=j}
 F_p\,G^>_{2n}(\boldsymbol\omega_p).\label{eq:gap_word_moment_series}
\end{equation}
In Sec.~\ref{subsec:green_function} we defined $L_{2n}$ as the weight multiplying the same $F_p$ in $\Delta$ rather than in $W$. To pass from one to the other, apply the subtraction of Eq.~\eqref{eq:recursive_influence_orders} to this path. With just two transitions there is nothing to subtract: $L_2=G^>_2$. For the quartet the three pairings contribute $K_{12}K_{34}$, $K_{13}K_{24}$ and $K_{14}K_{23}$ under the integral in Eq.~\eqref{eq:gap_word_weight}, where $K_{ab}=K(\tau_a-\tau_b)$. Exponentiating the pair term has already supplied half the product of the first and last pairs. Thus
\begin{align}
 L_4(\omega_1,\ldots,\omega_4)
 &=G^>_4(\omega_1,\ldots,\omega_4)\notag\\
 &\quad-\tfrac12 L_2(\omega_1,\omega_2)L_2(\omega_3,\omega_4).
 \label{eq:four_gap_log_weight}
\end{align}
The two factors share the virtual level $k_2$, but their times are integrated independently. This explains why the subtraction in Fig.~\ref{fig:four_transition_log_weight} does not simply cancel the drawing with the same pairing.

For a longer path, dividing the ordered list of gaps into $r$ consecutive blocks $B_1,\ldots,B_r$ gives one product of lower orders. Only blocks of positive even length occur. With $|B_h|$ the number of transitions in a block, the factorial rule reads
\begin{align}
 L_{2n}(\boldsymbol\omega)
 &=G^>_{2n}(\boldsymbol\omega)\notag\\
 &\quad-\sum_{r=2}^{n}\frac{1}{r!}
 \sum_{\boldsymbol\omega=B_1|\cdots|B_r}
 \prod_{h=1}^{r}L_{|B_h|}(B_h).
 \label{eq:gap_word_log_weight}
\end{align}
Each block on the right is shorter than the path being calculated. Given the bath kernel and the system energies, integrate Eq.~\eqref{eq:gap_word_weight}, subtract those products, and restore the coupling matrix elements:
\begin{align}
 (\Delta_{2n})_{ij}
 &=\sum_{p:\,k_0=i,\,k_{2n}=j}F_p\,L_{2n}(\boldsymbol\omega_p),\notag\\
 \Delta_{ij}&=\sum_{n\ge1}(\Delta_{2n})_{ij}.
 \label{eq:ordered_gap_exponent}
\end{align}
At every order the endpoints give the same operator $\ket i\bra j$; the virtual levels change its coefficient. This is why longer paths do not enlarge the system algebra in Sec.~\ref{sec:qubit_closure}. The recursion gives each order in $K=g^2K_0$ without assuming the resulting series for $\log W$ converges at every coupling.

\subsection{Evaluating an ordered diagram by residues}
\label{app:ordered_residues}

What happens to an ordered integral when two transition frequencies coincide? Separate denominators obtained by partial fractions can diverge even though the original integral is finite. We use the meromorphic functional calculus of Riechers and Crutchfield~\cite{riechersCrutchfieldMeromorphic2018} to keep the coincident rates together. Start with a fixed pairing in Eq.~\eqref{eq:gap_word_weight}. For each pair $(a,b)$, $a<b$, the time separation $u=\tau_a-\tau_b$ is positive. If we write $K(u)=g^2\sum_\mu c_\mu e^{-\gamma_\mu u}$, each ordered pair will contribute a factor $e^{-\gamma_\mu(\tau_a-\tau_b)}$. This can be interpreted as subtracting $\gamma_\mu$ from the transition rate at $a$ and adding it at $b$. 

Now denote the resulting rates by $\alpha_1,\ldots,\alpha_m$, with $m=2n$, and integrate over waiting times: $u_0=\beta-\tau_1$, $u_h=\tau_h-\tau_{h+1}$ and $u_m=\tau_m$. These intervals are nonnegative, sum to $\beta$, and have unit Jacobian. Since $\tau_a=u_a+\cdots+u_m$, the exponent is $\sum_{h=0}^m d_h u_h$ with $d_0=0$ and $d_h=\alpha_1+\cdots+\alpha_h$. The Laplace transform over the total imaginary time interval at fixed rates removes the constraint on the sum. Each interval then contributes $\int_0^\infty e^{-(z-d_h)u}\,du=(z-d_h)^{-1}$ for $\operatorname{Re}z>\max_h\operatorname{Re}d_h$.

The product of these factors is a single matrix element. Let $M$ have diagonal $d_0,\ldots,d_m$ and ones immediately above the diagonal, with all other entries zero. Back substitution in $(zI-M)R=I$ gives $R_{mm}=(z-d_m)^{-1}$ and $R_{hm}=R_{h+1,m}/(z-d_h)$ for $h<m$. Inverting the transform of $R_{0m}$ - or equivalently applying Eq.~(23) of Ref. \cite{riechersCrutchfieldMeromorphic2018} to the exponential - gives
\begin{align}
 I_m&=(e^{\beta M})_{0m}\notag\\
 &=\sum_{\lambda\in\{d_0,\ldots,d_m\}_{\rm distinct}}
 \operatorname*{Res}_{z=\lambda}
 \frac{e^{\beta z}}{\prod_{h=0}^{m}(z-d_h)} .
 \label{eq:word_residues}
\end{align}
To recover $G_m^>$, multiply $I_m$ by the factors $g^2c_\mu$ and sum over mode choices and pairings. Distinct rates yield simple poles, and when a rate $\lambda$ occurs $p$ times, the residue is the $(p-1)$st derivative of the regular factor at $\lambda$, divided by $(p-1)!$. For example, a transition of gap $\omega$ followed by its reverse gives rates $(0,d,0)$ with $d=\omega-\gamma_\mu$. The integrand in Eq.~\eqref{eq:word_residues} is $e^{\beta z}/[z^2(z-d)]$. For $d\ne0$ the residue at $d$ is $e^{\beta d}/d^2$; the derivative at the double pole at zero supplies $-(1+\beta d)/d^2$. Their sum tends to $\beta^2/2$ as $d\to0$, just the area of the time-ordering triangle. The same prescription treats resonance at higher orders.

\paragraph{Keeping track of unfinished contractions.}
For one diagram the waiting times suffice. To sum the diagrams together, follow the coupling operators in time order and count for each exponential $\mu$ how many partners have yet to be encountered. Represent that count by the occupation of an auxiliary oscillator $a_\mu$. It counts unfinished contractions, not physical bath quanta. For the chosen thermal interval set
\begin{equation}
 \mathcal G=-H_Q-\sum_\mu\gamma_\mu a_\mu^\dagger a_\mu
       +g f\sum_\mu\sqrt{c_\mu}(a_\mu+a_\mu^\dagger).
 \label{eq:aux_line_generator}
\end{equation}
Creation leaves a contraction open and annihilation then closes it. During a separation $u$, one open contraction accumulates $e^{-\gamma_\mu u}$. The two vertices supply $g^2c_\mu$, and the oscillator vacuum average sums all choices of partners by Wick's theorem. Reading the vacuum block therefore restores the ordered spin product with exactly the original Gaussian weights. Only even numbers of vertices contribute, so the sign chosen for the linear vertex is immaterial.

To turn this counting rule into a finite calculation, cap the total occupation at $L$ and call the matrix $\mathcal G_L$. Its vacuum block is obtained by integrating $e^{\beta z}\langle0|(zI-\mathcal G_L)^{-1}|0\rangle/(2\pi i)$ around its spectrum, including repeated poles~\cite{riechersCrutchfieldMeromorphic2018}. Which diagrams did the cap remove? Only those with more than $L$ contractions open at once. In particular every term with at most $L$ pairs is retained. Bounding the absolute weight of \emph{all} higher orders thus bounds the error in the thermally symmetrised qubit block by $\sum_{n>L}x_{\rm abs}^n/n!$, where
\begin{align}
 x_{\rm abs}&=\frac{g^2 e^{\beta\omega_q}}{2}
 \int_0^\beta\!\!\int_0^\beta K_{\rm abs}(|u-v|)\,du\,dv ,
 \label{eq:aux_tier_tail}\\
 K_{\rm abs}(u)&=\sum_\mu |c_\mu|e^{-\operatorname{Re}(\gamma_\mu)u}.
\label{eq:aux_absolute_covariance}
\end{align}
Indeed, taking absolute values bounds each discarded contraction by the corresponding positive term in $K_{\rm abs}$, after which the Gaussian counting in Appendix~\ref{subsec:history_bounds} applies. This limit of finite vacuum blocks does not require the untruncated generator with a negative rate to generate a bounded semigroup. A bath-mode approximation has its own error: for two kernels with difference $\delta K$, telescoping their products in the same counting argument bounds the change in the symmetrised block by $\delta x\,e^{x_{\max}}$. Here $\delta x$ is the integral defining $x_{\rm abs}$ with $|\delta K|$ in place of $K_{\rm abs}$ and $x_{\max}$ is the larger of the two absolute-kernel integrals including the same prefactor.

\subsection{Ordering corrections for the spin}
\label{app:spin_residues}
For the spin-boson case we can use the same reflection that relates the two physical Hamiltonians in Eq.~\eqref{eq:dual_sector_hamiltonian}. Each factor of $f$ changes the number of unfinished contractions by one. Since $f^2=\mathbb I$, passing $f$ through a waiting interval replaces $H_Q$ by $\widetilde H_Q=fH_Qf$. Passing it through a second time restores $H_Q$. Thus the spin propagates under the bare Hamiltonian when an even number of contractions are open and under its coupling reflection $\widetilde H_Q$ when that number is odd. This holds at any coupling angle.

This reflection gives a direct evaluation of the first term in Eq.~\eqref{eq:append_one_pair}. Mark one of the $m+1$ pairs, at times $v<u$. Its two factors of $f$ bracket the evolution between those times. Moving them through that interval conjugates its Hamiltonian by $f$ but leaves every other coupling operator there unchanged, since $fff=f$. Thus one can remove the marked pair and evaluate the preceding order with the Hamiltonian switched only on $(v,u)$.

To state the step, let $H$ denote the bare Hamiltonian along the thermal interval, initially $H=H_Q$. Write $H^{uv}$ for the same history with $H$ replaced by $fHf$ on $(v,u)$, and $\Pi_H=\mathcal T_\tau\exp[-\int_0^\beta H(\tau)\,d\tau]$ for its bare propagator. Here $W_{2m}[H]$ is the order-$g^{2m}$ propagator term of Eq.~\eqref{eq:app_rhs_series} with the coupling operators evolved along that history. Restoring its bare propagator on each side gives
\begin{align}
 \Pi_H W_{2m+2}[H]
 &=\frac{1}{m+1}\int_0^\beta du\int_0^u dv\,K(u-v)\notag\\
 &\quad\times\Pi_{H^{uv}} W_{2m}[H^{uv}],
 \label{eq:marked_dual_interval}\\
 W_0[H]&=\mathbb I .\notag
\end{align}
The divisor counts the choices of marked pair. At $m=0$ the switched interval gives precisely the ordered pair, because $\Pi^{-1}\Pi_{H_Q^{uv}}=\tilde f(u)\tilde f(v)$. Repeating the step switches overlapping intervals back to $H_Q$ wherever they overlap twice. Equation~\eqref{eq:marked_dual_interval} therefore evaluates the adjacent-order rule using only $K$, $H_Q$ and $\widetilde H_Q$. The construction below performs the waiting-time integrals by residues.

Take first a discrete oscillator spectrum, retaining both thermal exponentials so that $K(u)=g^2\sum_\mu c_\mu e^{-\gamma_\mu u}$ with $c_\mu>0$ and real rates of either sign. Let $\boldsymbol\ell$ count the open contractions of each rate and let $\ell=\sum_\mu\ell_\mu$. Multiply the spin basis in that occupation sector by $f^\ell$. In Eq.~\eqref{eq:aux_line_generator} this removes $f$ from every vertex, since $f^{\ell+1} f f^\ell=\mathbb I$. The open rates add during a waiting interval, whose Laplace transform is the explicit two-by-two matrix
\begin{align}
 H_\ell &= f^\ell H_Q f^\ell,\qquad
 P_{\boldsymbol\ell}(z)
 =\frac{(z+\boldsymbol\gamma\cdot\boldsymbol\ell)\mathbb I-H_\ell}
 {(z+\boldsymbol\gamma\cdot\boldsymbol\ell)^2-\omega_q^2/4}.
 \label{eq:dual_waiting_interval}
\end{align}
The denominator is independent of parity: reflection changes the spin axis but preserves its two energies.

For the contribution of $n$ pairs, follow the spin only as far as the $n$th coupling operator. Write $U_{r,\boldsymbol\ell}$ for the sum of the matrix products from the vacuum to $\boldsymbol\ell$ in $r$ steps, including the waiting intervals at both ends but omitting the common factor $g^r$. Start with $U_{0,\mathbf0}=P_{\mathbf0}$ and zero for all other occupations. A final step of type $\mu$ either opens or closes a contraction, so
\begin{align}
 U_{r+1,\boldsymbol\ell}
 =\sum_\mu\sqrt{c_\mu}\,\Big[
 &\sqrt{\ell_\mu}\,U_{r,\boldsymbol\ell-\mathbf e_\mu}
 \notag\\[-2pt]
 &+\sqrt{\ell_\mu+1}\,U_{r,\boldsymbol\ell+\mathbf e_\mu}
 \Big]P_{\boldsymbol\ell}.
 \label{eq:open_pair_recursion}
\end{align}
Here $\mathbf e_\mu$ increments one occupation; a term with a negative occupation is absent. The square roots are the raising and lowering matrix elements in Eq.~\eqref{eq:aux_line_generator}. In particular, closing one of several identical open contractions counts all possible partners.

The second half must return from the same $\boldsymbol\ell$ to the vacuum. Reversing its steps gives the adjoint of a first-half product evaluated at $\bar z$, because $P_{\boldsymbol\ell}(\bar z)^\dagger=P_{\boldsymbol\ell}(z)$. Both halves include the waiting interval at the cut; remove one copy when joining them. The complete return in $2n$ steps is therefore
\begin{align}
 U_{2n,\mathbf0}(z)=\sum_{\boldsymbol\ell}
 U_{n,\boldsymbol\ell}(z)\,P_{\boldsymbol\ell}(z)^{-1}\,
 U_{n,\boldsymbol\ell}(\bar z)^\dagger .
 \label{eq:dual_half_path_return}
\end{align}
Only $\ell=n,n-2,\ldots\ge0$ occur. For the quartet these half paths are explicit. With $P_\mu=P_{\mathbf e_\mu}$, Eq.~\eqref{eq:open_pair_recursion} gives
\begin{align}
 U_{2,\mathbf0}&=\sum_\mu c_\mu P_{\mathbf0}P_\mu P_{\mathbf0},
 \label{eq:dual_two_step_closed}\\
 U_{2,\mathbf e_\mu+\mathbf e_\nu}
 &=\sqrt{\frac{c_\mu c_\nu}{1+\delta_{\mu\nu}}}\,
 P_{\mathbf0}(P_\mu+P_\nu)P_{\mathbf e_\mu+\mathbf e_\nu}.
 \label{eq:dual_two_step_open}
\end{align}
Joining the vacuum halves gives the two separated pairs. Joining halves with two open contractions gives the crossed and nested pairs; during their common interval the rate is $\gamma_\mu+\gamma_\nu$. At the sextet cut one needs only the half paths ending with one or three contractions open.

Inverting the waiting-time transform in Eq.~\eqref{eq:dual_half_path_return} at fixed thermal rates gives the same $W_{2n}$ as Eq.~\eqref{eq:app_rhs_series}, now without the ordered-time integrals:
\begin{align}
 W_{2n}&=g^{2n}\Pi^{-1}\!
 \sum_{\lambda}\operatorname*{Res}_{z=\lambda}
       \big[e^{\beta z}U_{2n,\mathbf0}(z)\big],
 \label{eq:dual_moment_residues}\\
 W_2&=\Delta_2 ,\notag
\end{align}
where the sum is over the distinct poles of the return matrix. Their positions follow from Eq.~\eqref{eq:dual_waiting_interval}; coincident poles use the derivative rule of Eq.~\eqref{eq:word_residues}. Thus there are no ordered-time integrals or virtual spin labels left to sum. For a continuous bath each of the $n$ pairs still carries a spectral integral, and  a frequency quadrature evaluates the formula for its own kernel.

The time-ordering corrections then follow by the same factorial subtraction as in Appendix~\ref{app:gaussian_averaging}. For the quartet and sextet this gives
\begin{align}
 \Delta_4 &= W_4-\tfrac{1}{2!}\Delta_2^2 ,
 \label{eq:dual_quartet_correction}\\
 \Delta_6 &= W_6-\tfrac{1}{2!}(\Delta_2\Delta_4+\Delta_4\Delta_2)
                  -\tfrac{1}{3!}\Delta_2^3 .
 \label{eq:dual_sextet_correction}
\end{align}
The reflection evaluates the jointly ordered average; Eq.~\eqref{eq:recursive_influence_orders} selects the part belonging to the exponent. At finite coupling one may instead sum the vacuum block at a finite occupation cutoff, increase the cutoff using Eq.~\eqref{eq:aux_tier_tail}, and take the logarithm of the limiting weight after removing $\Pi$.

%% file: appendices/C_qubit_influence_exponent.tex
\section{The qubit influence exponent}
\label{section:the-qubit-influence-exponent}\label{app:qubit_ladder_derivation}\label{app:algebraic_closure_qubit}

Two sums enter the qubit calculation. The bath integrals fix the coefficients of the influence exponent, and once those are known its exponential and the logarithm of the spin weight need no further bath calculation. This appendix gives the pair-ordered coefficients and how each time-ordering correction adds to them, the Pauli algebra that exponentiates any exponent, the inverse map that reads the full responses from a computed spin, and the influence magnitude of the limiting spins.

\subsection{Responses in the energy basis}
\label{app:response_orders}
\paragraph{Pair-ordered responses.}
In the energy basis each level transition has a single imaginary-time frequency, $\tilde\sigma_\pm(\tau)=e^{\pm\omega_q\tau}\sigma_\pm$. Multiplying the two coupling operators of Eq.~\eqref{eq:spin_ladder_coupling} at $\tau>\tau'$ gives
\begin{align}
 \tilde f(\tau)\tilde f(\tau')
 &=\big[\cos^2\theta+\sin^2\theta\cosh\omega_q(\tau-\tau')\big]\mathbb I\notag\\
 &\quad+\sin^2\theta\sinh\omega_q(\tau-\tau')\,\sigma_z\notag\\
 &\quad+\cos\theta\,f_-\big(e^{\omega_q\tau'}-e^{\omega_q\tau}\big)\sigma_+\notag\\
 &\quad+\cos\theta\,f_+\big(e^{-\omega_q\tau}-e^{-\omega_q\tau'}\big)\sigma_- .
 \label{eq:qubit_ladder_pair_product}
\end{align}
The triangular integral of Eq.~\eqref{eq:Delta_def} is therefore
\begin{equation}
 \Delta_2=\delta_{\rm I}\,\mathbb I+\sin^2\theta\Sigma_z^{(2)}\sigma_z-\cos\theta\big(f_-\Sigma_+\sigma_++f_+\Sigma_-\sigma_-\big),
 \label{eq:ladder_influence_components}
\end{equation}
where $\delta_{\rm I}=\Tr\Delta_2/2$, the longitudinal response $\Sigma_z^{(2)}$ is that of Eq.~\eqref{eq:pair_longitudinal_kernel}, and the transition responses are
\begin{equation}
 \Sigma_\pm=\frac{1}{\omega_q}\Big[\big(1+e^{\pm\beta\omega_q}\big)\mathcal K(0)-2\mathcal K(\pm\omega_q)\Big],
 \label{eq:ladder_sideband_responses}
\end{equation}
with $\mathcal K$ the Laplace transform of Eq.~\eqref{eq:K_laplace}. Symmetrisation [Eq.~\eqref{eq:symmetrised_gap_element}] multiplies $\sigma_\pm$ by $e^{\mp\beta\omega_q/2}$, and the KMS relation of Eq.~\eqref{eq:KMS_Klaplace} gives $\Sigma_-=e^{-\beta\omega_q}\Sigma_+$. Both transition amplitudes of the symmetrised exponent therefore carry the same real response,
\begin{equation}
 \Sigma_\perp^{(2)}=e^{-\beta\omega_q/2}\Sigma_+=e^{\beta\omega_q/2}\Sigma_- ,
 \label{eq:ladder_symmetrised_response}
\end{equation}
which is Eq.~\eqref{eq:pair_transverse_kernel}. The symmetrised pair exponent then takes the form of Eq.~\eqref{eq:S_symmetrised_v3} with the pair-ordered responses.

\paragraph{Time-ordering corrections.}
The pair exponent is the first term of $\Delta=\Delta_2+\Delta_4+\Delta_6+\cdots$. Each later term follows from the ordered averages by the subtraction of Eq.~\eqref{eq:recursive_influence_orders} and collects the orderings in which correlated pairs interleave. The first of them, of order $g^4$, is built from commutators of the interleaved coupling operators [Eq.~\eqref{eq:two_pair_ordering_correction}], so it vanishes when the coupling commutes with $H_Q$. Appendix~\ref{app:ordered_gap_exponent} evaluates it and the next by residues [Eqs.~\eqref{eq:dual_quartet_correction} and~\eqref{eq:dual_sextet_correction}]. Every correction enters the responses exactly as the pair exponent does. In the energy basis each coupling operator of Eq.~\eqref{eq:spin_ladder_coupling} is a longitudinal part $\cos\theta\sigma_z$ plus two level transitions. A product of them whose transitions cancel is diagonal: without transitions it is a multiple of the identity, and with them it carries $\sin^2\theta$. A product with one net upward transition takes the longitudinal part from an odd number of its factors and so carries $\cos\theta\,f_-$. Each $\Delta_{2n}$ therefore has the form of Eq.~\eqref{eq:ladder_influence_components}, with its own longitudinal response $\Sigma_z^{(2n)}$ and transition responses $\Sigma_\pm^{(2n)}$. The detailed-balance relation of Eq.~\eqref{eq:Delta_detailed_balance} holds for the full exponent at every coupling, and therefore order by order. It gives $\Sigma_-^{(2n)}=e^{-\beta\omega_q}\Sigma_+^{(2n)}$, so symmetrisation again leaves a single real transverse response, $\Sigma_\perp^{(2n)}=e^{-\beta\omega_q/2}\Sigma_+^{(2n)}$. Adding the orders gives the full responses of Eqs.~\eqref{eq:full_longitudinal_channel} and~\eqref{eq:full_transverse_channel}. Summed in this way the corrections form a series in $g^2$. The main text needs every coupling, so it includes them all at once: the inverse map below returns the responses of the full ordered spin, which the closed histories of Appendix~\ref{app:qubit_ordering_bounds} supply at any coupling. In the coupling basis the same corrections are the cumulants of the penalty that the flips of the spin incur (Appendix~\ref{subsec:flips_time_ordering}).

\subsection{From the influence to the spin and back}
\label{app:inverse_spin}
\paragraph{Exponential and logarithm.}
Any symmetrised exponent can be written $S=S_0\mathbb I+M$ with traceless $M=\mathbf m_S\cdot\boldsymbol\sigma$. The Pauli product $(\mathbf u\cdot\boldsymbol\sigma)(\mathbf v\cdot\boldsymbol\sigma)=(\mathbf u\cdot\mathbf v)\mathbb I+i(\mathbf u\times\mathbf v)\cdot\boldsymbol\sigma$ gives $M^2=\chi^2\mathbb I$ with $\chi=|\mathbf m_S|$. Even powers of $M$ are therefore powers of $\chi^2$, odd powers are $\chi^{2j}M$, and
\begin{equation}
 e^{S}=e^{S_0}\Big[\cosh\chi\,\mathbb I+\frac{\sinh\chi}{\chi}\,M\Big],
 \label{eq:expDelta_closed_appalg}
\end{equation}
which gives the influence state of Eq.~\eqref{eq:expS_closed}. Restoring the Gibbs factors [Eq.~\eqref{eq:rhobar_symmetric}] gives the physical spin, and the logarithm is again elementary. A spin $\rho_Q=\tfrac12(\mathbb I+\mathbf r_Q\cdot\boldsymbol\sigma)$ has eigenvalues $(1\pm r_Q)/2$ along and against $\mathbf r_Q$, so the traceless part of the Hamiltonian of mean force is
\begin{equation}
 H_{\mathrm{MF}}-\tfrac12\Tr(H_{\mathrm{MF}})\,\mathbb I
 =-\frac{\operatorname{arctanh}r_Q}{\beta\,r_Q}\,\mathbf r_Q\cdot\boldsymbol\sigma .
 \label{eq:HMF_final_clean}
\end{equation}
The scalar part follows from $e^{-\beta H_{\mathrm{MF}}}=Z_Q\rho_Q$ and Eq.~\eqref{eq:ZQ_sym}. Neither step uses the eigenvectors of the full system and bath, and replacing the pair-ordered responses by the full ones changes the coefficients but not the algebra.

\paragraph{From the spin back to the responses.}
The inverse map removes the Gibbs factors. At $\phi=0$ write $\rho_Q=\tfrac12(\mathbb I+m_z\sigma_z+m_x\sigma_x)$. Conjugating by $\Pi^{-1/2}=e^{\beta\omega_q\sigma_z/4}$ gives, up to normalisation, the weight $X=x^0\mathbb I+\mathbf x\cdot\boldsymbol\sigma$ with $x^0=\cosh(\beta\omega_q/2)+m_z\sinh(\beta\omega_q/2)$ and $\mathbf x=(m_x,0,\sinh(\beta\omega_q/2)+m_z\cosh(\beta\omega_q/2))$. Its Bloch vector $\mathbf x/x^0$ is that of the influence state, so
\begin{equation}
 \tanh\chi=\frac{|\mathbf x|}{x^0},\qquad
 \mathbf m_S=\chi\,\frac{\mathbf x}{|\mathbf x|},
 \label{eq:common_channel_factor}
\end{equation}
whose $z$ and $x$ components are $\sin^2\theta\Sigma_z$ and $-\sin\theta\cos\theta\,\Sigma_\perp$ [Eq.~\eqref{eq:mS_decomposition}]. This is an identity for the full ordered spin. Applied to the spin computed from the closed histories of Appendix~\ref{subsection:from-the-bath-kernel-to-the-reduced-ground-state}, it yields the full responses with every time-ordering correction included and without an expansion of the logarithm in the coupling. Their difference from the pair-ordered responses of Eqs.~\eqref{eq:pair_longitudinal_kernel} and~\eqref{eq:pair_transverse_kernel} is the total time-ordering correction.

\subsection{Limits of the influence magnitude}
\label{app:influence_limits}
Since $X=\Pi^{-1/2}(2\rho_Q)\Pi^{-1/2}$ and $\det\Pi=1$, the weight has $\det X=(x^0)^2-|\mathbf x|^2=1-r_Q^2$. Equation~\eqref{eq:common_channel_factor} then gives the influence magnitude directly from the spin,
\begin{equation}
 \cosh\chi=\frac{x^0}{\sqrt{1-r_Q^2}}=\frac{\cosh(\beta\omega_q/2)+m_z\sinh(\beta\omega_q/2)}{\sqrt{1-r_Q^2}} .
 \label{eq:chi_from_spin}
\end{equation}
As $g\to\infty$ the spin approaches the projected state [Eq.~\eqref{eq:ca_limit_qubit}], whose Bloch vector is $-\tanh(\beta\omega_q\cos\theta/2)\,\hat{\mathbf f}$, so $m_z=-\cos\theta\tanh(\beta\omega_q\cos\theta/2)$ and $\sqrt{1-r_\parallel^2}=1/\cosh(\beta\omega_q\cos\theta/2)$. The ultrastrong value of the influence magnitude is therefore
\begin{align}
 \cosh\chi_\infty&=\cosh\frac{\beta\omega_q}{2}\cosh\frac{\beta\omega_q\cos\theta}{2}\notag\\
 &\quad-\cos\theta\sinh\frac{\beta\omega_q}{2}\sinh\frac{\beta\omega_q\cos\theta}{2} ,
 \label{eq:chi_inf}
\end{align}
so that $\chi_\infty$ tends to $\sin\theta\beta\omega_q/2$ in a hot bath, as in Appendix~\ref{app:hot_bath}. The leading correction at strong coupling, Eq.~\eqref{eq:odd_spin_tail}, adds $\delta\mathbf m=(\cos\theta,0,-\sin\theta)\,v/(2\lambda_0g^2)$, which is perpendicular to $\hat{\mathbf f}$. The radius therefore changes only at second order and only $x^0$ moves in Eq.~\eqref{eq:chi_from_spin}, so $\sinh\chi_\infty\,\delta\chi=\cosh(\beta\omega_q\cos\theta/2)\sinh(\beta\omega_q/2)\,\delta m_z$ with $\delta m_z=-\omega_q\sin^2\theta/(4\lambda_0g^2)$. This is Eq.~\eqref{eq:single_visit_tail}.

As the bath cools at fixed $g>0$ the spin approaches the reduced ground state of Eq.~\eqref{eq:cold_spin_from_free_energy}, which stays mixed, while $x^0=e^{\beta\omega_q/2}(1+m_z)/2+O(e^{-\beta\omega_q/2})$ grows. Since $\chi=\ln(2\cosh\chi)+O(e^{-2\chi})$, Eq.~\eqref{eq:chi_from_spin} gives Eq.~\eqref{eq:cold_expansion}, with $m_z$ and $r_Q$ those of the reduced ground state. For $0<|\cos\theta|<1$, where $\cos\theta\sinh(\beta\omega_q\cos\theta/2)=|\cos\theta|\sinh(\beta\omega_q|\cos\theta|/2)$, the same expansion of Eq.~\eqref{eq:chi_inf} gives
\begin{equation}
 \chi_\infty=\frac{(1+|\cos\theta|)\beta\omega_q}{2}+\ln\frac{1-|\cos\theta|}{2}+o(1) ,
 \label{eq:chi_inf_cold}
\end{equation}
while $\chi_\infty=\beta\omega_q/2$ exactly for $\cos\theta=0$. Both offsets stay finite, so the ratio of Eq.~\eqref{eq:cold_expansion} to $\chi_\infty$ tends to $1/(1+|\cos\theta|)$, which is Eq.~\eqref{eq:cold_ratio}.

%% file: appendices/D_spin_histories.tex
\section{Spin histories in the coupling basis}
\label{section:spin-histories-in-the-coupling-basis}\label{app:qubit_ordering_bounds}

The exact spin can be computed directly in the eigenbasis of the coupling. At $\phi=0$, $f=\sin\theta\sigma_x+\cos\theta\sigma_z$ and the bare Hamiltonian is $H_Q=hf-v\,\sigma_{\rm flip}$, with $h=\omega_q\cos\theta/2$, $v=\omega_q\sin\theta/2$ and $\sigma_{\rm flip}=\cos\theta\sigma_x-\sin\theta\sigma_z$. The spin components in the coupling plane are $m_f=\Tr(\rho_Qf)=\sin\theta\,m_x+\cos\theta\,m_z$ and $m_{\rm flip}=\Tr(\rho_Q\sigma_{\rm flip})=\cos\theta\,m_x-\sin\theta\,m_z$. The phases of the eigenstates of $f$ are chosen so that $\sigma_{\rm flip}$ has unit off-diagonal elements.

Let $Z_d=\Tr_Xe^{-\beta(H_X+gB)}=\Tr_Xe^{-\beta(H_X-gB)}$ be the partition function of the bath displaced by either coupling sector, and divide the physical spin weight by it. Completing the square gives $Z_d=Z_X e^{\beta g^2\lambda_0}$, so by Eq.~\eqref{eq:intro_hmf_def}
\begin{equation}
 T_g=\frac{\bar\rho_Q}{Z_d}=e^{-\beta g^2\lambda_0}e^{-\beta H_{\mathrm{MF}}} .
 \label{eq:displaced_spin_weights}
\end{equation}
Expanding $T_g$ in the spin-flip term of $H_Q$ organises the imaginary-time histories by their flips, as for the Kondo problem~\cite{Anderson19706f4c68}. A history $q(\tau)=\pm1$ records the coupling sector. It carries a factor $v$ for each flip and $e^{-h\int_0^\beta q\,d\tau}$ from the sector energies. After division by $Z_d$, the oscillator covariance gives it the Gaussian weight $e^{-g^2P[q]}$, with
\begin{equation}
 P[q]=\tfrac14\iint_0^\beta K_0(\tau-\tau')\big[q(\tau)-q(\tau')\big]^2\,d\tau\,d\tau' .
 \label{eq:compact_penalty}
\end{equation}
Only pairs of times in opposite sectors contribute, so $P=2\int_{q=+}\int_{q=-}K_0$. The kernel of Eq.~\eqref{eq:K_explicit_cosh} is positive, so every penalty is nonnegative and every weight in this basis is positive. Histories without flips give exactly $e^{-\beta H_\parallel}$. A single visit of duration $u$ to the opposite sector costs
\begin{equation}
 p(u)=4\lambda_0u-2\int_0^u\!\!\int_0^uK_0(t-t')\,dt\,dt' ,
 \label{eq:short_visit_cost}
\end{equation}
since each time inside the visit pairs with the whole interval to give $2\lambda_0$ [Eq.~\eqref{eq:int_K_2lambda}], less the pairs that stay inside. By thermal periodicity $p(\beta-u)=p(u)$. Since the kernel is positive, $p''(u)=-4K_0(u)<0$, so $p$ is concave, vanishes at $u=0$ and $u=\beta$, and is largest at $u=\beta/2$. With the kernel of Eq.~\eqref{eq:K_explicit_cosh} the double integral at $u=\beta/2$ is elementary and gives Eq.~\eqref{eq:midpoint_cost}.

Closed histories give the trace. After $2n$ flips at $0<\tau_1<\cdots<\tau_{2n}<\beta$, a history has spent the set $U=(\tau_1,\tau_2)\cup\cdots\cup(\tau_{2n-1},\tau_{2n})$, of total duration $|U|$, in the sector opposite to its start. Summing over the two starting sectors,
\begin{align}
 \Tr T_g={}&2\sum_{n\ge0}v^{2n}\int_{0<\tau_1<\cdots<\tau_{2n}<\beta}d^{2n}\tau\notag\\
 &\times\cosh\!\big[h(\beta-2|U|)\big]\,e^{-g^2P[U]},
 \label{eq:closed_flip_kernel_trace}
\end{align}
where $P[U]=2\int_U\int_{U^c}K_0$ and $U^c$ is the rest of the interval. The term without flips is $\Tr e^{-\beta H_\parallel}=2\cosh\beta h$, and histories with an odd number of flips give the off-diagonal elements of $T_g$ in the same way.

\subsection{Free energy and the reduced ground state}
\label{subsection:from-the-bath-kernel-to-the-reduced-ground-state}

The free energy relative to the displaced bath and its derivatives are
\begin{align}
 \mathcal F_\beta(h,v)&=-\beta^{-1}\log\Tr T_g ,\label{eq:closed_flip_free_energy}\\
 m_f&=\partial_h\mathcal F_\beta,\qquad m_{\rm flip}=-\partial_v\mathcal F_\beta .\label{eq:closed_flip_field_derivatives}
\end{align}
By cyclicity of the trace the two fields multiply $f$ and $-\sigma_{\rm flip}$, and neither enters $Z_d$. Varying them independently at fixed coupling axis and bath, then setting them to their physical values, gives the spin in the coupling plane. Rotating back to the energy basis and removing the Gibbs factors [Eq.~\eqref{eq:common_channel_factor}] gives the full responses $\Sigma_z$ and $\Sigma_\perp$. A single function of two fields thus contains the whole reduced state.

Now cool the bath at fixed spectrum and coupling. The limit $\mathcal F_\infty$ is the coupled ground energy less the ground energy of $H_X+gB$, whenever this excess exists. The finite-temperature free energies are concave in the two fields, so their slopes converge wherever $\mathcal F_\infty$ is differentiable, and there they give the reduced ground state,
\begin{equation}
 \rho_Q^{(0)}=\tfrac12\Big[\mathbb I+(\partial_h\mathcal F_\infty)\,f-(\partial_v\mathcal F_\infty)\,\sigma_{\rm flip}\Big].
 \label{eq:cold_spin_from_free_energy}
\end{equation}
At a cusp, as in a localised phase at zero bias, a branch must be specified, and the zero-bias thermal mixture need not select one. Convergence of the flip sum at each finite $\beta$ is not a uniform bound as $\beta\to\infty$, and Appendix~\ref{app:numerics} describes how the cold limit is taken in practice.

\subsection{Convergence, purity and the ultrastrong limit}
\label{subsec:history_bounds}

\paragraph{Convergence.} The ordered expansion converges at every coupling. Thermal symmetrisation replaces each coupling operator by $\tilde f(\tau-\beta/2)$, whose norm is at most $e^{\beta\omega_q/2}$ since $\|f\|=1$, and the oscillator covariance is nonnegative. On the full time cube each pairing integrates to the same power of the integrated covariance, and the Dyson factorial leaves $1/(2^nn!)$. The term of the symmetrised propagator with $n$ covariance factors is therefore bounded by $x^n/n!$, where
\begin{equation}
 x=\tfrac12e^{\beta\omega_q}\iint_0^\beta K(\tau-\tau')\,d\tau\,d\tau'=e^{\beta\omega_q}\beta g^2\lambda_0 .
 \label{eq:weak_bound_parameter}
\end{equation}

\paragraph{The purity bound.} For Hermitian $A$ and $B$ the Golden--Thompson inequality reads $\Tr e^{A+B}\le\Tr(e^Ae^B)$. It also bounds the visible-outcome probabilities of a quantum Boltzmann machine when the readout does not commute with the Hamiltonian~\cite{Amin20188c996e}, and here it controls the spectrum of the spin weight. With $A=-\beta(H_{\rm tot}-H_Q)$ and $B=-\beta H_Q$, tracing the bath first gives $\Tr T_g\le2\cosh(\beta\omega_q/2)$, because both coupling sectors have the displaced partition function $Z_d$. A lower bound that separates the two eigenvalues follows for any traceless Hermitian spin matrix $J$,
\begin{equation}
 \Tr(T_ge^J)\ \ge\ Z_d^{-1}\Tr e^{-\beta H_{\rm tot}+J}\ \ge\ 2 .
 \label{eq:displaced_trace_lower_bound}
\end{equation}
The first inequality is Golden--Thompson with $A=-\beta H_{\rm tot}$ and $B=J$. For the second, the Gibbs variational principle bounds $\log\Tr e^A$ below by $\Tr(\rho A)-\Tr(\rho\log\rho)$ for any state $\rho$. The Gibbs state of $H_{\rm tot}-H_Q$ has spin marginal $\mathbb I/2$ and zero expectation of $J-\beta H_Q$, so its trial value is $\log(2Z_d)$. Choosing $e^J=\sqrt{\det T_g}\,T_g^{-1}$, whose determinant is one, turns the left side into $2\sqrt{\det T_g}$, so $\det T_g\ge1$. Since $r_Q^2=1-4\det T_g/(\Tr T_g)^2$, the two bounds give Eq.~\eqref{eq:purity_bound}, or equivalently $\Tr T_g/(2\sqrt{\det T_g})\le\cosh(\beta\omega_q/2)$. Each eigenvalue of $T_g$ lies between $e^{-\beta\omega_q/2}$ and $e^{\beta\omega_q/2}$. In particular $m_z\ge-r_0$, so $x_z=\cosh(\beta\omega_q/2)(m_z+r_0)\ge0$ in Eq.~\eqref{eq:common_channel_factor}. The influence therefore opposes the bare spin along the energy axis. The argument may first be made for a regulated bath and then passed to the limit of the normalised spin weights.

\paragraph{Flip suppression.} With $j\ge1$ flips a history has $p$ positive and $m$ negative intervals, $p+m=j+1$. Let $k_\beta=K_0(\beta/2)>0$ be the minimum of the kernel. If the total time in the positive sector is $u$, the penalty is at least $2k_\beta u(\beta-u)$. At fixed $u$ the simplex volumes give the time density
\begin{equation}
 \frac{u^{p-1}(\beta-u)^{m-1}}{(p-1)!\,(m-1)!}\le\frac{\beta^{j-1}}{(j-1)!},
 \label{eq:flip_simplex_density}
\end{equation}
and the integral of $e^{-2g^2k_\beta u(\beta-u)}$ over $u$ is at most $2/(\beta g^2k_\beta)$. For fixed $j$ and final sector there is one alternating sequence, with spin factors at most $v^je^{\beta|h|}$. Summing over $j$,
\begin{equation}
 \big\|T_g-e^{-\beta H_\parallel}\big\|\le E_g,\qquad
 E_g=\frac{2v\,e^{\beta(|h|+v)}}{\beta g^2k_\beta} .
 \label{eq:dual_spin_distance}
\end{equation}
Since $e^{-\beta H_\parallel}\ge e^{-\beta\omega_q/2}\mathbb I$ as well, this gives $T_g\le(1+e^{\beta\omega_q/2}E_g)\,e^{-\beta H_\parallel}$ and the reverse inequality. Conjugating by $\Pi^{-1/2}$ and taking logarithms, which preserves operator order, the symmetrised exponents obey, up to scalars,
\begin{align}
 \big\|S-S_\parallel\big\|&\le\log\big(1+e^{\beta\omega_q/2}E_g\big),\notag\\
 S_\parallel&=\log\big(\Pi^{-1/2}e^{-\beta H_\parallel}\Pi^{-1/2}\big),
 \label{eq:strong_transverse_bound}
\end{align}
at every $g>0$. The projected state has influence magnitude $\chi_\infty$ [Eq.~\eqref{eq:chi_inf}], so $\chi\to\chi_\infty$ at fixed temperature. The pair exponent grows as $g^2$, and it is the time-ordering corrections that cancel this growth. The explicit $k_\beta$ records why the estimate is not uniform as the temperature falls.

\paragraph{Leading correction.} To find the leading correction keep the short visits. Near either end of the interval $e^{-g^2p(u)}$ integrates to $1/(4\lambda_0g^2)$ at leading order, since $p(u)\simeq4\lambda_0u$ there for a bounded kernel. A single flip may sit near either end, giving the off-diagonal weight $v\Tr e^{-\beta H_\parallel}/(4\lambda_0g^2)$. Two flips return the spin to its starting sector, with the short visit anywhere in the interval, giving $\beta v^2e^{-\beta H_\parallel}/(4\lambda_0g^2)$ on the diagonal. This is a common multiple of the unperturbed weights, which normalisation removes. Three or more flips contribute at order $g^{-4}$, because the simplex density then contains a factor $u(\beta-u)$. Thus
\begin{equation}
 \rho_Q=\rho_\parallel+\frac{v}{4\lambda_0g^2}\,\sigma_{\rm flip}+O(g^{-4}).
 \label{eq:odd_spin_tail}
\end{equation}
The leading correction is odd under reflection by $f$, so $(\rho_Q+f\rho_Qf)/2$ reaches $\rho_\parallel$ at order $g^{-4}$. For a mixed coupling it changes $m_z$ at first order and $r_Q$ only at second, and Eq.~\eqref{eq:ergotropy_qubit} gives the approach to the ultrastrong work,
\begin{equation}
 \mathcal W_\infty-\mathcal W=\frac{\omega_q\sin\theta\,v}{4\lambda_0g^2}+O(g^{-4}),
 \label{eq:ordered_work_tail}
\end{equation}
a deficit fixed by the spin-flip amplitude and the reorganisation energy alone.

\subsection{Flips and the time-ordering corrections}
\label{subsec:flips_time_ordering}

For a fixed history the two ends of a contraction have the same sign unless they enclose an odd number of flips [Eq.~\eqref{eq:pair_sandwich}]. Using $q^2=1$, write $q(\tau)q(\tau')=1-[q(\tau)-q(\tau')]^2/2$. The integral of the first term follows from Eq.~\eqref{eq:int_K_2lambda}, and the second is precisely the penalty in Eq.~\eqref{eq:compact_penalty}. Thus
\begin{align}
 A[q]&=\int_0^\beta\!d\tau\int_0^\tau\!d\tau'\,K_0(\tau-\tau')\,q(\tau)q(\tau')\notag\\
 &=\beta\lambda_0-P[q] .
 \label{eq:aligned_pairs}
\end{align}

The order of multiplication enters when the histories are summed. For each pair of end sectors sum the bare weights $v^j e^{-h\int q\,d\tau}$ times the quantity being averaged, integrating over the $j$ ordered flip times. Multiply the resulting matrix on the left by $\Pi^{-1}$ to obtain $\langle\,\cdot\,\rangle_0$, so $\langle1\rangle_0=\mathbb I$. Then $T_g=\Pi\langle e^{-g^2P}\rangle_0$ and $W_{2n}=g^{2n}\langle A^n\rangle_0/n!$. Taking the logarithm gives Eq.~\eqref{eq:penalty_cumulants}.

To see what is meant by an ordered cumulant, expand $\log\langle e^{tP}\rangle_0$ at $t=0$. Its $n$th derivative there is
\begin{align}
 &\sum_{k=1}^n\frac{(-1)^{k-1}}k
 \sum_{\substack{j_1+\cdots+j_k=n\\ j_i\ge1}}
 \frac{n!\,\langle P^{j_1}\rangle_0\cdots\langle P^{j_k}\rangle_0}
 {j_1!\cdots j_k!} .
 \label{eq:ordered_penalty_definition}
\end{align}
The products retain their displayed order, exactly as in Eq.~\eqref{eq:recursive_influence_orders}. In particular the third cumulant contains both $\langle P^2\rangle_0\langle P\rangle_0$ and $\langle P\rangle_0\langle P^2\rangle_0$. The first two orders give Eq.~\eqref{eq:pair_quartet_from_flips}. If $[H_Q,f]=0$, no history flips, $P$ vanishes identically and only the scalar displacement survives.

%% file: appendices/E_hot_bath_limit.tex
\section{The hot-bath limit}
\label{section:the-hot-bath-limit}\label{app:hot_bath}

Let the thermal interval be short compared with the spin period and with every bath period, $\beta\omega_q\to0$ and $\beta\omega_{\max}\to0$, while $y^2=\beta\lambda=g^2\beta\lambda_0$ is held fixed. Equation~\eqref{eq:K_explicit_cosh} then gives $K_0(u)\to2\lambda_0/\beta$ uniformly on the interval, and the cost of a single visit [Eq.~\eqref{eq:short_visit_cost}] becomes $g^2p(\beta t)\to4y^2t(1-t)$. In the trace of Eq.~\eqref{eq:closed_flip_kernel_trace} each further pair of flips carries $(\beta v)^2=O(\beta^2\omega_q^2)$, so at leading order only histories with at most two flips survive. With the two-flip measure $(\beta-u)\,du$ for a visit of duration $u$,
\begin{equation}
 \Tr T_g=2+\beta^2h^2+\beta^2v^2\,\bar w(y)+O(\beta^4\omega_q^4),
 \label{eq:thermal_flip_average}
\end{equation}
with $\bar w$ the fraction of Eq.~\eqref{eq:hot_chi_profile}. The field derivatives of Eq.~\eqref{eq:closed_flip_field_derivatives} then give the spin,
\begin{equation}
 \big(m_f,\,m_{\rm flip}\big)=\frac{\beta\omega_q}{2}\big({-\cos\theta},\;\sin\theta\,\bar w(y)\big)+o(\beta\omega_q).
 \label{eq:hot_flip_components}
\end{equation}
The bare spin has $\bar w=1$ and the projected spin $\bar w=0$. In between $m_f$ stays fixed, so the hot path is the straight chord from $\rho_0$ to $\rho_\parallel$, perpendicular to the coupling axis. Every Bloch vector on it is $O(\beta\omega_q)$, so the influence magnitude reduces to the Euclidean distance from $\rho_0$, $\chi\to \tfrac12\beta\omega_q\sin\theta\,(1-\bar w)$ and $\chi_\infty\to \tfrac12\beta\omega_q\sin\theta$, which is Eq.~\eqref{eq:hot_chi_profile}. Since $\bar w$ falls monotonically from one to zero, the crossover coupling of Eq.~\eqref{eq:gstar} obeys $\beta\lambda_0g_\star^2\to y_\star^2$ with $\bar w(y_\star)=\tfrac12$.

Only the cost of the visit uses the flat kernel. Counting flips needs only $\beta\omega_q\ll1$, and for any bath the two-flip term of Eq.~\eqref{eq:thermal_flip_average} is $2v^2\int_0^\beta(\beta-u)\,e^{-g^2p(u)}\,du$. Since $p(\beta-u)=p(u)$ this is $\beta^2v^2\bar w$ with $\bar w=\beta^{-1}\int_0^\beta e^{-g^2p(u)}\,du$, so Eq.~\eqref{eq:hot_flip_components} and $\chi/\chi_\infty\to1-\bar w$ hold for a hot spin even when the bath has quantum modes. The crossover then fixes the largest cost within narrow limits. With $x=g^2p(\beta/2)$, no visit costs more than $x$, so $\bar w\ge e^{-x}$, and the concave cost lies above its chord to the midpoint, so $\bar w\le(1-e^{-x})/x$. At $\bar w=\tfrac12$ these give $\ln2\le g_\star^2p(\beta/2)\le1.594$.

Rotating to the energy basis, $m_z=\cos\theta\,m_f-\sin\theta\,m_{\rm flip}=-(\cos^2\theta+\sin^2\theta\bar w)\beta\omega_q/2$ and $m_\perp=-m_x=\tfrac12\beta\omega_q\sin\theta\cos\theta\,(1-\bar w)$. For $0<\theta<\pi/2$ the fractions of the total change in radius, polar angle and work [Eq.~\eqref{eq:ergotropy_qubit}] follow profiles that rise from zero to one,
\begin{align}
 \frac{r_0-r_Q}{r_0-r_\parallel}&\to P_r(y),\quad
 \frac{\pi-\varphi_Q}{\theta}\to P_\varphi(y),\notag\\
 \frac{\mathcal W}{\mathcal W_\infty}&\to P_{\mathcal W}(y).\notag
\end{align}
Explicitly,
\begin{align}
 P_r(y)&=\frac{1-\sqrt{\cos^2\theta+\sin^2\theta\,\bar w^2}}{1-\cos\theta},\label{eq:hot_radius_profile}\\
 P_\varphi(y)&=\frac1\theta\arctan\frac{\sin\theta\cos\theta\,(1-\bar w)}{\cos^2\theta+\sin^2\theta\,\bar w},\label{eq:hot_tilt_profile}\\
 P_{\mathcal W}(y)&=\frac{\sqrt{\cos^2\theta+\sin^2\theta\,\bar w^2}
 -\cos^2\theta-\sin^2\theta\,\bar w}{\cos\theta\,(1-\cos\theta)} .\label{eq:hot_ergotropy_profile}
\end{align}
Each depends on $g$ and $\beta$ only through $y=\sqrt{\beta\lambda}$. Differentiation at fixed $\beta$ acts on the bath weight, and on bounded intervals of $y$ the same flip expansion gives the susceptibilities. In the scaled variables of Fig.~\ref{fig:ergotropy}(d)--(f), for example, $-g_\star\partial_gr_Q/(r_0-r_\parallel)\to y_\star P_r'(y_\star g/g_\star)$. The work susceptibility $\partial_g\mathcal W\to\mathcal W_\infty\sqrt{\beta\lambda_0}\,P_{\mathcal W}'(y)$ is largest at the maximum $y_{\mathcal W}$ of $P_{\mathcal W}'$, which gives Eq.~\eqref{eq:work_optimal_coupling}. At fixed coupling $\mathcal W/\mathcal W_\infty\to P_{\mathcal W}(g\sqrt{\beta\lambda_0})$, which increases as the bath cools.

%% file: appendices/F_numerical_methods.tex
\section{Numerical methods}
\label{section:numerical-methods}\label{app:numerics}

\subsection{Finite-temperature spin and susceptibilities}
\label{app:finite_numerics}
\paragraph{Bath.} We use units with $\omega_q=\hbar=k_B=1$. The finite-temperature results use the band-limited Ohmic density of Eq.~\eqref{eq:J_ohmic} with $\omega_c=5$ and $\omega_{\max}=2$, at coupling angle $\theta=\pi/4$ and azimuth $\phi=0$. Its reorganisation energy at unit coupling is $\lambda_0=(\omega_c/\pi)(1-e^{-\omega_{\max}/\omega_c})$. The kernel $K_0$ of Eq.~\eqref{eq:K_explicit_cosh} is evaluated by Gauss--Legendre quadrature over the band with $64$ nodes and tabulated on a uniform grid of $2049$ points on $[0,\beta]$, or $4097$ for the curves at fixed temperature, together with its double primitive. The penalty of any history [Eq.~\eqref{eq:compact_penalty}] then follows from second differences of the double primitive at the flip times.

\paragraph{Spin histories.} The spin weight $T_g$ [Eq.~\eqref{eq:displaced_spin_weights}] is expanded in the number $j$ of flips, up to $j=14$ for the map of Fig.~\ref{fig:thermal_geometry}(a) and $j=16$ for the curves at fixed temperature. The $j$-flip term is $(\beta v)^j/j!$ times the average, over ordered flip times, of the sector-energy factor and the bath weight $e^{-g^2P}$. The averages use randomised quasi-Monte Carlo~\cite{Owen199832bcd4,Roy2023d6b1b1}, with four independent scrambled Sobol nets~\cite{Sobol1967344808} of between $2^{10}$ and $2^{13}$ points per flip number. The $g=0$ weight is added exactly and only $e^{-g^2P}-1$ is sampled. Histories with an odd number of flips give the off-diagonal entries of $T_g$, and the normalised weight gives $m_f$ and $m_{\rm flip}$ directly. The same histories give the susceptibilities, since $\partial_g$ acts only on the bath weight, $\partial_ge^{-g^2P}=-2gPe^{-g^2P}$. Because $P\ge0$, the omitted flip orders are bounded uniformly in $g$ after order $j$ by $e^{\beta|h|}\sum_{k>j}(\beta v)^k/k!$ in each matrix element of $T_g$. The map covers $\beta\omega_q\in[0.5,4]$ in $36$ steps and $g\in[0,3]$ in $61$, and the curves at $\beta\omega_q=0.5,1,2,3,4$ use dense coupling grids joined to the map beyond their range.

\paragraph{Checks.} At $g=0$ the bare spin is reproduced to rounding, and $r_Q^2-r_0^2$ never exceeds rounding error, in agreement with Eq.~\eqref{eq:purity_bound}. The flip tail is below $3\times10^{-9}$. A single oscillator mode of frequency $1.3$ and coupling $0.65$, treated by the same code, agrees with exact diagonalisation to within $10^{-4}$ in each spin component. Independent nets, $48$ or $80$ spectral nodes and a coarser kernel grid change the spin components, angles and their derivatives by less than $4\times10^{-4}$.

\paragraph{Derived quantities.} The influence magnitude follows from Eq.~\eqref{eq:common_channel_factor}, and its ultrastrong value from Eq.~\eqref{eq:chi_inf}. The crossover coupling is located by linear interpolation of $\chi/\chi_\infty=\tfrac12$, and $g_{\mathcal W}$ by a parabola through the largest values of $\partial_g\mathcal W$. The fraction $\bar w$ is evaluated by Gauss--Legendre quadrature with $400$ nodes, and $y_\star$ and $y_{\mathcal W}$ follow by root finding and maximisation. The pair exponent in Fig.~\ref{fig:thermal_geometry} uses the pair-ordered responses with $160$ spectral nodes.

\paragraph{Coupling-plane map.} Figure~\ref{fig:thermal_geometry}(c) uses the same history sum with the finer kernel table. Curves of constant temperature, at $\beta\omega_q=0.25,0.5,\ldots,4$, run to the coupling $24y_\star/\sqrt{\beta\lambda_0}$, where $\chi/\chi_\infty$ exceeds $0.998$, and are closed by the projected state. Curves of constant coupling use $80$ temperatures in $(0,4]$. Two independent nets agree to $1.3\times10^{-4}$, the tabulated spin is reproduced to $2.3\times10^{-4}$ at shared points, and the crossover couplings agree with those of panel (a) to within $3\times10^{-4}$ in relative terms.

\subsection{Crossover and asymptotic comparisons}
\label{app:crossover_numerics}
\paragraph{Cold bath.} The curves of constant coupling of Fig.~\ref{fig:thermal_geometry}(c) are continued to $\beta\omega_q=16$ for Fig.~\ref{fig:regimes}(b) and Sec.~\ref{subsec:crossover}, in steps of $0.5$, with up to $36$ flips. In a cold bath the sector-energy factor varies between histories by up to $e^{\beta\cos\theta}$ and dominates the variance of uniform sampling, so each flip order is sampled with it built in. For a given number of flips and starting sector, the total time spent in that sector is drawn by inverse transform from its exact density, sector energies included, and the intervals divide this time and the remainder uniformly. The bare weight of every order is then exact, and only the bath factor $e^{-g^2P}\le1$ is averaged. Four independent nets of $2^{13}$ to $2^{15}$ points per flip number are used, or sixteen nets of twice the size for $\beta\omega_q\ge12$, where the most strongly coupled spin is nearly pure. The summed bare weights reproduce $e^{-\beta H_Q}$ to $5\times10^{-13}$, the curves of Fig.~\ref{fig:thermal_geometry}(c) are reproduced to $4\times10^{-5}$ at $\beta\omega_q=3$, $3.5$ and $4$, $r_Q^2-r_0^2$ stays negative, and the standard error of $\chi/\chi_\infty$ across the nets is below $10^{-3}$.

\paragraph{The two ends.} The single-flip coefficient of Eq.~\eqref{eq:single_visit_tail} is compared with the curves of constant temperature by fitting $g^2(\chi_\infty-\chi)=C_1+b\,g^{-2}$ over $3\le g/g_\star\le12$, which recovers $C_1$ to within $0.11\%$ for $\beta\omega_q\le3$ and $0.7\%$ at $\beta\omega_q=4$. The next coefficient in Fig.~\ref{fig:regimes}(a) comes from fitting $g^4(\chi_\infty-\chi)-C_1g^2=b_2+b_3g^{-2}$ over $2\le g/g_\star\le8$ with $C_1$ fixed. Other windows change $b_2$ by up to $6\%$, and it lies within $4\%$ of its hot-bath value, $\chi_\infty/[4(\beta\lambda_0)^2]$. The running coupling of Fig.~\ref{fig:regimes}(b) evaluates Eq.~\eqref{eq:midpoint_cost} on the spectral nodes of the kernel. The cold-spin line uses the reduced ground state at second order in the flip amplitude, with the bath summed exactly. In the coupling basis its upper-sector population is $v^2\int_0^\infty t\,\mu(t)\,dt$ and its coherence $v\int_0^\infty\mu(t)\,dt$, with $\mu(t)=e^{-\omega_q t\cos\theta-g^2p_\infty(t)}$ and $p_\infty$ the zero-temperature limit of the visit cost of Eq.~\eqref{eq:short_visit_cost}. At $g=1.5$, $2$ and $3$ its direction agrees with that of the exact spin at $\beta\omega_q=16$ to within $0.05^\circ$, and the purity of the exact spin approaches it from below as the bath cools.

\paragraph{Truncated exponents.} The quartet and sextet truncations of Figs.~\ref{fig:thermal_geometry} and~\ref{fig:regimes} use the $g^4$ and $g^6$ coefficients of $\Delta=\log W$. The kernel of Eq.~\eqref{eq:K_explicit_cosh} is written as a sum of exponentials, with $10$ Gauss--Legendre nodes over the band and both thermal rates, so that each power of $g^2$ in $W$ is a sum over walks in the occupations of auxiliary modes. The ordered time integrals then become a contour integral of the resolvent of these walks, evaluated by the trapezoidal rule with $192$ points on a circle~\cite{Trefethen2014ebb2e5}. The contour sum cancels terms of order $e^{\beta R}$, with $R$ its radius, so it is carried in extended precision, and the logarithm is expanded order by order without reordering the matrix products. For a single oscillator mode the $g^4$ to $g^8$ coefficients agree with the Gibbs trace in a truncated Fock space to $10^{-10}$ at every temperature, and the $g^2$ coefficient reproduces the pair-ordered responses to $6\times10^{-10}$. Fourteen nodes or $320$ contour points change the truncated vectors by less than $10^{-7}$ of their size.

\paragraph{Broadband bath.} Figure~\ref{fig:ergotropy}(c) also uses $J(\omega)=\omega e^{-\omega/\omega_c}$ with $\omega_c=20$ and $\omega_{\max}=200$, for which $\lambda_0=(\omega_c/\pi)(1-e^{-10})$. The band is integrated by Gauss--Legendre quadrature with $16$ nodes on each of $24$ geometric panels between $10^{-2}$ and $\omega_{\max}$ and on the interval below them, and the double primitive of the kernel is evaluated in closed form on $2^{16}+1$ points. Flip orders up to $j=7$, $9$, $12$ and $16$ at $\beta\omega_q=0.5$, $1$, $2$ and $4$ leave a flip tail below $10^{-10}$, and the averages use four Sobol nets of $2^{13}$ to $2^{15}$ points per flip number on $81$ couplings in $[0,2]$. The crossover couplings of the four nets agree to within $4\times10^{-5}$, and $r_Q^2-r_0^2$ again never exceeds rounding error. The same code reproduces the narrowband ratio $\chi/\chi_\infty$ to $7\times10^{-6}$ and exact diagonalisation of a single mode to $2.5\times10^{-5}$, and its midpoint cost matches Eq.~\eqref{eq:midpoint_cost} to $4\times10^{-13}$. The hot-spin crossover solves $\bar w=\tfrac12$ with the visit cost $p(u)$ of Eq.~\eqref{eq:short_visit_cost}, and two independent evaluations of it agree to $3\times10^{-11}$.

\subsection{Ground-state benchmarks}
\label{app:ground_numerics} Figure~\ref{fig:ground_state} uses the conventions of Refs.~\cite{bullaQuantumPhaseTransitionSubohmic2003,winterQuantumPhaseTransitionSubohmic2009}: tunnelling $-(\omega_q/2)\tau_x$, coupling through $\tau_z$, and spectral density $J(\omega)=2\pi\alpha\,\omega$ for the Ohmic bath or $2\pi\alpha\,\omega_c^{4/5}\omega^{1/5}$ for the sub-Ohmic bath, for $0<\omega<\omega_c$, in units with $\omega_c=1$. This is $\theta=\pi/2$ with $\omega_q$ the tunnelling splitting, and the unbiased symmetric state has $r_Q=\langle\tau_x\rangle$. \par\noindent\textit{Two modes [Fig.~\ref{fig:ground_state}(a)].} Two oscillator modes of frequencies $0.2$ and $1.8$, with kernel weights $4\omega_ke^{-\omega_k/2}$ and $\omega_q=0.04$, are solved at zero temperature. Their returning histories are summed without a flip cutoff by representing each visit to the opposite sector through displaced oscillator states, which reduces the cold limit to a block Hamiltonian in the even-parity sector, converged with up to $56$ states per mode. Exact diagonalisation uses the original basis. \par\noindent\textit{Ohmic bath [Fig.~\ref{fig:ground_state}(b)].} For the Ohmic bath, with $\omega_q=10^{-4}$, two-flip weights are computed deterministically and four-flip weights with scrambled Sobol nets, for the continuum bath at $\beta=1024$ and $2048$ and on a Wilson grid~\cite{Wilson1975f9323e,bullaQuantumPhaseTransitionSubohmic2003} with discretisation parameter $\Lambda=1.65$ at $\beta=1024$. Each order-$2n$ term of $\Tr T_g/2$ is at most $(\beta\omega_q/2)^{2n}/(2n)!$, so the omitted orders are bounded at each temperature. \par\noindent\textit{Sub-Ohmic bath [Fig.~\ref{fig:ground_state}(c,d)].} For the sub-Ohmic bath, with $\omega_q=0.1$, continuous-time cluster Monte Carlo samples the closed histories at all flip orders without time discretisation, following the method of Ref.~\cite{winterQuantumPhaseTransitionSubohmic2009}. Flips enter as Poisson cuts at rate $\omega_q/2$ and the Gaussian interaction as a bond process. The radius is $r_Q=2\langle n\rangle/(\beta\omega_q)$, with $n$ the number of flips, which is the derivative of $\log\Tr T_g$ with respect to the flip amplitude. Four independent chains at each point, at $\beta=200$, $800$, $3200$ and $12800$, give the error bars. The moment ratio is $\langle\bar q^2\rangle^2/\langle\bar q^4\rangle$~\cite{Binder1981f65a50}, with $\bar q=\beta^{-1}\int_0^\beta q\,d\tau$ the time-averaged polarisation. \par\noindent\textit{Wilson-chain comparison.} NRG is an independent Wilson-chain iterative diagonalisation~\cite{Bulla2008} on the same grid that follows the unbiased even-parity ground branch, with $10$ bosonic levels per site for the Ohmic bath and $64$ kept states for the sub-Ohmic bath. The larger basis keeps $96$ states and $16$ bosonic levels.